\documentclass[aps,prd,onecolumn,amsmath,11pt,superscriptaddress,
  floatfix,nofootinbib,preprintnumbers]{revtex4-2}
\usepackage{amssymb,bm,slashed,multirow,xcolor}
\usepackage{hyperref}
\hypersetup{colorlinks,
  linkcolor=[rgb]{0,0,0.5},citecolor=[rgb]{0,0,0.5},
  urlcolor=[rgb]{0,0,0.5},
  pdftitle={Polarized dihadron fragmentation functions for pairs
    of spin-1/2 hadrons},
  pdfauthor={Jing Zhao, Yongjie Deng, Tianbo Liu, Ke Yang, and Ya-jin Zhou}}
\allowdisplaybreaks[4]

\newcommand{\sref}[1]{Sec.~\ref{s.#1}}
\newcommand{\ii}{\mathrm{i}}
\newcommand{\dd}{\mathrm{d}}
\newcommand{\Tr}{\operatorname{Tr}}
\newcommand{\eps}{\varepsilon}

\begin{document}
\title{Polarized dihadron fragmentation functions for pairs of spin-1/2 hadrons}

\newcommand*{\SDU}{Key Laboratory of Particle Physics and Particle Irradiation
(MOE), Institute of Frontier and Interdisciplinary Science, Shandong University,
Qingdao, Shandong 266237, China}
\newcommand*{\HNU}{School of Physics, Henan Normal University, Xinxiang 453007, China}
\newcommand*{\SCNT}{South China Center for Particle and Nuclear Physics,
Southern Center for Nuclear-Science Theory (SCNT), Institute of Modern
Physics, Chinese Academy of Sciences, Huizhou 516000, China}

\author{Jing Zhao}\affiliation{\SDU}\affiliation{\HNU          }
\author{Yongjie Deng}\affiliation{\SDU}
\author{Tianbo Liu}\email{liutb@sdu.edu.cn}\affiliation{\SDU}\affiliation{\SCNT}
\author{Ke Yang}\affiliation{\SDU}
\author{Ya-jin Zhou}\email{zhouyj@sdu.edu.cn}\affiliation{\SDU}
\begin{abstract}
We study the fragmentation of a quark with arbitrary polarization into
a pair of spin-$1/2$ hadrons. We construct the covariant decompositions
of the quark-quark correlators and obtain the complete set of
transverse momentum dependent (TMD) dihadron fragmentation functions
(DiFFs) at leading twist. There are 64 independent TMD DiFFs,
including four for an unpolarized
hadron pair, 12 for each of the two single-polarized cases, and 36 for
a double-polarized hadron pair. After integration over the quark
transverse momentum $k_T$, we obtain 32 extended DiFFs, with two, 12,
and 18 functions in the unpolarized, single-polarized, and
double-polarized sectors, respectively. The relative transverse momentum
$R_T$ of the hadron pair remains observable. In particular, even
for an unpolarized quark, the helicity of one hadron can be correlated
with the component of the transverse polarization of the other
along $R_T$.
\end{abstract}

\maketitle

\section{Introduction}
\label{s.introduction}

Two spin-$1/2$ hadrons produced in the same jet can have correlated
spins even when the polarization of each hadron vanishes on average.
By measuring both spins, one can study how their correlation depends
on the relative motion of the two hadrons and on the polarization of
the fragmenting quark.

For a quark of flavor $q$, the single-hadron fragmentation function
(FF) $D_{q\to h}(z)$ describes the inclusive distribution of hadrons
$h$ carrying a fraction $z$ of the longitudinal momentum of the
quark~\cite{Collins:1981uw,Metz:2016swz}.
The dihadron fragmentation function (DiFF) $D_{q\to h_1h_2}(z_1,z_2)$
describes the joint distribution in the momentum fractions $z_1$ and
$z_2$ carried by $h_1$ and $h_2$, respectively. Transverse momentum
dependent (TMD) DiFFs also depend on the transverse momentum $k_T$
of the quark with respect to the hadron-pair axis and the relative
transverse momentum $R_T$ of the two
hadrons~\cite{Bianconi:1999cd,Bacchetta:2002ux}.

The study of DiFFs for unpolarized fragmenting quarks originated in jet-calculus
descriptions of multiparticle
fragmentation~\cite{Konishi:1978yx,Konishi:1979cb}.
The operator definitions, factorization properties, and number-density
interpretation of multihadron FFs have recently been examined in
Refs.~\cite{Pitonyak:2023gjx,Rogers:2024nhb,Pitonyak:2025lin,Rogers:2026jca}.
DiFFs enter theoretical descriptions of inclusive two-hadron production in
$e^+e^-$ annihilation~\cite{deFlorian:2003cg}, semi-inclusive deep-inelastic
scattering (SIDIS)~\cite{Bacchetta:2003vn,Gliske:2014wba}, and hadron
collisions~\cite{Bacchetta:2004it}.
Within collinear factorization, DiFFs absorb the collinear divergences that
arise in semi-inclusive hadron-pair production at next-to-leading order in
QCD~\cite{deFlorian:2003cg}.
QCD evolution then connects the collinear DiFFs at different scales once their
nonperturbative input at an initial scale is
specified~\cite{Majumder:2004wh,Majumder:2004br,Ceccopieri:2007ip}.
DiFFs have been studied in spectator
models~\cite{Bianconi:1999uc,Bacchetta:2006un} and in the NJL-jet
model~\cite{Casey:2012ux,Casey:2012hg,Matevosyan:2013aka}.
Experimentally, the Belle Collaboration has measured identified and inclusive
dihadron production~\cite{Belle:2015hut,Belle:2017rwm}, providing constraints on
the momentum dependence of unpolarized DiFFs. The inclusive $\pi^+\pi^-$ data
have subsequently been used in a next-to-next-to-leading-order extraction based
on physics-informed and neural-network parametrizations~\cite{Mahaut:2025hie}.

Even when the polarizations of the two hadrons are not measured,
their relative momentum can be used to study the polarization of the
fragmenting quark~\cite{Collins:1993kq}. The chiral-odd interference DiFF
$H_1^{\sphericalangle}$ correlates the transverse polarization of the
quark with the azimuthal orientation of
$R_T$~\cite{Bianconi:1999cd,Radici:2001na,Bacchetta:2002ux}.
In dihadron SIDIS, it couples to the quark transversity distribution
$h_1$~\cite{Jaffe:1997hf,Radici:2001na}. Since the azimuthal dependence
on $R_T$ survives the integration over $k_T$, one can extract
transversity within collinear factorization~%
\cite{Radici:2001na,Bacchetta:2002ux,Boer:2011eic,Bacchetta:2011ip}.
This feature distinguishes the dihadron method from the extraction
based on the Collins effect~\cite{Collins:1992kk,Anselmino:2020vlp}.
Model calculations of the interference DiFF and the associated
azimuthal modulations can be found in
Refs.~\cite{Matevosyan:2013eia,Matevosyan:2017uls}.

In $e^+e^-$ annihilation, the azimuthal correlation of hadron pairs
in opposite jets probes the product of the quark and antiquark
interference
DiFFs~\cite{Artru:1995zu,Boer:2003ya,Bacchetta:2008wb,Matevosyan:2018icf}.
The interference DiFF extracted from the Belle
data~\cite{Belle:2011cur,Courtoy:2012ry} has been used together with
the hadron-pair asymmetries measured by \mbox{HERMES} and
COMPASS~\cite{HERMES:2008mcr,COMPASS:2012bfl,COMPASS:2014ysd} to
determine quark transversity~\cite{Bacchetta:2012ty,Radici:2015mwa}.
The STAR measurement~\cite{STAR:2015jkc} in $pp$ collisions provides
an independent test of the universality of
transversity~\cite{Bacchetta:2004it,Radici:2016lam}.
These data have also been used in global analyses of transversity
and the nucleon tensor
charge~\cite{Radici:2018iag,Cocuzza:2023oam,Cocuzza:2023vqs,Dong:2026vtq}.
In addition, the helicity-dependent TMD DiFF $G_1^\perp$, which characterizes
correlations between the longitudinal polarization of the fragmenting quark and
the transverse momenta of the hadron pair, has been investigated using
quark-jet~\cite{Matevosyan:2017alv} and spectator models~\cite{Luo:2020axe} in
connection with proposed $e^+e^-$ and SIDIS
observables~\cite{Matevosyan:2017liq}.

The polarization of final-state hadrons carries information on spin transfer and
spin correlations in hadronization. The parity-violating weak decays of
hyperons, particularly $\Lambda$ and $\bar{\Lambda}$, allow their polarizations
to be determined from the angular distributions of the decay
products~\cite{Chen:1994ar,Ellis:2011kq}.
For nearly back-to-back hyperons produced in separate jets, the longitudinal and
transverse spin correlations are expressed in terms of products of polarized
single-hadron FFs, schematically represented by
$G_{1L}^{\Lambda}G_{1L}^{\bar{\Lambda}}$ and
$H_{1T}^{\Lambda}H_{1T}^{\bar{\Lambda}}$, respectively~%
\cite{Boer:1997mf,Pitonyak:2013dsu,Zhang:2023ugf,Chen:2024qvx,Yang:2024kjn}.
Recent calculations provide predictions for these correlations in back-to-back
$\Lambda\bar{\Lambda}$ production in Belle II kinematics with a thrust
cut~\cite{Lin:2025eci}.
For two neighboring hadrons produced in the fragmentation of the same parton,
the general joint spin dependence requires a dihadron correlator and cannot, in
general, be reconstructed from products of single-hadron
FFs~\cite{Huang:2024awn,vonKuk:2025kbv}. The collinear function $D_{1LL}$
describes the helicity correlation of the hadron pair for an unpolarized parent
parton~\cite{Huang:2024awn}.
A collinear spin-density-matrix description of nearby spin-$1/2$ hadron pairs
from an unpolarized parton has also been developed, incorporating both
longitudinal and transverse spin correlations to investigate quantum aspects of
hadronization~\cite{vonKuk:2025kbv}.
In $pp$ collisions at $\sqrt{s}=200$ GeV, the STAR Collaboration
observed a positive spin correlation for short-range
$\Lambda\bar\Lambda$ pairs~\cite{STAR:2025njp}.
At the LHC, the CMS Collaboration found the $\Lambda\bar\Lambda$
spin correlation at small angular separations to be consistent
with zero in $pp$ and $p\mathrm{Pb}$ collisions~\cite{CMS:2026iyg}.
In Refs.~\cite{Huang:2024awn,vonKuk:2025kbv}, the spin correlations
are studied for an unpolarized parent parton without resolving the
azimuthal angle of $R_T$.
As in the case of the interference DiFF, this angle can be measured
even when $k_T$ is integrated over. The direction of $R_T$ then provides a
reference axis
for studying the transverse polarization of either hadron and its
correlation with the spin of the other.

In this work, we consider the fragmentation of an arbitrarily
polarized quark into a pair of spin-$1/2$ hadrons. We construct the
leading-twist parametrizations of the dihadron fragmentation correlators
for unpolarized, single-polarized, and double-polarized hadron pairs.
We obtain 64 independent TMD DiFFs and derive their relations to the
32 extended DiFFs that enter the correlators after integration over $k_T$.

The remainder of this paper is organized as follows. We introduce
the kinematics in \sref{kinematics} and present the covariant
decompositions of the dihadron fragmentation correlators in
\sref{general-decomposition}. In \sref{leading-twist-diffs}, we
derive the leading-twist TMD and extended DiFFs and discuss the spin
correlations of the hadron pair. We summarize our results in
\sref{summary}. We give the Dirac projections in
Appendix~\ref{sec:diffs-projection}, discuss alternative tensor
parametrizations in
Appendix~\ref{sec:alternative-single-polarized-parametrizations},
and express the TMD DiFFs in terms of the scalar coefficients in
Appendix~\ref{sec:diffs-coefficient-backup}.

\newpage
\section{Kinematics}
\label{s.kinematics}

The fragmentation of a quark $q$ into two final-state hadrons
($h_1$ and $h_2$) in the same jet can be described by dihadron fragmentation
functions. The momentum of the fragmenting quark is denoted by $k$, while
$P_1$ and $P_2$ denote the momenta of the two produced hadrons. Instead of using
$P_1$ and $P_2$ directly, it is convenient to introduce the total and relative
momenta of the hadron pair,
\begin{align}
P_h^\mu \equiv P_1^\mu+P_2^\mu, \qquad
R^\mu \equiv \frac{1}{2}\left(P_1^\mu-P_2^\mu\right),
\end{align}
with $M_h^2=P_h^2$. The momentum $P_h$ specifies the motion of the hadron pair
as a whole, whereas $R$ parametrizes the relative motion inside the pair.

We choose a frame in which the large component of the hadron-pair momentum is
along the minus light-cone direction. The corresponding light-cone basis
vectors are denoted by $n_-^\mu$ and $n_+^\mu$, with
$n_-^2=n_+^2=0$ and $n_-\cdot n_+=1$.
In this basis, the total momentum of the hadron pair, the relative momentum,
and the quark momentum are parametrized as
\begin{align}
P_h^\mu &=
P_h^- n_-^\mu
+ \frac{M_h^2}{2P_h^-} n_+^\mu ,\label{e.Phmu}
\\
R^\mu &=
\frac{\xi}{2}P_h^- n_-^\mu
+ \frac{(M_1^2-M_2^2)-\frac{\xi}{2}M_h^2}{2P_h^-} n_+^\mu
+ R_T^\mu ,\label{e.Rmu}
\\
k^\mu &=
\frac{P_h^-}{z} n_-^\mu
+ \frac{z(k^2-k_T^2)}{2P_h^-} n_+^\mu
+ k_T^\mu.
\end{align}
Here $M_1$ and $M_2$ are the masses of $h_1$ and $h_2$, respectively. The
light-cone momentum fractions are defined by
\begin{align}
z=\frac{P_h^-}{k^-}, \qquad
\xi=\frac{2R^-}{P_h^-}
=\frac{P_1^- - P_2^-}{P_h^-}.
\end{align}
The transverse momenta $R_T$ and $k_T$ are orthogonal to both $n_-^\mu$ and
$n_+^\mu$, and we use the convention $R_T^2=-\bm{R}_T^2$ and
$k_T^2=-\bm{k}_T^2$.

The individual hadron momenta are obtained from $P_1=P_h/2+R$ and
$P_2=P_h/2-R$. Substituting the parametrizations in Eqs.~\eqref{e.Phmu} and
\eqref{e.Rmu} into these relations gives
\begin{align}
P_1^\mu &=
\frac{1+\xi}{2}P_h^- n_-^\mu
+ \frac{(M_1^2-M_2^2)+\frac{1-\xi}{2}M_h^2}{2P_h^-} n_+^\mu
+ R_T^\mu ,
\\
P_2^\mu &=
\frac{1-\xi}{2}P_h^- n_-^\mu
+ \frac{(M_2^2-M_1^2)+\frac{1+\xi}{2}M_h^2}{2P_h^-} n_+^\mu
- R_T^\mu.
\end{align}
These expressions satisfy the mass-shell constraints $P_1^2=M_1^2$ and
$P_2^2=M_2^2$.
The invariant mass of the hadron pair $M_h$ can be related to the magnitude of
$R_T$,
\begin{align}
R_T^2
&=
\frac{1-\xi}{2}M_1^2
+\frac{1+\xi}{2}M_2^2
-\frac{1-\xi^2}{4}M_h^2 .
\label{e.RT-square}
\end{align}

Since the longitudinal and transverse polarization components of each hadron are
defined with respect to the direction of motion of that hadron, we can
introduce, for each hadron, a pair of light-cone vectors $n^\mu$ and
$\bar n^\mu$ such that the light-cone direction is chosen along the
corresponding hadron momentum. In this auxiliary frame, the hadron momentum
has only longitudinal light-cone components, and the spin vector of $h_1$ can
be written as
\begin{align}
S_1^\mu =
-S_{1L}\frac{M_1}{2P_1^-}\bar n^\mu
+ S_{1L}\frac{P_1^-}{M_1}n^\mu
+ S_{1T}^\mu ,
\end{align}
with an analogous expression for $S_2^\mu$,
\begin{align}
S_2^\mu =
-S_{2L}\frac{M_2}{2P_2^-}\bar n^\mu
+ S_{2L}\frac{P_2^-}{M_2}n^\mu
+ S_{2T}^\mu.
\end{align}
Here the basis vectors $n$ and $\bar n$ should not be identified with
the basis $n_-$ and $n_+$ used for the hadron-pair system. The former defines
the
light-cone direction associated with the motion of the individual hadron,
whereas the latter defines the light-cone direction associated with the large
momentum of the dihadron system.

For the decomposition of the dihadron fragmentation correlator, the spin
vectors must be expressed in the same light-cone basis used for $P_h$, $R$,
and $k$, which is obtained by a transverse light-cone boost to the frame in
which the transverse momentum of the hadron pair vanishes. Under this
transformation, the longitudinal polarization component induces a transverse
contribution proportional to $R_T^\mu$, and one obtains
\begin{align}
S_1^\mu &=
S_{1L}\frac{(1+\xi)P_h^-}{2M_1}n_-^\mu
- \frac{
S_{1L}\frac{M_1^2+R_T^2}{2M_1}
+R_T\cdot S_{1T}}
{\frac{1+\xi}{2}P_h^-}n_+^\mu
+\left(S_{1T}^\mu+S_{1L}\frac{R_T^\mu}{M_1}\right),
\\
S_2^\mu &=
S_{2L}\frac{(1-\xi)P_h^-}{2M_2}n_-^\mu
- \frac{
S_{2L}\frac{M_2^2+R_T^2}{2M_2}
-R_T\cdot S_{2T}}
{\frac{1-\xi}{2}P_h^-}n_+^\mu
+\left(S_{2T}^\mu-S_{2L}\frac{R_T^\mu}{M_2}\right),
\end{align}
where $R_T\cdot S_{iT}=-\bm{R}_T\cdot\bm{S}_{iT}$.
The spin vectors satisfy
\begin{align}
P_i\cdot S_i=0,\qquad
S_i^2=-S_{iL}^2-|\bm{S}_{iT}|^2,\qquad i=1,2.
\end{align}
For a pure spin state, $S_i^2=-1$.

The variables introduced in this section fix the kinematic and spin conventions
used in the decomposition of the dihadron fragmentation correlator. In
the unpolarized case, the available four-vectors are $P_h$, $R$, and $k$.
When one or both final-state hadrons are polarized, the corresponding spin
vectors $S_1$ and $S_2$ provide additional independent structures under the
constraints given above.

\section{Covariant Decomposition of the Dihadron Fragmentation Correlator}
\label{s.general-decomposition}
The covariant decomposition separates terms independent of the hadron spins,
linear in either spin, and bilinear in both spins. In each sector, we first
impose the spin and symmetry constraints and then organize the allowed tensors
by their Dirac structure. These expressions supply the ingredients for the
leading-twist projections in Sec.~\ref{s.leading-twist-diffs}.

\subsection{ Decomposition of the dihadron correlator for an unpolarized hadron
pair}

The hadronization of a quark into an observed hadron pair with the total and
relative momenta $P_h$ and $R$ can be described by
matrix elements
$\langle P_h,R,X|\bar\psi_j(0)|0\rangle$,
where $\psi$ is the quark field operator, and $X$ denotes the unobserved
particles in the final state. The dihadron fragmentation correlation function
is defined as
\begin{align}
\Delta_{ij}(k;P_h,R)
=
\sum_X \int \frac{\dd^4\zeta}{(2\pi)^4}\,e^{\ii k\cdot\zeta}
\langle 0|
\mathcal{L}(\infty,\zeta)\psi_i(\zeta)
|P_h,R,X\rangle
\langle P_h,R,X|
\bar\psi_j(0)\mathcal{L}^\dagger(\infty,0)
|0\rangle ,
\label{e.Delta}
\end{align}
where $i$ and $j$ are Dirac indices, which we suppress in the following.
The sum over $X$ includes the integration over the momenta of the
unobserved particles. The average over the color of the fragmenting
quark is implicit. The gauge link $\mathcal{L}$, also called the
Wilson line, is defined by the path-ordered exponential of the gluon field,
\begin{align}
\mathcal{L}(y_2,y_1)=\mathcal{P}
\exp{\left[-ig\int_{y_1}^{y_2}dy\cdot A(y)\right]},
\end{align}
which ensures the gauge invariance of the correlation function. Here $g$ is the
strong coupling constant and $A(y)$ is the gluon field operator.
For the TMD correlator, we use future-pointing staple links along
$n_+$, with transverse closure at infinity. In general, the
gauge-link direction introduces additional Lorentz structures
in the fully unintegrated correlator~\cite{Goeke:2005hb}. However, since $n_+$
has
no transverse component, it does not introduce additional
independent transverse tensors in the leading-twist projections.
In the following, the covariant decompositions are understood
at the level of these projections, with the gauge-link dependence
of the scalar coefficients $C_i$, $D_i$, and $E_i$ left implicit.
For given spin states of the two hadrons, we include the spin
vectors $S_1$ and $S_2$ in the final state in Eq.~\eqref{e.Delta}
and denote the corresponding correlator by
$\Delta(k;P_h,R,S_1,S_2)$. For an unpolarized hadron, we take
the average over its two spin states. For example, averaging
over the spin of $h_2$ gives $\Delta(k;P_h,R,S_1)$, and
averaging over both hadron spins gives the unpolarized
correlator $\Delta_U(k;P_h,R)$. We decompose these correlators
according to their spin dependence,
\begin{align}
\Delta(k;P_h,R,S_1)
&=
\Delta_U(k;P_h,R)
+
\Delta_{S_1}(k;P_h,R,S_1),
\\
\Delta(k;P_h,R,S_1,S_2)
&= \Delta_U(k;P_h,R)+\Delta_{S_1}(k;P_h,R,S_1)
\nonumber\\*
&\quad{}+\Delta_{S_2}(k;P_h,R,S_2)
+\Delta_{S_1S_2}(k;P_h,R,S_1,S_2).
\end{align}
Here $\Delta_U$ denotes the spin-independent contribution,
$\Delta_{S_1}$ and $\Delta_{S_2}$ the contributions linear in $S_1$ and
$S_2$, respectively, and $\Delta_{S_1S_2}$ the contribution bilinear in the
two spin vectors. The first relation applies when $h_1$ is polarized, whereas
the second gives the decomposition when both hadrons are polarized.

The correlation function defined in Eq.~\eqref{e.Delta} satisfies Hermiticity
and parity invariance,
\begin{align}
\Delta(k;P_h,R)&=\gamma^0\Delta^\dagger(k;P_h,R)\gamma^0,\label{e.hermiticity}\\
\Delta(k;P_h,R)&=\gamma^0\Delta(\bar{k};\bar{P}_h,\bar{R})\gamma^0.
\label{e.parity}
\end{align}
Here $\bar{k}$, $\bar{P}_h$, and $\bar{R}$ denote the four-vectors obtained
from $k$, $P_h$, and $R$ by reversing their spatial components.
The constraints in Eqs.~\eqref{e.hermiticity} and \eqref{e.parity} are also
applicable to the correlators for the polarized  hadron pair with the spin
vector transforming as $S_i\to-\bar{S}_i$ under parity.
Due to the interaction between the dihadron system and the hadron remnant,
time-reversal invariance does not provide any additional constraints on the
fragmentation correlator~\cite{Bianconi:1999cd,Metz:2016swz}.

The explicit Dirac indices in Eq.~\eqref{e.Delta} show that
$\Delta_{ij}$ is a $4\times4$ matrix in Dirac space and can therefore be
expanded in a complete basis of 16 Dirac matrices, i.e., $\bm{1}$, $\gamma_5$,
$\gamma^\mu$, $\gamma^\mu\gamma_5$, and $i\sigma^{\mu\nu}\gamma_5$.
The coefficients in front of the Dirac basis are constructed from the available
kinematic variables involved in correlators.
For an unpolarized
hadron pair,
imposing Hermiticity and parity
invariance gives the following decomposition,
\begin{align}
\Delta_U(k;P_h,R)
=&
M C_1 \bm{1}
+ C_2 \slashed P_h
+ C_3\slashed{R}
+ C_4\slashed{k}
+ \frac{C_5}{M}\sigma_{\mu\nu}P_h^\mu k^\nu
\nonumber\\
&+
\frac{C_6}{M}\sigma_{\mu\nu}R^\mu k^\nu
+ \frac{C_7}{M}\sigma_{\mu\nu}P_h^\mu R^\nu
+ \frac{C_8}{M^2}\gamma_5 \epsilon^{\mu\nu\rho\sigma}\gamma_\mu P_{h\nu}R_\rho
k_\sigma,\label{e.DeltaU}
\end{align}
where the coefficients $C_i$ are Lorentz scalar functions of the invariants
$k^2$, $k\cdot P_h$, $k\cdot R$, $P_h\cdot R$, and $R^2$.
We choose the convention $\epsilon^{0123} = 1$ for the totally antisymmetric tensor
$\epsilon^{\mu\nu\rho\sigma}$.
Here we use the fixed mass constant $M\equiv M_1+M_2$ to
balance the mass dimensions of the terms with different Dirac structures.

\subsection{Decomposition of the dihadron correlator for a single-polarized
hadron pair}

We now consider the case in which one of the two final-state hadrons is
polarized. For definiteness, we take this hadron to be $h_1$ with spin vector
$S_1^\mu$, and denote the corresponding correlator by
$\Delta(k;P_h,R,S_1)$. The decomposition of this correlator contains the
unpolarized contribution, together with additional terms that
depend on the spin vector $S_1^\mu$. Because the decomposition of the correlator
for unpolarized hadrons has been given in Eq.~\eqref{e.DeltaU}, we display only
the terms involving the spin vector $S_1$ in the following.
The decomposition of the correlator $\Delta_{S_2}$ for a polarized
$h_2$ is obtained analogously by replacing $S_1$ with $S_2$ and using the
corresponding orthogonality relation in Eq.~\eqref{e.RdotS2}.

Using the orthogonality conditions $P_1\cdot S_1=0$ and
$P_2\cdot S_2=0$, together with the relations
$P_1=P_h/2+R$ and $P_2=P_h/2-R$, one obtains
\begin{align}
R \cdot S_1 &= -\frac{1}{2} (P_h \cdot S_1),\label{e.RdotS1}\\
R \cdot S_2 &= \frac{1}{2} (P_h \cdot S_2).\label{e.RdotS2}
\end{align}
Thus $R\cdot S_i$ does not provide an independent scalar structure. The scalar
factors involving the spin vectors can therefore be chosen as
$P_h\cdot S_i$ and $k\cdot S_i$, with $i=1,2$, in the decomposition of the
correlator.

The allowed covariant structures are constructed from $P_h$, $R$, $k$, $S_1$,
the Dirac matrices, and the Levi-Civita tensor, subject to Hermiticity and
parity invariance. Since $S_1^\mu$ is an axial vector, the structure
$\sigma_{\mu\nu}V^\mu S_1^\nu$, with $V=P_h$, $R$, or $k$,
is parity odd and is therefore excluded by parity invariance.
The corresponding parity-even structure is
$\ii\sigma_{\mu\nu}\gamma_5 V^\mu S_1^\nu$.
With these constraints, the dihadron fragmentation correlator for a hadron pair
with one
polarized final-state hadron is decomposed as
\begin{align}
\Delta_{S_1}(k;P_h,R,S_1)
=&
D_1\frac{1}{M^2}\bm{1}\epsilon^{\mu\nu\rho\sigma}P_{h\mu}R_\nu k_\rho
S_{1\sigma}
\nonumber\\
&+i
\gamma_5\left[D_2(P_h\cdot S_1)+D_3(k\cdot S_1)\right]
\nonumber\\
&+
\frac{1}{M}\gamma_\mu\epsilon^{\mu\nu\rho\sigma}\left[
D_4 P_{h\nu}R_\rho S_{1\sigma}
+D_5 P_{h\nu}k_\rho S_{1\sigma}
+D_6 R_\nu k_\rho S_{1\sigma}\right]
\nonumber\\
&+\frac{1}{M^3}D_7 \slashed{P}_h \epsilon^{\mu\nu\rho\sigma}P_{h\mu}R_\nu k_\rho
S_{1\sigma}
+\frac{1}{M^3}D_8 \slashed{k}
\epsilon^{\alpha\beta\lambda\tau}P_{h\alpha}R_\beta k_\lambda S_{1\tau}
\nonumber\\
&+M D_9\slashed{S}_1\gamma_5
+ \frac{D_{10}}{M}(P_h\cdot S_1)\slashed{P}_h\gamma_5
+ \frac{D_{11}}{M}(P_h\cdot S_1)\slashed{R}\gamma_5
+ \frac{D_{12}}{M}(P_h\cdot S_1)\slashed{k}\gamma_5
\nonumber\\
&+
\frac{D_{13}}{M}(k\cdot S_1)\slashed{P}_h\gamma_5
+ \frac{D_{14}}{M}(k\cdot S_1)\slashed{R}\gamma_5
+ \frac{D_{15}}{M}(k\cdot S_1)\slashed{k}\gamma_5
\nonumber\\
&+
\ii\sigma_{\mu\nu}\gamma_5 \left[ D_{16} P_h^\mu S_1^\nu + D_{17} R^\mu S_1^\nu
+ D_{18} k^\mu S_1^\nu \right]
\nonumber\\
&+
\ii\frac{1}{M^2}(P_h\cdot S_1)\sigma_{\mu\nu}\gamma_5 \left[ D_{19} P_h^\mu
R^\nu + D_{20} P_h^\mu k^\nu + D_{21} R^\mu k^\nu \right]
\nonumber\\
&+
\ii\frac{1}{M^2}(k\cdot S_1)\sigma_{\mu\nu}\gamma_5 \left[ D_{22} P_h^\mu R^\nu
+ D_{23} P_h^\mu k^\nu + D_{24} R^\mu k^\nu \right],\label{e.deltaS1}
\end{align}
where $\Delta_{S_1}$ denotes the contribution that is linear in the spin vector
$S_1$.
The coefficients $D_i$ are Lorentz scalar functions defined in complete
analogy with the coefficients $C_i$ in the unpolarized decomposition. We use a
different letter only to distinguish the coefficients associated with the
single-polarized sector from those in the unpolarized sector.
Within the covariant parametrization adopted here,
Eq.~\eqref{e.deltaS1} contains 24 independent structures at generic
kinematics. Other structures constructed from the same four-vectors
and spin vector can be reduced to this basis using the spin
constraints and the Schouten identity, i.e.,
\begin{align}
g^{\mu\lambda} \epsilon^{\alpha\beta\rho\sigma} + g^{\alpha\lambda}
\epsilon^{\beta\rho\sigma\mu} + g^{\beta\lambda} \epsilon^{\rho\sigma\mu\alpha}
+ g^{\rho\lambda} \epsilon^{\sigma\mu\alpha\beta} + g^{\sigma\lambda}
\epsilon^{\mu\alpha\beta\rho} = 0.\label{e.Schouten}
\end{align}

\subsection{Decomposition of the dihadron correlator for a double-polarized
hadron pair}
We then consider the case in which both final-state hadrons are polarized. The
correlator $\Delta(k;P_h,R,S_1,S_2)$ contains the unpolarized contribution, the
single-polarized contributions associated with either $S_1$ or $S_2$, and the
double-polarized contribution that is bilinear in the two spin vectors. Since
the unpolarized and single-polarized parts have already been given in
Eqs.~\eqref{e.DeltaU} and \eqref{e.deltaS1}, respectively, we display only the
terms that are simultaneously linear in $S_1$ and $S_2$ in the following.

Compared with the single-polarized case, the double-polarized correlator also
depends on the spin vector $S_2$. The coefficients of the Dirac structures can
therefore be constructed from the available four-vectors $P_h$, $R$, and $k$,
together with the two spin vectors $S_1$ and $S_2$. Since the bilinear
combinations of $S_1$ and $S_2$ are parity even, the Lorentz structures that
accompany them must consequently also be parity even, ensuring parity invariance
of the full correlator. This constraint allows the $\gamma^\mu\gamma_5$ sector
to contain structures constructed from $S_1$ and $S_2$, as well as the
Levi-Civita tensor, whereas in the $\sigma^{\mu\nu}$ sector the antisymmetric
Dirac tensor can couple directly to the two spin vectors. Using the constraints
in
Eqs.~\eqref{e.RdotS1} and \eqref{e.RdotS2} and the Schouten
identity~\eqref{e.Schouten} to remove scalar products involving
$R\cdot S_i$ and eliminating dependent tensor structures,
we obtain the decomposition of the double-polarized contribution.
For simplicity, the contribution involving two spin vectors is denoted as
$\Delta_{S_1S_2}(k;P_h,R,S_1,S_2)$ and can be decomposed in the
Dirac basis $\bm{1}$, $\gamma_5$, $\gamma^\mu$, $\gamma^\mu\gamma_5$, and
$\sigma^{\mu\nu}$ as
\begin{align}
\Delta_{S_1S_2}(k;P_h,R,S_1,S_2)
&=\Delta_{S_1S_2}^{(\bm{1})}
+
\Delta_{S_1S_2}^{(\gamma_5)}
+
\Delta_{S_1S_2}^{(\gamma^\mu)}
+
\Delta_{S_1S_2}^{(\gamma^\mu\gamma_5)}
+
\Delta_{S_1S_2}^{(\sigma^{\mu\nu})},\label{e.deltaS1S2}
\end{align}
where $\Delta_{S_1S_2}$ denotes the contribution bilinear in the spin vectors
$S_1$ and $S_2$ of the two final-state hadrons, while the superscripts in
parentheses correspond to the different Dirac structures.
The tensor basis is reduced by excluding structures that can be related to those
displayed above through the spin constraints or the Schouten identity.
The $\Delta_{S_1S_2}^{(\bm{1})}$ sector contains five independent terms,
\begin{align}
\Delta_{S_1S_2}^{(\bm{1})}(k;P_h,R,S_1,S_2)
&=
\bm{1} \Bigg[
M E_1 (S_1 \cdot S_2)
+ \frac{E_2}{M} (P_h \cdot S_1)(P_h \cdot S_2)
+ \frac{E_3}{M} (P_h \cdot S_1)(k \cdot S_2)
\nonumber\\
&\hspace{2.2em}
+ \frac{E_4}{M} (k \cdot S_1)(P_h \cdot S_2)
+ \frac{E_5}{M} (k \cdot S_1)(k \cdot S_2)
\Bigg],
\end{align}
the $\Delta_{S_1S_2}^{(\gamma_5)}$ sector contains four independent terms,
\begin{align}
\Delta_{S_1S_2}^{(\gamma_5)}(k;P_h,R,S_1,S_2)
&=
\gamma_5 \Bigg[
i\frac{E_6}{M}\epsilon^{P_h R S_1 S_2}
+i\frac{E_7}{M}\epsilon^{P_h k S_1 S_2}
+i\frac{E_8}{M}\epsilon^{k R S_1 S_2}
+ i\frac{E_9}{M^3}\epsilon^{P_h R k S_2}(k \cdot S_1)
\Bigg],
\end{align}
the $\Delta_{S_1S_2}^{(\gamma^\mu)}$ sector contains 19 independent terms,
\begin{align}
\Delta_{S_1S_2}^{(\gamma^\mu)}(k;P_h,R,S_1,S_2)
&=
\slashed{P}_h \Bigg[
E_{10} (S_1 \cdot S_2)
+ \frac{E_{11}}{M^2} (P_h \cdot S_1)(P_h \cdot S_2)
+ \frac{E_{12}}{M^2} (P_h \cdot S_1)(k \cdot S_2)
\nonumber\\
&\hspace{2.2em}
+ \frac{E_{13}}{M^2} (k \cdot S_1)(P_h \cdot S_2)
+ \frac{E_{14}}{M^2} (k \cdot S_1)(k \cdot S_2)
\Bigg]
\nonumber\\
&\quad
+\slashed{R} \Bigg[
E_{15} (S_1 \cdot S_2)
+ \frac{E_{16}}{M^2} (P_h \cdot S_1)(P_h \cdot S_2)
+ \frac{E_{17}}{M^2} (P_h \cdot S_1)(k \cdot S_2)
\nonumber\\
&\hspace{2.2em}
+ \frac{E_{18}}{M^2} (k \cdot S_1)(P_h \cdot S_2)
+ \frac{E_{19}}{M^2} (k \cdot S_1)(k \cdot S_2)
\Bigg]
\nonumber\\
&\quad
+\slashed{k} \Bigg[
E_{20} (S_1 \cdot S_2)
+ \frac{E_{21}}{M^2} (P_h \cdot S_1)(P_h \cdot S_2)
+ \frac{E_{22}}{M^2} (P_h \cdot S_1)(k \cdot S_2)
\nonumber\\
&\hspace{2.2em}
+ \frac{E_{23}}{M^2} (k \cdot S_1)(P_h \cdot S_2)
+ \frac{E_{24}}{M^2} (k \cdot S_1)(k \cdot S_2)
\Bigg]
\nonumber\\
&\quad
+\slashed{S}_1 \Bigg[
E_{25} (P_h \cdot S_2)
+ E_{26} (k \cdot S_2)
\Bigg]
+\slashed{S}_2 \Bigg[
E_{27} (P_h \cdot S_1)
+ E_{28} (k \cdot S_1)
\Bigg],
\end{align}
the $\Delta_{S_1S_2}^{(\gamma^{\mu}\gamma_5)}$ sector contains 17 independent
terms,
\begin{align}
\Delta_{S_1S_2}^{(\gamma^\mu\gamma_5)}(k;P_h,R,S_1,S_2)
&=
\frac{1}{M^2}
\epsilon^{\mu\nu\rho\sigma}
\gamma_\mu P_{h\nu}R_\rho k_\sigma \gamma_5
\Bigg[
E_{29}(S_1\cdot S_2)
+\frac{E_{30}}{M^2}(k\cdot S_1)(k\cdot S_2)
\Bigg]
\nonumber\\*
&\quad
+\Bigg[
E_{31}\epsilon^{\mu\nu\rho\sigma}\gamma_\mu P_{h\nu}S_{1\rho}S_{2\sigma}
+E_{32}\epsilon^{\mu\nu\rho\sigma}\gamma_\mu R_\nu S_{1\rho}S_{2\sigma}
\nonumber\\*
&\hspace{2.2em}{}+E_{33}\epsilon^{\mu\nu\rho\sigma}
\gamma_\mu k_\nu S_{1\rho}S_{2\sigma}
\Bigg]\gamma_5
\nonumber\\
&\quad
+\frac{1}{M^2}\Bigg\{
\epsilon^{\mu\nu\rho\sigma}\gamma_\mu P_{h\nu}R_\rho S_{1\sigma}
\left[E_{34}(P_h\cdot S_2)+E_{35}(k\cdot S_2)\right]
\nonumber\\
&\hspace{2.2em}
+\epsilon^{\mu\nu\rho\sigma}\gamma_\mu P_{h\nu}k_\rho S_{1\sigma}
\left[E_{36}(P_h\cdot S_2)+E_{37}(k\cdot S_2)\right]
\nonumber\\
&\hspace{2.2em}
+\epsilon^{\mu\nu\rho\sigma}\gamma_\mu R_\nu k_\rho S_{1\sigma}
\left[E_{38}(P_h\cdot S_2)+E_{39}(k\cdot S_2)\right]
\nonumber\\
&\hspace{2.2em}
+\epsilon^{\mu\nu\rho\sigma}\gamma_\mu P_{h\nu}R_\rho S_{2\sigma}
\left[E_{40}(P_h\cdot S_1)+E_{41}(k\cdot S_1)\right]
\nonumber\\
&\hspace{2.2em}
+\epsilon^{\mu\nu\rho\sigma}\gamma_\mu P_{h\nu}k_\rho S_{2\sigma}
\left[E_{42}(P_h\cdot S_1)+E_{43}(k\cdot S_1)\right]
\nonumber\\
&\hspace{2.2em}
+\epsilon^{\mu\nu\rho\sigma}\gamma_\mu R_\nu k_\rho S_{2\sigma}
\left[E_{44}(P_h\cdot S_1)+E_{45}(k\cdot S_1)\right]
\Bigg\}\gamma_5,
\end{align}
and the $\Delta_{S_1S_2}^{(\sigma^{\mu\nu})}$ sector contains 27 independent
terms,
\begin{align}
\Delta_{S_1S_2}^{(\sigma^{\mu\nu})}(k;P_h,R,S_1,S_2)
&=
\frac{1}{M}\sigma_{\mu\nu}P_h^\mu R^\nu
\Bigg[
E_{46}(S_1\cdot S_2)
+\frac{E_{47}}{M^2}(P_h\cdot S_1)(P_h\cdot S_2)
\nonumber\\*
&\hspace{2.2em}{}+\frac{E_{48}}{M^2}(P_h\cdot S_1)(k\cdot S_2)
+\frac{E_{49}}{M^2}(k\cdot S_1)(P_h\cdot S_2)
+\frac{E_{50}}{M^2}(k\cdot S_1)(k\cdot S_2)
\Bigg]
\nonumber\\
&\quad
+\frac{1}{M}\sigma_{\mu\nu}P_h^\mu k^\nu
\Bigg[
E_{51}(S_1\cdot S_2)
+\frac{E_{52}}{M^2}(P_h\cdot S_1)(P_h\cdot S_2)
\nonumber\\*
&\hspace{2.2em}{}+\frac{E_{53}}{M^2}(P_h\cdot S_1)(k\cdot S_2)
+\frac{E_{54}}{M^2}(k\cdot S_1)(P_h\cdot S_2)
+\frac{E_{55}}{M^2}(k\cdot S_1)(k\cdot S_2)
\Bigg]
\nonumber\\
&\quad
+\frac{1}{M}\sigma_{\mu\nu}R^\mu k^\nu
\Bigg[
E_{56}(S_1\cdot S_2)
+\frac{E_{57}}{M^2}(P_h\cdot S_1)(P_h\cdot S_2)
\nonumber\\*
&\hspace{2.2em}{}+\frac{E_{58}}{M^2}(P_h\cdot S_1)(k\cdot S_2)
+\frac{E_{59}}{M^2}(k\cdot S_1)(P_h\cdot S_2)
+\frac{E_{60}}{M^2}(k\cdot S_1)(k\cdot S_2)
\Bigg]
\nonumber\\
&\quad
+\frac{1}{M}\sigma_{\mu\nu}P_h^\mu S_1^\nu
\left[E_{61}(P_h\cdot S_2)+E_{62}(k\cdot S_2)\right]
\nonumber\\
&\quad
+\frac{1}{M}\sigma_{\mu\nu}R^\mu S_1^\nu
\left[E_{63}(P_h\cdot S_2)+E_{64}(k\cdot S_2)\right]
\nonumber\\
&\quad
+\frac{1}{M}\sigma_{\mu\nu}k^\mu S_1^\nu
\left[E_{65}(P_h\cdot S_2)+E_{66}(k\cdot S_2)\right]
\nonumber\\
&\quad
+\frac{1}{M}\sigma_{\mu\nu}P_h^\mu S_2^\nu
\left[E_{67}(P_h\cdot S_1)+E_{68}(k\cdot S_1)\right]
\nonumber\\
&\quad
+\frac{1}{M}\sigma_{\mu\nu}R^\mu S_2^\nu
\left[E_{69}(P_h\cdot S_1)+E_{70}(k\cdot S_1)\right]
\nonumber\\
&\quad
+\frac{1}{M}\sigma_{\mu\nu}k^\mu S_2^\nu
\left[E_{71}(P_h\cdot S_1)+E_{72}(k\cdot S_1)\right].
\end{align}
Here we use the shorthand
$\epsilon^{abcd}\equiv
\epsilon^{\mu\nu\rho\sigma}a_\mu b_\nu c_\rho d_\sigma$
for arbitrary four-vectors $a$, $b$, $c$, and $d$.
The coefficients, denoted as $E_i$, are introduced to distinguish the
double-polarized sector from the unpolarized and single-polarized contributions.

\section{The dihadron fragmentation functions at leading twist}
\label{s.leading-twist-diffs}
In this section, we derive the leading-twist TMD dihadron fragmentation
functions for different  spin states of the hadron pair.

\subsection{Counting and completeness}
\label{s.counting-completeness}

Before presenting the explicit parametrizations, we count the
independent leading-twist functions allowed by Hermiticity, parity,
and the quark and hadron spin degrees of freedom. The $\gamma^-$
and $\gamma^-\gamma_5$ projections define the $D$- and $G$-type
functions, respectively, and carry no free transverse index.
The $i\sigma^{i-}\gamma_5$ projection defines the $H$-type functions
and has two transverse components. For each spin-$1/2$ hadron,
the correlator depends at most linearly on its one longitudinal
and two transverse spin components.

For generic noncollinear $R_T$ and $k_T$, the two momenta span the transverse
plane. The $D$- and $G$-type projections involve scalar and pseudoscalar
combinations of the momenta and hadron spin components,
respectively. For the $H$-type projection, the transverse
momenta and hadron spin components are combined with the
transverse metric and antisymmetric tensor as needed,
leaving one transverse index uncontracted.
The parity of a tensor structure can be reversed, if necessary, by multiplying
it by the nonzero pseudoscalar $\epsilon_T^{ij}R_{Ti}k_{Tj}$.
The unpolarized sector contains one spin-independent combination, the
single-polarized sector contains three spin components for either polarized
hadron, and the double-polarized sector contains nine spin bilinears.
Each contributes one $D$-type, one $G$-type, and two $H$-type coefficients.
Counting the polarization of $h_1$ and $h_2$ separately therefore gives
\begin{align}
N_{\mathrm{TMD}}=4+12+12+36=64.
\label{e.count-TMD}
\end{align}
The finer division into longitudinal and transverse hadron polarizations is
shown in Table~\ref{tab:diff-counts}.

After integration over $k_T$, the only transverse momentum is $R_T$. For
$R_T\ne0$, choose the transverse $x$ axis along $\boldsymbol R_T$ and the $y$
axis normal to the plane containing $P_h$ and $R_T$.
Under reflection in this plane, $S_L$ and $S_T^x$ are odd, while $S_T^y$ is
even.
The quark spin components transform in the same way. Only products of quark and
hadron spin components that are even under this reflection are allowed.

The quark projections have two even components, the unpolarized projection and
the $y$ component of the transverse-spin projection, and two odd components, the
helicity projection and the $x$ component of the transverse-spin projection. An
unpolarized hadron pair has one even spin-independent structure and therefore
gives two functions. For either single-polarized case, the hadron provides one
even spin component and two odd ones, giving $2\times1+2\times2=6$ functions.

In the double-polarized sector, the spin bilinears comprise five even
combinations (four odd--odd products and one even--even product) and four odd
combinations (two odd--even and two even--odd products). They give
$2\times5+2\times4=18$ functions. These counts agree with
Table~\ref{tab:diff-counts}. Counting the polarization of $h_1$ and $h_2$
separately therefore gives
\begin{align}
N_{\mathrm{ext}}=2+6+6+18=32.
\label{e.count-extended}
\end{align}
The reduction is a statement about the allowed tensor space; the relation
between its coefficients and the TMD functions is obtained by integrating the
full correlator.

\begin{table*}[t]

\centering
\caption{Number of allowed coefficients in each leading-twist projection. The
$L$ and $T$ rows apply separately to a polarized $h_1$ and a polarized $h_2$.}
\label{tab:diff-counts}
\begin{ruledtabular}
\begin{tabular}{lcccccc}
\multirow{2}{*}{\shortstack[l]{Hadron-pair\\polarization}}
& \multicolumn{3}{c}{TMD DiFFs}
& \multicolumn{3}{c}{Extended DiFFs} \\
\cline{2-7}
& $D$ & $G$ & $H$ & $D$ & $G$ & $H$ \\
\hline
$U$  & 1 & 1 & 2 & 1 & 0 & 1 \\[2pt]
$L$  & 1 & 1 & 2 & 0 & 1 & 1 \\
$T$  & 2 & 2 & 4 & 1 & 1 & 2 \\[2pt]
$LL$ & 1 & 1 & 2 & 1 & 0 & 1 \\
$LT$ & 2 & 2 & 4 & 1 & 1 & 2 \\
$TL$ & 2 & 2 & 4 & 1 & 1 & 2 \\
$TT$ & 4 & 4 & 8 & 2 & 2 & 4 \\
\end{tabular}
\end{ruledtabular}
\end{table*}

To check the linear independence of the tensor structures,
we express them in transverse Cartesian components and collect
the coefficients of the independent spin combinations. The
resulting coefficient matrices have full column rank in the
nonsingular kinematic regions specified below. Together with
the counting above, this establishes the completeness of the
leading-twist parametrizations in these regions. The explicit
Dirac projections and the relations between the TMD DiFFs and
the scalar coefficients are given in
Appendices~\ref{sec:diffs-projection} and
\ref{sec:diffs-coefficient-backup}, respectively.

\subsection{Unpolarized dihadron FFs}
After integrating Eq.~\eqref{e.Delta} over $k^+$, the corresponding quark-quark
correlator is defined as
\begin{align}
\Delta(z,\xi,k_T,R_T)
\equiv
\frac{1}{32z}\int d k^+ \Delta(k;P_h,R)\bigg|_{k^- = P_h^-/z},
\end{align}
which depends on the variables $z$, $\xi$, $k_T$, and
$R_T$ and serves as the starting point for defining the TMD DiFFs
after the Dirac decomposition of the correlator.
Following Ref.~\cite{Bacchetta:2002ux}, we use the prefactor $1/(32z)$.
The additional factor $1/8$ relative to the single-hadron prefactor
$1/(4z)$ comes from expressing the two-hadron phase space
$d^3\bm P_1/(2E_1)\,d^3\bm P_2/(2E_2)$ in terms of $P_h$ and
the internal variables $\xi$, $M_h^2$, and $\phi_R$, where $\phi_R$
is the azimuthal angle of $\bm R_T$.

Because $P_h^-$ defined in Eq.~\eqref{e.Phmu} is taken as the large momentum
component, the leading-twist TMD DiFFs for different hadron-pair spin states
can be projected from the corresponding correlation functions by using the
Dirac structures $\gamma^-$, $\gamma^-\gamma_5$, and
$i\sigma^{i-}\gamma_5$. The corresponding trace projections for an
unpolarized hadron pair are collected in
Appendix~\ref{sec:diffs-projection}.
The unpolarized correlator can be parametrized in terms of four leading-twist
TMD DiFFs as presented in Refs.~\cite{Bacchetta:2002ux,Bacchetta:2003vn},
\begin{align}
\Delta_U(z,\xi,k_T,R_T)
=&
\frac{1}{4\pi}\frac{1}{4}
\Bigg\{
D_1\slashed{n}_-
-G_1^\perp
\frac{\eps_{\mu\nu\rho\sigma}\gamma^\mu n_-^\nu k_T^\rho
R_T^\sigma}{M^2}\gamma_5
\nonumber\\
&\hspace{2em}
+H_1^{\sphericalangle}
\frac{
\mathrm{i}\sigma_{\mu\nu}\gamma_5 n_-^\mu
\epsilon_T^{\nu\alpha}R_{T\alpha}
}{M}
+H_1^\perp
\frac{
\mathrm{i}\sigma_{\mu\nu}\gamma_5 n_-^\mu
\epsilon_T^{\nu\alpha}k_{T\alpha}
}{M}
\Bigg\},\label{e.DeltaU_TMDs}
\end{align}
where the transverse antisymmetric tensor is defined as $\epsilon_T^{\mu\nu}
\equiv
\epsilon^{\mu\nu\rho\sigma}n_{+\rho}n_{-\sigma}.$
Here $D_1$ is the unpolarized DiFF and $G_1^\perp$ is the helicity-dependent
DiFF defined through the $\gamma^-\gamma_5$ projection. The functions
$H_1^{\sphericalangle}$ and
$H_1^\perp$ are chiral odd and denote the interference and Collins-like DiFFs
related to the relative transverse momentum $R_T$ and fragmenting quark
transverse momentum $k_T$, respectively.
For conciseness, the dependence of these TMD DiFFs on $z$, $\xi$, $k_T^2$,
$R_T^2$, and $k_T\cdot R_T$ is suppressed here and in the following.
Compared with Ref.~\cite{Bacchetta:2002ux}, we use the fixed mass
$M=M_1+M_2$ in place of $M_h$ in Eq.~\eqref{e.DeltaU_TMDs}.
We also interchange $k_T$ and $R_T$ in the $\gamma^-\gamma_5$
projection, writing $\epsilon_T^{\alpha\beta}k_{T\alpha}R_{T\beta}$.
This gives the opposite sign convention for $G_1^\perp$.

The letters $D$, $G$, and $H$ label the TMD DiFFs of unpolarized, longitudinally
polarized, and transversely polarized quarks,
respectively, and correspond to the Dirac structures
$\gamma^-$, $\gamma^-\gamma_5$, and
$i\sigma^{i-}\gamma_5$, respectively. The subscript $1$ denotes the TMD DiFFs at
leading twist. The
superscript $\perp$ indicates a structure involving $k_T$, whereas
$\sphericalangle$ indicates a structure involving $R_T$.

Taking the trace of the correlator with the corresponding Dirac matrices, the
TMD DiFFs can be expressed in terms of the scalar coefficients $C_i$ introduced
in Eq.~\eqref{e.DeltaU} as
\begin{align}
D_1(z,\xi,k_T,R_T)
=&
\frac{\pi}{4z}\int[\cdots]
\left[C_2+\frac{\xi}{2}C_3+\frac{1}{z}C_4\right],
\\
H_1^{\sphericalangle}(z,\xi,k_T,R_T)
=&
\frac{\pi}{4z}\int[\cdots]
\left[-C_7+\frac{1}{z}C_6\right],
\\
G_1^\perp(z,\xi,k_T,R_T)
=&
\frac{\pi}{4z}\int[\cdots]
\left[-C_8\right],
\\
H_1^\perp(z,\xi,k_T,R_T)
=&
\frac{\pi}{4z}\int[\cdots]
\left[-C_5-\frac{\xi}{2}C_6\right].
\end{align}
For simplicity, the shorthand integral is defined as
\begin{equation}
\int[\cdots]
\equiv
\int \dd k^2 \dd(2k\cdot P_h)
\delta\!\left(k^2-k_T^2+\frac{M_h^2}{z^2}
-\frac{2k\cdot P_h}{z}\right).
\end{equation}

The extended DiFFs are obtained by integrating the TMD correlator over the
transverse momentum of the fragmenting quark. For the unpolarized sector, we
define the $k_T$-integrated correlator as
\begin{align}
\Delta_U(z,\xi,R_T)
&\equiv
z^2 \int d^2\bm{k}_T\,
\Delta_U(z,\xi,k_T,R_T).\label{e.integratekT}
\end{align}
Here and in the following, the $k_T$ integration is understood
at the level of the regulated correlator, with a common
regularization that preserves rotational and reflection
symmetries in the transverse plane. In general, the transverse
momentum integral can be ultraviolet
divergent~\cite{Rogers:2024nhb}. We restrict ourselves to the
tensor decomposition and leave the soft subtraction, evolution,
and matching to renormalized collinear DiFFs for future studies.
The same integration is applied below to the correlators for the other
hadron-pair spin states. We refer to the functions in the $k_T$-integrated
correlator as
extended DiFFs to emphasize that their dependence on the internal variables
$\xi$ and $R_T^2$ remains explicit. This dependence is compatible with a
collinear description of the fragmentation process.
Because the integration is performed on the complete tensor decomposition, it
does not establish a one-to-one relation between
individual TMD and extended DiFFs. Instead,
the different tensor structures multiplying the TMD DiFFs can project onto the
same
$R_T$-dependent tensor structure that survives the integration and hence
contribute to a single extended DiFF.

For example, the two $H$-type terms in Eq.~\eqref{e.DeltaU_TMDs} differ only by
the transverse vectors $R_T$ and $k_T$. After integration over $k_T$, $R_T$ is
the only remaining transverse momentum. Suppressing their common Dirac and mass
factors, we obtain
\begin{align}
z^2\int d^2\bm k_T\,
\left[R_T^\alpha H_1^{\sphericalangle}+k_T^\alpha H_1^\perp\right]
&=R_T^\alpha\,z^2\int d^2\bm k_T\,
\left[H_1^{\sphericalangle}
+\frac{k_T\cdot R_T}{R_T^2}H_1^\perp\right].
\label{e.unpolarized-tensor-mixing}
\end{align}
The functions inside both integrals are TMD DiFFs. The coefficient of
$R_T^\alpha$ on the right defines the extended
$H_1^{\sphericalangle}$~\cite{Matevosyan:2018icf}. Only the part of the TMD
$H_1^\perp$ that is odd in $k_T\cdot R_T$ contributes to the extended
$H_1^{\sphericalangle}$ through the factor $(k_T\cdot R_T)/R_T^2$ in the
integrand.

After integrating Eq.~\eqref{e.DeltaU_TMDs} over $k_T$, we obtain two extended
DiFFs for an unpolarized hadron pair, and the corresponding correlator can be
written as
\begin{align}
\Delta_U(z,\xi,R_T)
&=
\frac{1}{4\pi}\frac{1}{4}
\Bigg[
D_1(z,\xi,R_T^2)\slashed{n}_-
+
H_1^{\sphericalangle}(z,\xi,R_T^2)
\frac{
\mathrm{i}\sigma_{\mu\nu}\gamma_5n_-^\mu
\epsilon_T^{\nu\alpha}R_{T\alpha}
}{M}
\Bigg].\label{e.extendedDiFFs-U}
\end{align}
The resulting extended DiFFs depend on $z$, $\xi$, and $R_T^2$. To make their
relation to the TMD DiFFs explicit, we decompose the dependence of a generic
TMD DiFF $F$ on the relative azimuthal angle as
\begin{align}
F(z,\xi,k_T^2,R_T^2,k_T\cdot R_T)
&=
F^e\bigl(z,\xi,k_T^2,R_T^2,(k_T\cdot R_T)^2\bigr)
+
\frac{k_T\cdot R_T}{M^2}
F^o\bigl(z,\xi,k_T^2,R_T^2,(k_T\cdot R_T)^2\bigr),
\label{e.evenodd-unpolarized}
\end{align}
where $F^e$ and $(k_T\cdot R_T/M^2)F^o$ are, respectively, the
parts of $F$ that are even and odd under the transformation
$k_T\cdot R_T\to -k_T\cdot R_T$. The coefficient
functions $F^e$ and $F^o$ depend on the scalar product only through
$(k_T\cdot R_T)^2$.
The two extended DiFFs in the correlator are
defined by
\begin{align}
D_1
&\equiv
D_1^e,
\\
H_1^{\sphericalangle}
&\equiv
H_1^{\sphericalangle\,e}
+
H_1^{\perp\,o(1)},
\label{e.unpolarized-extended-combinations}
\end{align}
where the integrated even part and the first transverse moment of the odd
coefficient are defined by
\begin{align}
F^e(z,\xi,R_T^2)
&\equiv
z^2
\int d^2\bm{k}_T\,
F^e\bigl(z,\xi,k_T^2,R_T^2,(k_T\cdot R_T)^2\bigr), \label{e.Fe}
\\
F^{o(1)}(z,\xi,R_T^2)
&\equiv
z^2
\frac{1}{M^2 R_T^2}
\int d^2\bm{k}_T\,
(k_T\cdot R_T)^2
F^o\bigl(z,\xi,k_T^2,R_T^2,(k_T\cdot R_T)^2\bigr).
\label{e.rank1-moments}
\end{align}
Further integration over the hadron-pair invariant mass can yield
invariant-mass-integrated DiFFs. This additional integration is not
performed in the present calculation.

\subsection{Single-polarized dihadron FFs}
\label{s.single-polarized-diffs}

We next consider the case in which only one hadron in the pair is polarized.
For definiteness, the spin vector is chosen to be that of $h_1$.
For a polarized $h_1$, the longitudinally polarized sector contains four TMD
DiFFs and the transversely polarized sector contains eight, as counted in
Table~\ref{tab:diff-counts}. We first present the correlator parametrization in
terms of these 12 TMD DiFFs and then give the corresponding $k_T$-integrated
parametrization in terms of six extended DiFFs, together with their definitions.
At leading twist, the correlator is given by
\begin{align}
\Delta_{S_1}
(z,\xi,k_T,R_T,S_1)
&=
\frac{1}{4\pi}\frac{1}{4}
\Bigg\{
\frac{\epsilon_T^{\rho\sigma}R_{T\rho}S_{1T\sigma}}{M}
D_{1T}^{\sphericalangle}
\slashed{n}_-
+
\frac{\epsilon_T^{\rho\sigma}k_{T\rho}S_{1T\sigma}}{M}
D_{1T}^{\perp}
\slashed{n}_-
\nonumber\\
&\quad
+
\frac{S_{1L}\epsilon_T^{\rho\sigma}k_{T\rho}R_{T\sigma}}{M^2}
D_{1L}^{\perp\sphericalangle}
\slashed{n}_-
+
S_{1L}G_{1L}\gamma_5\slashed{n}_-
\nonumber\\
&\quad
+
\frac{R_T\cdot S_{1T}}{M}
G_{1T}^{\sphericalangle}
\gamma_5\slashed{n}_-
+
\frac{k_T\cdot S_{1T}}{M}
G_{1T}^{\perp}
\gamma_5\slashed{n}_-
\nonumber\\
&\quad
+
H_{1L}^{\sphericalangle}\,
S_{1L}\,
\frac{
\mathrm{i}\sigma_{\mu\nu}\gamma_5 n_-^{\mu}
R_T^{\nu}
}{M}
+
H_{1L}^{\perp}\,
S_{1L}\,
\frac{
\mathrm{i}\sigma_{\mu\nu}\gamma_5 n_-^{\mu}
k_T^{\nu}
}{M}
\nonumber\\
&\quad
+
H_{1T}^{\sphericalangle\sphericalangle}\,
\frac{
\mathrm{i}\sigma_{\mu\nu}\gamma_5 n_-^{\mu}
R_T^{\nu\alpha}S_{1T\alpha}
}{M^2}
+
H_{1T}^{\sphericalangle\perp}\,
\frac{
(R_T\cdot S_{1T})
\mathrm{i}\sigma_{\mu\nu}\gamma_5 n_-^{\mu}
k_T^{\nu}
}{M^2}
\nonumber\\
&\quad
+
H_{1T}^{\perp\sphericalangle}\,
\frac{
(k_T\cdot S_{1T})
\mathrm{i}\sigma_{\mu\nu}\gamma_5 n_-^{\mu}
R_T^{\nu}
}{M^2}
+
H_{1T}^{\perp\perp}\,
\frac{
\mathrm{i}\sigma_{\mu\nu}\gamma_5 n_-^{\mu}
k_T^{\nu\alpha}S_{1T\alpha}
}{M^2}
\Bigg\},\label{e.DiFFspol1}
\end{align}
where the subscripts $L$ and $T$
indicate the longitudinally and transversely polarized states of the hadron
$h_1$, respectively.
The superscripts specify the transverse momenta entering the corresponding
tensor structure. Each $\sphericalangle$ represents one factor of $R_T$,
whereas each $\perp$ represents one factor of $k_T$, and these symbols are
read from left to right in the order in which the momentum factors occur.
For example, $H_{1T}^{\sphericalangle\perp}$ multiplies a structure
containing first $R_T$ and then $k_T$,
while $H_{1T}^{\perp\sphericalangle}$ accompanies the ordered combination of
$k_T$ and $R_T$. The repeated superscripts of these TMD DiFFs indicate the
factors including a higher-rank tensor, i.e., $k_T^{\mu\alpha}$,
$k_T^{\mu\nu\rho}$, $R_T^{\mu\alpha}$, and $R_T^{\mu\nu\rho}$. Thus
$H_{1T}^{\sphericalangle\sphericalangle}$ multiplies a tensor structure
involving the rank-two tensor $R_T^{\mu\alpha}$, while
$H_{1T}^{\perp\perp}$ multiplies one involving the rank-two tensor
$k_T^{\mu\alpha}$. These higher-rank combinations, such as
$k_T^{\mu\nu}$ and $k_T^{\mu\nu\rho}$, are completely symmetric and
traceless tensors defined as
\begin{align}
k_T^{ij}
&=k_T^i k_T^j-\frac{1}{2}k_T^2g_T^{ij},
\label{e.kTij}\\
k_T^{ijk}
&=k_T^i k_T^j k_T^k
-\frac{1}{4}k_T^2
\left(
g_T^{ij}k_T^k+g_T^{ik}k_T^j+g_T^{jk}k_T^i
\right).\label{e.kTijk}
\end{align}
The corresponding tensors $R_T$ carrying multiple transverse indices are defined
analogously by replacing $k_T$ with $R_T$ in Eqs.~\eqref{e.kTij}
and~\eqref{e.kTijk}.
For a polarized $h_2$, the parametrization of $\Delta_{S_2}$
is obtained by replacing $S_{1L}$ and $S_{1T}$ with $S_{2L}$
and $S_{2T}$, respectively, and introducing an independent
set of DiFFs. Here we keep the hadron labels fixed, so that
$R_T$ and $\xi$ remain unchanged.
Thus, the single-polarized
sector contains 12 distinct tensor structures and 24 independent TMD DiFFs
when the functions associated with polarization of $h_1$ and $h_2$ are
counted separately.

In Eq.~\eqref{e.DiFFspol1}, the $H$-type contribution linear in $S_{1T}$ is
parametrized using four tensor structures involving $k_T$ and $R_T$. The term
proportional to $S_{1T}^{\mu}$ is absorbed into the coefficients of these four
structures using Eq.~\eqref{e.single-polarized-eliminate-spin}. This
parametrization is adopted for noncollinear $k_T$ and $R_T$ with $k_T\cdot
R_T\ne0$. Alternative parametrizations that include an explicit $S_{1T}^{\mu}$
structure and eliminate one of the rank-two tensor structures are given in
Appendix~\ref{sec:alternative-single-polarized-parametrizations}.

Applying the integration in Eq.~\eqref{e.integratekT} gives six extended DiFFs
for a hadron pair with polarized $h_1$ and unpolarized $h_2$, with two
corresponding to longitudinal polarization of $h_1$ and four to transverse
polarization of $h_1$. The corresponding correlator is parametrized as
\begin{align}
\Delta_{S_1}(z,\xi,R_T,S_1)
&=
\frac{1}{4\pi}\frac{1}{4}
\Bigg\{
\frac{\epsilon_T^{\rho\sigma}R_{T\rho}S_{1T\sigma}}{M}
D_{1T}^{\sphericalangle}(z,\xi,R_T^2)
\slashed{n}_-
\nonumber\\*
&\quad
+
S_{1L}G_{1L}(z,\xi,R_T^2)\gamma_5\slashed{n}_-
+
\frac{R_T\cdot S_{1T}}{M}
G_{1T}^{\sphericalangle}(z,\xi,R_T^2)
\gamma_5\slashed{n}_-
\nonumber\\*
&\quad
+
H_{1T}(z,\xi,R_T^2)\,
\mathrm{i}\sigma_{\mu\nu}\gamma_5n_-^\mu
S_{1T}^{\nu}
+
H_{1L}^{\sphericalangle}(z,\xi,R_T^2)\,
S_{1L}
\frac{
\mathrm{i}\sigma_{\mu\nu}\gamma_5n_-^\mu
R_T^{\nu}
}{M}
\nonumber\\*
&\quad
+
H_{1T}^{\sphericalangle\sphericalangle}(z,\xi,R_T^2)
\frac{
\mathrm{i}\sigma_{\mu\nu}\gamma_5n_-^\mu
R_T^{\nu\alpha}S_{1T\alpha}
}{M^2}
\Bigg\}.\label{e.extendedDiFFs-single}
\end{align}
For these extended DiFFs, we use the notation convention introduced for the
TMD DiFFs in Eq.~\eqref{e.DiFFspol1}.
After integration over $k_T$, the $H$-type contribution linear in $S_{1T}$ is
parametrized by the extended DiFFs $H_{1T}$ and
$H_{1T}^{\sphericalangle\sphericalangle}$, which multiply the structures
proportional to $S_{1T}^{\mu}$ and $R_T^{\mu\nu}S_{1T\nu}$, respectively.
For a heavy--light hadron pair, an analogous decomposition in terms
of $R_T$ has been discussed for the case in which only the polarization
of the heavy hadron is analyzed~\cite{vonKuk:2026wmz}.

The correlator for a polarized $h_2$ has an analogous parametrization with an
independent set of six functions. The single-polarized correlators are thus
described by 12 independent extended DiFFs in total.
With the decomposition and transverse moments defined in
Eqs.~\eqref{e.evenodd-unpolarized}--\eqref{e.rank1-moments}, the extended DiFFs
are given by the following combinations,
\begin{align}
D_{1T}^{\sphericalangle}
&\equiv
D_{1T}^{\sphericalangle\,e}
+D_{1T}^{\perp\,o(1)},
\\
G_{1L}
&\equiv
G_{1L}^{e},
\\
G_{1T}^{\sphericalangle}
&\equiv
G_{1T}^{\sphericalangle\,e}
+G_{1T}^{\perp\,o(1)},
\\
H_{1T}
&\equiv
\frac{R_T^2}{2M^2}
\left(
H_{1T}^{\sphericalangle\perp\,o(1)}
+H_{1T}^{\perp\sphericalangle\,o(1)}
\right),
\\
H_{1L}^{\sphericalangle}
&\equiv
H_{1L}^{\sphericalangle\,e}
+H_{1L}^{\perp\,o(1)},
\\
H_{1T}^{\sphericalangle\sphericalangle}
&\equiv
H_{1T}^{\sphericalangle\sphericalangle\,e}
+H_{1T}^{\sphericalangle\perp\,o(1)}
+H_{1T}^{\perp\sphericalangle\,o(1)}
+H_{1T}^{\perp\perp\,e(2,R)},
\label{e.single-extended-combinations}
\end{align}
where the rank-one moment has been defined in Eq.~\eqref{e.rank1-moments}, and
the rank-two moment of a generic TMD DiFF $F$ is defined  by
\begin{align}
F^{e(2,R)}(z,\xi,R_T^2)
&\equiv
z^2
\frac{2}{(R_T^2)^2}
\int d^2\bm{k}_T\,
k_T^{\mu\nu}R_{T\mu\nu}
F^e
\bigl(z,\xi,k_T^2,R_T^2,(k_T\cdot R_T)^2\bigr).
\label{e.single-ranktwo-moment}
\end{align}
This definition assumes $R_T\ne0$, as do the higher-rank moment definitions
below.
As shown in Appendix~\ref{sec:diffs-coefficient-backup}, the expressions for the
four $H$-type TMD DiFFs associated with $S_{1T}$ contain inverse powers of
$k_T\cdot R_T$. To obtain each extended DiFF, the contributing TMD functions and
their momentum factors are combined and simplified before integration over
$k_T$. The corresponding transverse moments can be evaluated separately when
their integrals converge.
For example, the two extended DiFFs for a transversely polarized $h_1$ can
equivalently be written as the following common integrals,
\begingroup
\begin{align}
H_{1T}(z,\xi,R_T^2)
&=z^2\int d^2\bm{k}_T\,
\frac{k_T\cdot R_T}{2M^2}
\left(H_{1T}^{\sphericalangle\perp}+H_{1T}^{\perp\sphericalangle}\right),
\\
H_{1T}^{\sphericalangle\sphericalangle}(z,\xi,R_T^2)
&=z^2\int d^2\bm{k}_T\,
\Bigg[H_{1T}^{\sphericalangle\sphericalangle}
+\frac{k_T\cdot R_T}{R_T^2}
\left(H_{1T}^{\sphericalangle\perp}+H_{1T}^{\perp\sphericalangle}\right)
+\frac{2(k_T\cdot R_T)^2-R_T^2k_T^2}{(R_T^2)^2}
H_{1T}^{\perp\perp}\Bigg].
\end{align}
\endgroup
In each case the complete integrand is simplified before integration; the
separated terms need not have finite integrals.

\subsection{Double-polarized dihadron FFs}
\label{s.double-polarized-diffs}

Compared with the unpolarized and single-polarized cases, the double-polarized
contribution involves more combinations of the hadron spin components. The $LL$,
$LT$, $TL$, and $TT$ polarized sectors contain 4, 8, 8, and 16 TMD DiFFs,
respectively. Applying the Dirac projections given in
Appendix~\ref{sec:diffs-projection}, we obtain the following parametrization in
terms of 36 leading-twist TMD DiFFs,
\begin{align}
&\Delta_{S_1S_2}
(z,\xi,k_T,R_T,S_1,S_2)
\nonumber\\*
\quad& =
\frac{1}{4\pi}\frac{1}{4}
\Bigg\{
D_{1LL}S_{1L}S_{2L}\slashed{n}_-
+
D_{1LT}^{\sphericalangle}S_{1L}
\frac{R_T\cdot S_{2T}}{M}\slashed{n}_-
+
D_{1LT}^{\perp}S_{1L}
\frac{k_T\cdot S_{2T}}{M}\slashed{n}_-
\nonumber\\
&\quad
+
D_{1TL}^{\sphericalangle}S_{2L}
\frac{R_T\cdot S_{1T}}{M}\slashed{n}_-
+
D_{1TL}^{\perp}S_{2L}
\frac{k_T\cdot S_{1T}}{M}\slashed{n}_-
\nonumber\\
&\quad
+
D_{1TT}^{\sphericalangle\sphericalangle}
\frac{
R_T^{\alpha\beta}S_{1T\alpha}S_{2T\beta}
}{M^2}
\slashed{n}_-
+
D_{1TT}^{\perp\sphericalangle}
\frac{
(k_T\cdot S_{1T})(R_T\cdot S_{2T})
}{M^2}
\slashed{n}_-
\nonumber\\
&\quad
+
D_{1TT}^{\sphericalangle\perp}
\frac{
(R_T\cdot S_{1T})(k_T\cdot S_{2T})
}{M^2}
\slashed{n}_-
+
D_{1TT}^{\perp\perp}
\frac{
k_T^{\alpha\beta}S_{1T\alpha}S_{2T\beta}
}{M^2}
\slashed{n}_-
\nonumber\\
&\quad
+
G_{1LL}^{\sphericalangle\perp}
S_{1L}S_{2L}
\frac{
\epsilon_T^{\alpha\beta}R_{T\alpha}k_{T\beta}
}{M^2}
\gamma_5\slashed{n}_-
+
G_{1LT}^{\sphericalangle}
S_{1L}
\frac{
\epsilon_T^{\alpha\beta}R_{T\alpha}S_{2T\beta}
}{M}
\gamma_5\slashed{n}_-
+
G_{1LT}^{\perp}
S_{1L}
\frac{
\epsilon_T^{\alpha\beta}k_{T\alpha}S_{2T\beta}
}{M}
\gamma_5\slashed{n}_-
\nonumber\\
&\quad
+
G_{1TL}^{\sphericalangle}
S_{2L}
\frac{
\epsilon_T^{\alpha\beta}R_{T\alpha}S_{1T\beta}
}{M}
\gamma_5\slashed{n}_-
+
G_{1TL}^{\perp}
S_{2L}
\frac{
\epsilon_T^{\alpha\beta}k_{T\alpha}S_{1T\beta}
}{M}
\gamma_5\slashed{n}_-
\nonumber\\
&\quad
+
G_{1TT}^{\sphericalangle\sphericalangle}
\frac{
R_T^{\rho\alpha}S_{1T\rho}
\epsilon_{T\alpha}{}^{\beta}S_{2T\beta}
}{M^2}
\gamma_5\slashed{n}_-
+
G_{1TT}^{\sphericalangle\perp}
\frac{
(R_T\cdot S_{1T})
\epsilon_T^{\alpha\beta}k_{T\alpha}S_{2T\beta}
}{M^2}
\gamma_5\slashed{n}_-
\nonumber\\
&\quad
+
G_{1TT}^{\perp\sphericalangle}
\frac{
(k_T\cdot S_{1T})
\epsilon_T^{\alpha\beta}R_{T\alpha}S_{2T\beta}
}{M^2}
\gamma_5\slashed{n}_-
+
G_{1TT}^{\perp\perp}
\frac{
k_T^{\rho\alpha}S_{1T\rho}
\epsilon_{T\alpha}{}^{\beta}S_{2T\beta}
}{M^2}
\gamma_5\slashed{n}_-
\nonumber\\
&\quad
+
H_{1LL}^{\sphericalangle}
S_{1L}S_{2L}
\frac{
\mathrm{i}\sigma_{\mu\nu}\gamma_5 n_-^{\mu}
\epsilon_T^{\nu\alpha}R_{T\alpha}
}{M}
+
H_{1LL}^{\perp}
S_{1L}S_{2L}
\frac{
\mathrm{i}\sigma_{\mu\nu}\gamma_5 n_-^{\mu}
\epsilon_T^{\nu\alpha}k_{T\alpha}
}{M}
\nonumber\\
&\quad
+
H_{1LT}^{\sphericalangle\sphericalangle}
S_{1L}
\frac{
\mathrm{i}\sigma_{\mu\nu}\gamma_5
\epsilon_{T\alpha}{}^{\mu}
R_T^{\rho\alpha}S_{2T\rho}n_-^{\nu}
}{M^2}
+
H_{1LT}^{\perp\sphericalangle}
S_{1L}
\frac{
(k_T\cdot S_{2T})
\mathrm{i}\sigma_{\mu\nu}\gamma_5 n_-^{\mu}
\epsilon_T^{\nu\alpha}R_{T\alpha}
}{M^2}
\nonumber\\
&\quad
+
H_{1LT}^{\sphericalangle\perp}
S_{1L}
\frac{
(R_T\cdot S_{2T})
\mathrm{i}\sigma_{\mu\nu}\gamma_5 n_-^{\mu}
\epsilon_T^{\nu\alpha}k_{T\alpha}
}{M^2}
+
H_{1LT}^{\perp\perp}
S_{1L}
\frac{
\mathrm{i}\sigma_{\mu\nu}\gamma_5
\epsilon_{T\alpha}{}^{\mu}
k_T^{\rho\alpha}S_{2T\rho}n_-^{\nu}
}{M^2}
\nonumber\\
&\quad
+
H_{1TL}^{\sphericalangle\sphericalangle}
S_{2L}
\frac{
\mathrm{i}\sigma_{\mu\nu}\gamma_5
\epsilon_{T\alpha}{}^{\mu}
R_T^{\rho\alpha}S_{1T\rho}n_-^{\nu}
}{M^2}
+
H_{1TL}^{\perp\sphericalangle}
S_{2L}
\frac{
(k_T\cdot S_{1T})
\mathrm{i}\sigma_{\mu\nu}\gamma_5 n_-^{\mu}
\epsilon_T^{\nu\alpha}R_{T\alpha}
}{M^2}
\nonumber\\
&\quad
+
H_{1TL}^{\sphericalangle\perp}
S_{2L}
\frac{
(R_T\cdot S_{1T})
\mathrm{i}\sigma_{\mu\nu}\gamma_5 n_-^{\mu}
\epsilon_T^{\nu\alpha}k_{T\alpha}
}{M^2}
+
H_{1TL}^{\perp\perp}
S_{2L}
\frac{
\mathrm{i}\sigma_{\mu\nu}\gamma_5
\epsilon_{T\alpha}{}^{\mu}
k_T^{\rho\alpha}S_{1T\rho}n_-^{\nu}
}{M^2}
\nonumber\\
&\quad
+
H_{1TT}^{\sphericalangle\sphericalangle\sphericalangle}
\frac{
\mathrm{i}\sigma_{\mu\nu}\gamma_5
\epsilon_{T\alpha}{}^{\mu}
R_T^{\rho\sigma\alpha}S_{1T\rho}S_{2T\sigma}n_-^{\nu}
}{M^3}
+
H_{1TT}^{2\perp\sphericalangle\sphericalangle}
\frac{
(k_T\cdot S_{2T})
\mathrm{i}\sigma_{\mu\nu}\gamma_5
\epsilon_{T\alpha}{}^{\mu}
R_T^{\rho\alpha}S_{1T\rho}n_-^{\nu}
}{M^3}
\nonumber\\
&\quad
+
H_{1TT}^{1\perp\sphericalangle\sphericalangle}
\frac{
(k_T\cdot S_{1T})
\mathrm{i}\sigma_{\mu\nu}\gamma_5
\epsilon_{T\alpha}{}^{\mu}
R_T^{\sigma\alpha}S_{2T\sigma}n_-^{\nu}
}{M^3}
+
H_{1TT}^{\perp\perp\sphericalangle}
\frac{
\mathrm{i}\sigma_{\mu\nu}\gamma_5 n_-^{\mu}
k_T^{\rho\sigma}S_{1T\rho}S_{2T\sigma}
\epsilon_T^{\nu\alpha}R_{T\alpha}
}{M^3}
\nonumber\\
&\quad
+
H_{1TT}^{\sphericalangle\sphericalangle\perp}
\frac{
\mathrm{i}\sigma_{\mu\nu}\gamma_5 n_-^{\mu}
R_T^{\rho\sigma}S_{1T\rho}S_{2T\sigma}
\epsilon_T^{\nu\alpha}k_{T\alpha}
}{M^3}
+
H_{1TT}^{1\sphericalangle\perp\perp}
\frac{
(R_T\cdot S_{1T})
\mathrm{i}\sigma_{\mu\nu}\gamma_5
\epsilon_{T\alpha}{}^{\mu}
k_T^{\sigma\alpha}S_{2T\sigma}n_-^{\nu}
}{M^3}
\nonumber\\
&\quad
+
H_{1TT}^{2\sphericalangle\perp\perp}
\frac{
(R_T\cdot S_{2T})
\mathrm{i}\sigma_{\mu\nu}\gamma_5
\epsilon_{T\alpha}{}^{\mu}
k_T^{\rho\alpha}S_{1T\rho}n_-^{\nu}
}{M^3}
+
H_{1TT}^{\perp\perp\perp}
\frac{
\mathrm{i}\sigma_{\mu\nu}\gamma_5
\epsilon_{T\alpha}{}^{\mu}
k_T^{\rho\sigma\alpha}S_{1T\rho}S_{2T\sigma}n_-^{\nu}
}{M^3}
\Bigg\},\label{e.DiFFspol2}
\end{align}
where the first and second labels in the subscripts refer to the polarization of
$h_1$ and $h_2$, respectively.
For noncollinear $k_T$ and $R_T$, the parametrization in
Eq.~\eqref{e.DiFFspol2} requires $k_T\cdot R_T\ne0$ for the
$D_{1TT}$-, $G_{1TT}$-, $H_{1LT}$-, and $H_{1TL}$-type terms
and $4(k_T\cdot R_T)^2-R_T^2k_T^2\ne0$ for the
$H_{1TT}$-type terms.
These conditions ensure that the terms multiplying the
corresponding DiFFs are linearly independent.
We adopt the same naming conventions for the double-polarized TMD DiFFs as
for the unpolarized and single-polarized cases. In particular, we add the
superscripts $1$ and $2$ to the $H_{1TT}$-type functions to distinguish
structures with the same transverse-momentum sequence. Here the superscripts $1$
and $2$ indicate that the accompanying scalar product involves $S_{1T}$ and
$S_{2T}$, respectively. For instance, the Lorentz structure multiplying
$H_{1TT}^{1\sphericalangle\perp\perp}$ involves $R_T\cdot S_{1T}$,
whereas that multiplying $H_{1TT}^{2\sphericalangle\perp\perp}$ involves
$R_T\cdot S_{2T}$.

Integrating the double-polarized correlator~\eqref{e.DiFFspol2} over $k_T$ gives
18 extended DiFFs, with two, four, four, and eight functions corresponding to
the $LL$, $LT$, $TL$, and $TT$ polarization combinations of the two hadrons,
respectively. The accompanying tensor structures are constructed from $R_T$ and
the polarization components of the two hadrons. Following the $D$-, $G$-, and
$H$-type classification used for the TMD DiFFs, we write the resulting
correlator as
\begin{align}
&\Delta_{S_1S_2}(z,\xi,R_T,S_1,S_2)
\nonumber\\*
&=
\frac{1}{4\pi}\frac{1}{4}
\Bigg\{
D_{1LL}(z,\xi,R_T^2)\,
S_{1L}S_{2L}\slashed{n}_-
\;+\;
D_{1LT}^{\sphericalangle}(z,\xi,R_T^2)\,
S_{1L}\frac{R_T\cdot S_{2T}}{M}\slashed{n}_-
\nonumber\\
&\quad +
D_{1TL}^{\sphericalangle}(z,\xi,R_T^2)\,
S_{2L}\frac{R_T\cdot S_{1T}}{M}\slashed{n}_-
\;+\;
D_{1TT}(z,\xi,R_T^2)\,
(S_{1T}\cdot S_{2T})\slashed{n}_-
\nonumber\\
&\quad +
D_{1TT}^{\sphericalangle\sphericalangle}(z,\xi,R_T^2)\,
\frac{R_T^{\alpha\beta}S_{1T\alpha}S_{2T\beta}}{M^2}
\slashed{n}_-
\nonumber\\[4pt]
&\quad +
G_{1LT}^{\sphericalangle}(z,\xi,R_T^2)\,
S_{1L}
\frac{\epsilon_T^{\alpha\beta}R_{T\alpha}S_{2T\beta}}{M}
\gamma_5\slashed{n}_-
\;+\;
G_{1TL}^{\sphericalangle}(z,\xi,R_T^2)\,
S_{2L}
\frac{\epsilon_T^{\alpha\beta}R_{T\alpha}S_{1T\beta}}{M}
\gamma_5\slashed{n}_-
\nonumber\\
&\quad +
G_{1TT}(z,\xi,R_T^2)\,
\epsilon_T^{\alpha\beta}S_{1T\alpha}S_{2T\beta}
\gamma_5\slashed{n}_-
\;+\;
G_{1TT}^{\sphericalangle\sphericalangle}(z,\xi,R_T^2)\,
\frac{
R_T^{\rho\alpha}S_{1T\rho}
\epsilon_{T\alpha\beta}S_{2T}^{\beta}
}{M^2}
\gamma_5\slashed{n}_-
\nonumber\\[4pt]
&\quad +
H_{1LL}^{\sphericalangle}(z,\xi,R_T^2)\,
S_{1L}S_{2L}\,
\frac{
\mathrm{i}\sigma_{\mu\nu}\gamma_5n_-^\mu
\epsilon_T^{\nu\alpha}R_{T\alpha}
}{M}
\;+\;
H_{1LT}(z,\xi,R_T^2)\,
S_{1L}\,
\mathrm{i}\sigma_{\mu\nu}\gamma_5n_-^\mu
\epsilon_T^{\nu\alpha}S_{2T\alpha}
\nonumber\\
&\quad +
H_{1TL}(z,\xi,R_T^2)\,
S_{2L}\,
\mathrm{i}\sigma_{\mu\nu}\gamma_5n_-^\mu
\epsilon_T^{\nu\alpha}S_{1T\alpha}
\;+\;
H_{1LT}^{\sphericalangle\sphericalangle}(z,\xi,R_T^2)\,
S_{1L}\,
\frac{
\mathrm{i}\sigma_{\mu\nu}\gamma_5n_-^\mu
\epsilon_T^{\nu\alpha}R_{T\alpha\rho}S_{2T}^{\rho}
}{M^2}
\nonumber\\
&\quad +
H_{1TL}^{\sphericalangle\sphericalangle}(z,\xi,R_T^2)\,
S_{2L}\,
\frac{
\mathrm{i}\sigma_{\mu\nu}\gamma_5n_-^\mu
\epsilon_T^{\nu\alpha}R_{T\alpha\rho}S_{1T}^{\rho}
}{M^2}
\;+\;
H_{1TT}^{\sphericalangle}(z,\xi,R_T^2)\,
(S_{1T}\cdot S_{2T})\,
\frac{
\mathrm{i}\sigma_{\mu\nu}\gamma_5n_-^\mu
\epsilon_T^{\nu\alpha}R_{T\alpha}
}{M}
\nonumber\\
&\quad +
H_{1TT}^{2\sphericalangle}(z,\xi,R_T^2)\,
\frac{R_T\cdot S_{2T}}{M}\,
\mathrm{i}\sigma_{\mu\nu}\gamma_5n_-^\mu
\epsilon_T^{\nu\alpha}S_{1T\alpha}
\;+\;
H_{1TT}^{1\sphericalangle}(z,\xi,R_T^2)\,
\frac{R_T\cdot S_{1T}}{M}\,
\mathrm{i}\sigma_{\mu\nu}\gamma_5n_-^\mu
\epsilon_T^{\nu\alpha}S_{2T\alpha}
\nonumber\\
&\quad +
H_{1TT}^{\sphericalangle\sphericalangle\sphericalangle}
(z,\xi,R_T^2)\,
\frac{
\mathrm{i}\sigma_{\mu\nu}\gamma_5
n_-^\mu
\epsilon_T^{\nu\alpha}
R_{T\alpha\rho\sigma}S_{1T}^{\rho}S_{2T}^{\sigma}
}{M^3}
\Bigg\}.\label{e.extendedDiFFs-double}
\end{align}

Although we follow the notation convention used for the TMD DiFFs in
Eq.~\eqref{e.DiFFspol2},
these extended DiFFs are independent coefficients of the tensor structures
remaining after
the integration and are not identified with individual TMD coefficients
carrying the same labels.
The $D$-type extended DiFFs are given by
\begin{align}
D_{1LL}
&\equiv
D_{1LL}^{e},
\\
D_{1LT}^{\sphericalangle}
&\equiv
D_{1LT}^{\sphericalangle\,e}
+
D_{1LT}^{\perp\,o(1)},
\\
D_{1TL}^{\sphericalangle}
&\equiv
D_{1TL}^{\sphericalangle\,e}
+
D_{1TL}^{\perp\,o(1)},
\\
D_{1TT}
&\equiv
\frac{R_T^2}{2M^2}
\left(
D_{1TT}^{\perp\sphericalangle\,o(1)}
+
D_{1TT}^{\sphericalangle\perp\,o(1)}
\right),
\\
D_{1TT}^{\sphericalangle\sphericalangle}
&\equiv
D_{1TT}^{\sphericalangle\sphericalangle\,e}
+
D_{1TT}^{\perp\sphericalangle\,o(1)}
+
D_{1TT}^{\sphericalangle\perp\,o(1)}
+
D_{1TT}^{\perp\perp\,e(2,R)}.
\label{e.double-D1-extended-combinations}
\end{align}
The four $G$-type extended DiFFs are given by
\begin{align}
G_{1LT}^{\sphericalangle}
&\equiv
G_{1LT}^{\sphericalangle\,e}
+
G_{1LT}^{\perp\,o(1)},
\\
G_{1TL}^{\sphericalangle}
&\equiv
G_{1TL}^{\sphericalangle\,e}
+
G_{1TL}^{\perp\,o(1)},
\\
G_{1TT}
&\equiv
\frac{R_T^2}{2M^2}
\left(
G_{1TT}^{\sphericalangle\perp\,o(1)}
+
G_{1TT}^{\perp\sphericalangle\,o(1)}
\right),
\\
G_{1TT}^{\sphericalangle\sphericalangle}
&\equiv
G_{1TT}^{\sphericalangle\sphericalangle\,e}
+
G_{1TT}^{\sphericalangle\perp\,o(1)}
+
G_{1TT}^{\perp\sphericalangle\,o(1)}
+
G_{1TT}^{\perp\perp\,e(2,R)}.
\label{e.double-G1-extended-combinations}
\end{align}
The nine $H$-type extended DiFFs are given by
\begin{align}
H_{1LL}^{\sphericalangle}
&\equiv
H_{1LL}^{\sphericalangle\,e}
+
H_{1LL}^{\perp\,o(1)},
\label{e.double-H1LL-extended-combination}
\\
H_{1LT}
&\equiv
\frac{R_T^2}{2M^2}
\left(
H_{1LT}^{\perp\sphericalangle\,o(1)}
+
H_{1LT}^{\sphericalangle\perp\,o(1)}
\right),
\\
H_{1LT}^{\sphericalangle\sphericalangle}
&\equiv
H_{1LT}^{\sphericalangle\sphericalangle\,e}
+
H_{1LT}^{\perp\sphericalangle\,o(1)}
+
H_{1LT}^{\sphericalangle\perp\,o(1)}
+
H_{1LT}^{\perp\perp\,e(2,R)},
\\
H_{1TL}
&\equiv
\frac{R_T^2}{2M^2}
\left(
H_{1TL}^{\perp\sphericalangle\,o(1)}
+
H_{1TL}^{\sphericalangle\perp\,o(1)}
\right),
\\
H_{1TL}^{\sphericalangle\sphericalangle}
&\equiv
H_{1TL}^{\sphericalangle\sphericalangle\,e}
+
H_{1TL}^{\perp\sphericalangle\,o(1)}
+
H_{1TL}^{\sphericalangle\perp\,o(1)}
+
H_{1TL}^{\perp\perp\,e(2,R)},
\\
H_{1TT}^{\sphericalangle}
&\equiv
\frac{R_T^2}{4M^2}
\left[
H_{1TT}^{2\perp\sphericalangle\sphericalangle\,o(1)}
+
H_{1TT}^{1\perp\sphericalangle\sphericalangle\,o(1)}
-
H_{1TT}^{\perp\perp\sphericalangle\,e(2,R)}
-
H_{1TT}^{\sphericalangle\sphericalangle\perp\,o(1)}
\right.
\nonumber\\*
&\quad
\left.
+
H_{1TT}^{1\sphericalangle\perp\perp\,e(2,R)}
+
H_{1TT}^{2\sphericalangle\perp\perp\,e(2,R)}
\right],
\\
H_{1TT}^{2\sphericalangle}
&\equiv
\frac{R_T^2}{4M^2}
\left[
-
H_{1TT}^{2\perp\sphericalangle\sphericalangle\,o(1)}
+
H_{1TT}^{1\perp\sphericalangle\sphericalangle\,o(1)}
+
H_{1TT}^{\perp\perp\sphericalangle\,e(2,R)}
+
H_{1TT}^{\sphericalangle\sphericalangle\perp\,o(1)}
\right.
\nonumber\\*
&\quad
\left.
+
H_{1TT}^{1\sphericalangle\perp\perp\,e(2,R)}
-
H_{1TT}^{2\sphericalangle\perp\perp\,e(2,R)}
\right],
\\
H_{1TT}^{1\sphericalangle}
&\equiv
\frac{R_T^2}{4M^2}
\left[
H_{1TT}^{2\perp\sphericalangle\sphericalangle\,o(1)}
-
H_{1TT}^{1\perp\sphericalangle\sphericalangle\,o(1)}
+
H_{1TT}^{\perp\perp\sphericalangle\,e(2,R)}
+
H_{1TT}^{\sphericalangle\sphericalangle\perp\,o(1)}
\right.
\nonumber\\*
&\quad
\left.
-
H_{1TT}^{1\sphericalangle\perp\perp\,e(2,R)}
+
H_{1TT}^{2\sphericalangle\perp\perp\,e(2,R)}
\right],
\\
H_{1TT}^{\sphericalangle\sphericalangle\sphericalangle}
&\equiv
H_{1TT}^{\sphericalangle\sphericalangle\sphericalangle\,e}
+
H_{1TT}^{2\perp\sphericalangle\sphericalangle\,o(1)}
+
H_{1TT}^{1\perp\sphericalangle\sphericalangle\,o(1)}
+
H_{1TT}^{\perp\perp\sphericalangle\,e(2,R)}
\nonumber\\*
&\quad
+
H_{1TT}^{\sphericalangle\sphericalangle\perp\,o(1)}
+
H_{1TT}^{1\sphericalangle\perp\perp\,e(2,R)}
+
H_{1TT}^{2\sphericalangle\perp\perp\,e(2,R)}
+
H_{1TT}^{\perp\perp\perp\,o(3,R)}.
\label{e.double-H1TT-extended-combinations}
\end{align}
The rank-one and rank-two transverse moments are defined in
Eqs.~\eqref{e.rank1-moments} and \eqref{e.single-ranktwo-moment},
respectively. The rank-three odd moment
$H_{1TT}^{\perp\perp\perp\,o(3,R)}$ is defined by
\begin{align}
F^{o(3,R)}(z,\xi,R_T^2)
&\equiv
z^2
\frac{4}{(R_T^2)^3}
\int d^2\bm{k}_T\,
R_{T\mu\nu\rho}k_T^{\mu\nu\rho}
\frac{k_T\cdot R_T}{M^2}\,
F^o\bigl(z,\xi,k_T^2,R_T^2,(k_T\cdot R_T)^2\bigr).
\label{e.rank3-moments}
\end{align}
All other TMD  terms in Eq.~\eqref{e.DiFFspol2} either vanish after the
$k_T$ integration or enter the extended correlator through the moments in
Eqs.~\eqref{e.double-D1-extended-combinations}--%
\eqref{e.double-H1TT-extended-combinations}.

Tables~\ref{tab:dihadron-diff-classification}
and~\ref{tab:extended-dihadron-diff-classification} collect the functions in the
explicit TMD and extended parametrizations, respectively. Their sector counts
agree with Table~\ref{tab:diff-counts}. Each table displays the single-polarized
tensor forms once, with independent coefficient functions for polarized $h_1$
and polarized $h_2$, giving 64 TMD and 32 extended DiFFs in total.

\begin{table*}[t]
\centering
\caption{Classification of the leading-twist TMD dihadron fragmentation
functions organized
by spin states of the hadron pair and fragmenting quark. The single-polarized
$L$ and $T$ rows apply separately when
either $h_1$ or $h_2$ is polarized, with 12 independent functions for each
choice. The 52 displayed entries therefore represent 64 TMD DiFFs.}
\label{tab:dihadron-diff-classification}
\setlength{\tabcolsep}{4pt}
\renewcommand{\arraystretch}{1.25}
\begin{ruledtabular}
\begin{tabular}{cccc}
\multirow{2}{*}{\shortstack[c]{Hadron-pair\\polarization}}
& \multicolumn{3}{c}{Quark polarization} \\
\cline{2-4}\noalign{\vskip 4pt}
& \shortstack{Unpolarized\\$\gamma^-$}
& \shortstack{Longitudinally polarized\\$\gamma^-\gamma_5$}
& \shortstack{Transversely polarized\\$\ii\sigma^{i-}\gamma_5$} \\[3pt]
\hline
$U$
& $D_1$
& $G_1^{\perp}$
& $H_1^{\sphericalangle},\ H_1^{\perp}$ \\[5pt]
$L$
& $D_{1L}^{\perp\sphericalangle}$
& $G_{1L}$
& $H_{1L}^{\sphericalangle},\ H_{1L}^{\perp}$ \\[5pt]
$T$
& $D_{1T}^{\sphericalangle},\ D_{1T}^{\perp}$
& $G_{1T}^{\sphericalangle},\ G_{1T}^{\perp}$
& $H_{1T}^{\sphericalangle\sphericalangle},
\ H_{1T}^{\perp\sphericalangle},
\ H_{1T}^{\sphericalangle\perp},
\ H_{1T}^{\perp\perp}$ \\[5pt]
$LL$
& $D_{1LL}$
& $G_{1LL}^{\sphericalangle\perp}$
& $H_{1LL}^{\sphericalangle},\ H_{1LL}^{\perp}$ \\[5pt]
$LT$
& $D_{1LT}^{\sphericalangle},\ D_{1LT}^{\perp}$
& $G_{1LT}^{\sphericalangle},\ G_{1LT}^{\perp}$
& $H_{1LT}^{\sphericalangle\sphericalangle},
\ H_{1LT}^{\perp\sphericalangle},
\ H_{1LT}^{\sphericalangle\perp},
\ H_{1LT}^{\perp\perp}$ \\[5pt]
$TL$
& $D_{1TL}^{\sphericalangle},\ D_{1TL}^{\perp}$
& $G_{1TL}^{\sphericalangle},\ G_{1TL}^{\perp}$
& $H_{1TL}^{\sphericalangle\sphericalangle},
\ H_{1TL}^{\perp\sphericalangle},
\ H_{1TL}^{\sphericalangle\perp},
\ H_{1TL}^{\perp\perp}$ \\[5pt]
$TT$
& $\begin{gathered}
D_{1TT}^{\sphericalangle\sphericalangle},\ D_{1TT}^{\perp\sphericalangle},\\
D_{1TT}^{\sphericalangle\perp},\ D_{1TT}^{\perp\perp}
\end{gathered}$
& $\begin{gathered}
G_{1TT}^{\sphericalangle\sphericalangle},\ G_{1TT}^{\sphericalangle\perp},\\
G_{1TT}^{\perp\sphericalangle},\ G_{1TT}^{\perp\perp}
\end{gathered}$
& $\begin{gathered}
H_{1TT}^{\sphericalangle\sphericalangle\sphericalangle},
\ H_{1TT}^{2\perp\sphericalangle\sphericalangle},
\ H_{1TT}^{1\perp\sphericalangle\sphericalangle},
\ H_{1TT}^{\perp\perp\sphericalangle},\\[2pt]
H_{1TT}^{\sphericalangle\sphericalangle\perp},
\ H_{1TT}^{1\sphericalangle\perp\perp},
\ H_{1TT}^{2\sphericalangle\perp\perp},
\ H_{1TT}^{\perp\perp\perp}
\end{gathered}$ \\
\end{tabular}
\end{ruledtabular}
\end{table*}

\begin{table*}[t]
\centering
\caption{Classification of the leading-twist extended dihadron fragmentation
functions organized
by spin states of the hadron pair and fragmenting quark. The single-polarized
$L$ and $T$ rows apply separately to polarized $h_1$ and polarized $h_2$, with
six independent functions for each choice. The 26 displayed entries therefore
represent 32 extended DiFFs.}
\label{tab:extended-dihadron-diff-classification}
\setlength{\tabcolsep}{4pt}
\renewcommand{\arraystretch}{1.25}
\begin{ruledtabular}
\begin{tabular}{cccc}
\multirow{2}{*}{\shortstack[c]{Hadron-pair\\polarization}}
& \multicolumn{3}{c}{Quark polarization} \\
\cline{2-4}\noalign{\vskip 4pt}
& \shortstack{Unpolarized\\$\gamma^-$}
& \shortstack{Longitudinally polarized\\$\gamma^-\gamma_5$}
& \shortstack{Transversely polarized\\$\ii\sigma^{i-}\gamma_5$} \\[3pt]
\hline
$U$
& $D_1$
& {}
& $H_1^{\sphericalangle}$ \\[5pt]
$L$
& {}
& $G_{1L}$
& $H_{1L}^{\sphericalangle}$ \\[5pt]
$T$
& $D_{1T}^{\sphericalangle}$
& $G_{1T}^{\sphericalangle}$
& $H_{1T},\ H_{1T}^{\sphericalangle\sphericalangle}$ \\[5pt]
$LL$
& $D_{1LL}$
& {}
& $H_{1LL}^{\sphericalangle}$ \\[5pt]
$LT$
& $D_{1LT}^{\sphericalangle}$
& $G_{1LT}^{\sphericalangle}$
& $H_{1LT},\ H_{1LT}^{\sphericalangle\sphericalangle}$ \\[5pt]
$TL$
& $D_{1TL}^{\sphericalangle}$
& $G_{1TL}^{\sphericalangle}$
& $H_{1TL},\ H_{1TL}^{\sphericalangle\sphericalangle}$ \\[5pt]
$TT$
& $D_{1TT},\ D_{1TT}^{\sphericalangle\sphericalangle}$
& $G_{1TT},\ G_{1TT}^{\sphericalangle\sphericalangle}$
& $H_{1TT}^{\sphericalangle},
\ H_{1TT}^{1\sphericalangle},
\ H_{1TT}^{2\sphericalangle},
\ H_{1TT}^{\sphericalangle\sphericalangle\sphericalangle}$ \\
\end{tabular}
\end{ruledtabular}
\end{table*}

\subsection{Spin correlations and observables}
\label{s.spin-observables}
The double-polarized TMD and extended DiFFs describe the joint spin dependence
of quark fragmentation into two spin-$1/2$ hadrons. Their $LL$, $LT$, $TL$, and
$TT$ sectors characterize correlations between the longitudinal and transverse
spin components of the two hadrons that are not determined by single-polarized
fragmentation functions.

In the TMD parametrization of Eq.~\mbox{\eqref{e.DiFFspol2}}, $D_{1LL}$
multiplies $S_{1L}S_{2L}$ and describes the helicity correlation of the pair for
an unpolarized fragmenting quark. The functions $D_{1LT}^{\sphericalangle}$ and
$D_{1LT}^{\perp}$ couple $S_{1L}$ to $R_T\cdot S_{2T}/M$ and $k_T\cdot
S_{2T}/M$, respectively. They describe correlations between the longitudinal
spin component of $h_1$ and the transverse spin components of $h_2$ along the
two transverse momenta. The functions $D_{1TL}^{\sphericalangle}$ and
$D_{1TL}^{\perp}$ describe the reversed polarization assignment and are
independent of their $LT$ counterparts.

The TMD $TT$ sector describes correlations between the two transverse
polarizations $S_{1T}$ and $S_{2T}$ with explicit dependence on the directions
of $R_T$ and $k_T$. The functions $D_{1TT}^{\sphericalangle\sphericalangle}$ and
$D_{1TT}^{\perp\perp}$ multiply the traceless tensors constructed from $R_T$ and
$k_T$, respectively, contracted with the two transverse polarizations. The mixed
terms $D_{1TT}^{\perp\sphericalangle}$ and $D_{1TT}^{\sphericalangle\perp}$
couple one polarization to $k_T$ and the other to $R_T$, with $k_T$ coupled to
$S_{1T}$ in the former and to $S_{2T}$ in the latter. These $D$-type
correlations are allowed for an unpolarized fragmenting quark. The $G$- and
$H$-type TMD functions additionally describe the dependence on longitudinal and
transverse quark polarization and contribute to observables sensitive to the
corresponding quark spin states.

{\clubpenalty=10000
After integration over $k_T$, the extended parametrization in
Eq.~\mbox{\eqref{e.extendedDiFFs-double}} describes the correlations using $R_T$
as the only transverse momentum.
The helicity correlation of the hadron pair, encoded
by the extended DiFF $D_{1LL}$, has also been studied for neighboring
hadrons within collinear fragmentation~\cite{Huang:2024awn}.
In the $TT$ sector, $D_{1TT}$ and $D_{1TT}^{\sphericalangle\sphericalangle}$
multiply the isotropic contraction $S_{1T}\cdot S_{2T}$ and the traceless
contraction involving $R_T$, respectively.
\par}

For $\Lambda\bar\Lambda$ pairs, the polarizations of the two hyperons
and their spin correlations can be studied through their weak decays.
We denote by $\hat{\boldsymbol n}_1$ and $\hat{\boldsymbol n}_2$ the
directions of the proton and antiproton in the respective hyperon rest
frames, with consistently chosen spin axes. The spin density matrix of the pair
gives the following normalized
joint angular distribution~\cite{Lednicky:2001yw},
\begin{align}
\frac{1}{N}\frac{dN}{d\Omega_1\,d\Omega_2}
=\frac{1}{(4\pi)^2}\Big[
1+\alpha_1\boldsymbol{\mathcal P}_1\cdot\hat{\boldsymbol n}_1
+\alpha_2\boldsymbol{\mathcal P}_2\cdot\hat{\boldsymbol n}_2
+\alpha_1\alpha_2\sum_{a,b} C_{ab}\hat n_{1a}\hat n_{2b}\Big],
\label{e.joint-hyperon-decay}
\end{align}
where $N$ is the number of $\Lambda\bar\Lambda$ pairs in the kinematic
bin under consideration, $\alpha_i$ are the decay asymmetry parameters,
$\mathcal P_{ia}=\langle\sigma_{ia}\rangle$ are the
single-hyperon polarization components, and
$C_{ab}=\langle\sigma_{1a}\otimes\sigma_{2b}\rangle$ are the
spin-correlation coefficients for $a,b\in\{L,x,y\}$,
with $\sigma_{ia}$ denoting the Pauli matrix acting on
the spin space of the $i$th hyperon. The $LL$, $LT$, $TL$, and $TT$
spin-correlation coefficients
can be accessed through the corresponding joint angular
moments of the decay \mbox{distribution}.
The collinear case with $LL$ and isotropic $TT$ correlations
is discussed in Ref.~\cite{vonKuk:2025kbv}.
The spin-correlation coefficients $C_{ab}$ are normalized
observables of hadron-pair production, and their expressions
in terms of DiFFs involve the hard-scattering weights,
sums over parton species, and kinematic integrations
specified by the relevant factorization formula.

The STAR Collaboration has measured spin correlations of short-range
$\Lambda\bar\Lambda$ pairs in high-energy $pp$ collisions, demonstrating the
feasibility of joint decay analyses~\cite{STAR:2025njp}.
The OPAL Collaboration studied the spin composition of low-mass
$\Lambda\bar\Lambda$ pairs in hadronic $Z^0$ decays~\cite{OPAL:1996sou}.
Hadron production in $e^+e^-$ annihilation offers a particularly clean
environment for studying fragmentation functions because it involves no
initial-state parton distributions. Future measurements of nearby hyperon pairs
in the same jet at Belle II could probe the present DiFFs (see
Ref.~\cite{Lin:2025eci} for theoretical studies of opposite-jet correlations).
For pairs with invariant mass well below the hard scale, the TMD and extended
DiFFs constructed here provide the fragmentation input for developing factorized
descriptions and identifying angular observables sensitive to spin correlations
in hadronization.

\section{Summary}
\label{s.summary}

In this work, we have investigated the fragmentation of an arbitrarily
polarized quark into two spin-$1/2$ hadrons in the same jet. Using
Hermiticity and parity invariance, we have constructed the covariant
decompositions of the quark-quark correlators for the leading-twist
analysis. We have checked the completeness of the leading-twist
parametrizations by counting the allowed spin structures and verifying
the linear independence of the tensor bases.

We obtain 64 independent TMD DiFFs, of which 36 describe the joint
spin dependence of the two hadrons. After integration over $k_T$, the
correlators are parametrized by 32 extended DiFFs, including 18 for
the double-polarized sector. Several TMD DiFFs can contribute to
the same extended DiFF. For example, the extended DiFF
$D_{1LT}^{\sphericalangle}$ receives contributions from both the TMD
DiFF $D_{1LT}^{\sphericalangle}$ and a transverse moment of
$D_{1LT}^{\perp}$.

For an unpolarized fragmenting quark, five extended DiFFs describe
the spin correlations of the two hadrons. The functions $D_{1LL}$
and $D_{1TT}$ describe the helicity correlation and the isotropic
transverse spin correlation, respectively. The function
$D_{1LT}^{\sphericalangle}$
correlates the longitudinal polarization of $h_1$ with the component
of the transverse polarization of $h_2$ along $R_T$. The reverse
polarization assignment is described by an independent function
$D_{1TL}^{\sphericalangle}$. The function
$D_{1TT}^{\sphericalangle\sphericalangle}$ describes the dependence
of the transverse spin correlation on the direction of $R_T$.
These last three terms vanish upon averaging uniformly over the
azimuthal angle of $R_T$ with the spin axes held fixed.

{\emergencystretch=2em\clubpenalty=10000
The STAR Collaboration has measured a positive spin correlation
for short-range $\Lambda\bar\Lambda$ pairs in high-energy $pp$
collisions~\cite{STAR:2025njp}. Keeping track of the direction of $R_T$ in the
joint decay distribution would allow one to study the $LT$ and $TL$
correlations and the angular dependence of the $TT$ correlation.
It would be particularly interesting to investigate these
correlations for $\Lambda\bar\Lambda$ pairs produced in the same jet
at Belle~II.
\par}

\acknowledgments{
We thank Alessandro Bacchetta and Weihua Yang for valuable discussions.
This work was supported by the National Key R\&D Program of China
(Grant No.~2024YFA1611004), the National Natural Science Foundation
of China (Grant Nos.~12475084, 12321005, 12547160, 12647103, and 12635003),
the Shandong Province Natural Science Foundation
(Grant Nos.~2026ZLYS02 and ZR2024MA012), and the Postdoctoral
Innovation Program of Shandong Province
(Project No.~\mbox{SDCX-ZG-202602016}).
}


\appendix

\section{DIFFS FROM DIRAC PROJECTION}
\label{sec:diffs-projection}

This appendix lists the leading-twist Dirac projections of the dihadron
correlators used in the main text. The $\gamma^-$, $\gamma^-\gamma_5$, and
$\mathrm{i}\sigma^{i-}\gamma_5$ projections select the $D$-, $G$-, and
$H$-type TMD DiFFs, respectively.

\subsection{Unpolarized dihadron FFs}
For an unpolarized hadron pair, these projections give $D_1$, $G_1^\perp$,
and the two tensor functions $H_1^\perp$ and $H_1^\sphericalangle$:
\begin{align}
4\pi\Tr\!\left[\Delta(z,\xi,k_T,R_T)\gamma^- \right]
&= D_1,
\\
4\pi\Tr\!\left[\Delta(z,\xi,k_T,R_T)\gamma^- \gamma_5 \right]
&=
\frac{\epsilon_T^{\alpha\beta}k_{T\alpha}R_{T\beta}}{M^2}
G_1^\perp,
\\
4\pi\Tr\!\left[
\Delta(z,\xi,k_T,R_T)\,
\mathrm{i}\sigma^{i-}\gamma_5
\right]
&=
\frac{\epsilon_T^{ij}k_{Tj}}{M}H_1^\perp
+ \frac{\epsilon_T^{ij}R_{Tj}}{M}H_1^{\sphericalangle}.
\end{align}
\subsection{Single-polarized dihadron FFs}

For a polarized $h_1$, the three traces below give the 12 independent TMD DiFFs
in
Eq.~\eqref{e.DiFFspol1},
\begin{align}
4\pi\mathrm{Tr}\big[
\Delta_{S_1}(z,\xi,k_T,R_T,S_1)\gamma^-
\big]
&=
\frac{\epsilon_T^{\rho\sigma}R_{T\rho}S_{1T\sigma}}{M}
D_{1T}^{\sphericalangle}
+
\frac{\epsilon_T^{\rho\sigma}k_{T\rho}S_{1T\sigma}}{M}
D_{1T}^{\perp}
+
\frac{S_{1L}\epsilon_T^{\rho\sigma}k_{T\rho}R_{T\sigma}}{M^2}
D_{1L}^{\perp\sphericalangle},\\
4\pi\mathrm{Tr}\big[
\Delta_{S_1}(z,\xi,k_T,R_T,S_1)\gamma^-\gamma_5
\big]
&=
S_{1L}G_{1L}
+
\frac{R_T\cdot S_{1T}}{M}G_{1T}^{\sphericalangle}
+
\frac{k_T\cdot S_{1T}}{M}G_{1T}^{\perp},\\
4\pi\mathrm{Tr}\!\left[
\Delta_{S_1}(z,\xi,k_T,R_T,S_1)\,
\mathrm{i}\sigma^{i-}\gamma_5
\right]
&=
H_{1L}^{\sphericalangle}S_{1L}\frac{R_T^i}{M}
+
H_{1L}^{\perp}S_{1L}\frac{k_T^i}{M}
\nonumber\\
&\quad
+
H_{1T}^{\sphericalangle\sphericalangle}
\frac{R_T^{i\alpha}S_{1T\alpha}}{M^2}
+
H_{1T}^{\sphericalangle\perp}
\frac{(R_T\cdot S_{1T})k_T^i}{M^2}
\nonumber\\
&\quad
+
H_{1T}^{\perp\sphericalangle}
\frac{(k_T\cdot S_{1T})R_T^i}{M^2}
+
H_{1T}^{\perp\perp}
\frac{k_T^{i\alpha}S_{1T\alpha}}{M^2}.
\end{align}

\subsection{Double-polarized dihadron FFs}
For two polarized hadrons, the projected functions are organized into the
$LL$, $LT$, $TL$, and $TT$ sectors, with the first and second labels referring
to $h_1$ and $h_2$, respectively.
\begin{align}
&4\pi\mathrm{Tr} \big[
\Delta_{S_1S_2}
(z,\xi,k_T,R_T,S_1,S_2)\gamma^-
\big]\nonumber\\*
&=
D_{1LL}S_{1L}S_{2L}
+
D_{1LT}^{\sphericalangle}S_{1L}
\frac{R_T\cdot S_{2T}}{M}
+
D_{1LT}^{\perp}S_{1L}
\frac{k_T\cdot S_{2T}}{M}
\nonumber\\
&+
D_{1TL}^{\sphericalangle}S_{2L}
\frac{R_T\cdot S_{1T}}{M}
+
D_{1TL}^{\perp}S_{2L}
\frac{k_T\cdot S_{1T}}{M}
\nonumber\\
&+
D_{1TT}^{\sphericalangle\sphericalangle}
\frac{
R_T^{\alpha\beta}S_{1T\alpha}S_{2T\beta}
}{M^2}
+
D_{1TT}^{\perp\sphericalangle}
\frac{
(k_T\cdot S_{1T})(R_T\cdot S_{2T})
}{M^2}
\nonumber\\
&+
D_{1TT}^{\sphericalangle\perp}
\frac{
(R_T\cdot S_{1T})(k_T\cdot S_{2T})
}{M^2}
+
D_{1TT}^{\perp\perp}
\frac{
k_T^{\alpha\beta}S_{1T\alpha}S_{2T\beta}
}{M^2},\\[2ex]
&
4\pi\operatorname{Tr}\!\left[
\Delta_{S_1S_2}
(z,\xi,k_T,R_T,S_1,S_2)
\gamma^-\gamma_5
\right]
\nonumber\\*
&=
G_{1LL}^{\sphericalangle\perp}
S_{1L}S_{2L}
\frac{
\epsilon_T^{\alpha\beta}R_{T\alpha}k_{T\beta}
}{M^2}
+
G_{1LT}^{\sphericalangle}
S_{1L}
\frac{
\epsilon_T^{\alpha\beta}R_{T\alpha}S_{2T\beta}
}{M}
\nonumber\\
&\quad
+
G_{1LT}^{\perp}
S_{1L}
\frac{
\epsilon_T^{\alpha\beta}k_{T\alpha}S_{2T\beta}
}{M}
\nonumber\\
&\quad
+
G_{1TL}^{\sphericalangle}
S_{2L}
\frac{
\epsilon_T^{\alpha\beta}R_{T\alpha}S_{1T\beta}
}{M}
+
G_{1TL}^{\perp}
S_{2L}
\frac{
\epsilon_T^{\alpha\beta}k_{T\alpha}S_{1T\beta}
}{M}
\nonumber\\
&\quad
+
G_{1TT}^{\sphericalangle\sphericalangle}
\frac{
R_T^{\rho\alpha}S_{1T\rho}
\epsilon_{T\alpha}{}^{\beta}S_{2T\beta}
}{M^2}
+
G_{1TT}^{\sphericalangle\perp}
\frac{
(R_T\cdot S_{1T})
\epsilon_T^{\alpha\beta}k_{T\alpha}S_{2T\beta}
}{M^2}
\nonumber\\
&\quad
+
G_{1TT}^{\perp\sphericalangle}
\frac{
(k_T\cdot S_{1T})
\epsilon_T^{\alpha\beta}R_{T\alpha}S_{2T\beta}
}{M^2}
+
G_{1TT}^{\perp\perp}
\frac{
k_T^{\rho\alpha}S_{1T\rho}
\epsilon_{T\alpha}{}^{\beta}S_{2T\beta}
}{M^2},
\label{eq:double-pol-g1-leading-twist-decomposition-traceless}\\[2ex]
&
4\pi\operatorname{Tr}\!\left[
\Delta_{S_1S_2}
(z,\xi,k_T,R_T,S_1,S_2)
\,i\sigma^{i-}\gamma_5
\right]
\nonumber\\*
&=
H_{1LL}^{\sphericalangle}
S_{1L}S_{2L}
\frac{\epsilon_T^{i\alpha}R_{T\alpha}}{M}
+
H_{1LL}^{\perp}
S_{1L}S_{2L}
\frac{\epsilon_T^{i\alpha}k_{T\alpha}}{M}
\nonumber\\
&\quad
+
H_{1LT}^{\sphericalangle\sphericalangle}
S_{1L}
\frac{
R_T^{\rho}{}_{\alpha}S_{2T\rho}\epsilon_T^{i\alpha}
}{M^2}
+
H_{1LT}^{\perp\sphericalangle}
S_{1L}
\frac{
(k_T\cdot S_{2T})\epsilon_T^{i\alpha}R_{T\alpha}
}{M^2}
\nonumber\\
&\quad
+
H_{1LT}^{\sphericalangle\perp}
S_{1L}
\frac{
(R_T\cdot S_{2T})\epsilon_T^{i\alpha}k_{T\alpha}
}{M^2}
+
H_{1LT}^{\perp\perp}
S_{1L}
\frac{
k_T^{\rho}{}_{\alpha}S_{2T\rho}\epsilon_T^{i\alpha}
}{M^2}
\nonumber\\
&\quad
+
H_{1TL}^{\sphericalangle\sphericalangle}
S_{2L}
\frac{
R_T^{\rho}{}_{\alpha}S_{1T\rho}\epsilon_T^{i\alpha}
}{M^2}
+
H_{1TL}^{\perp\sphericalangle}
S_{2L}
\frac{
(k_T\cdot S_{1T})\epsilon_T^{i\alpha}R_{T\alpha}
}{M^2}
\nonumber\\
&\quad
+
H_{1TL}^{\sphericalangle\perp}
S_{2L}
\frac{
(R_T\cdot S_{1T})\epsilon_T^{i\alpha}k_{T\alpha}
}{M^2}
+
H_{1TL}^{\perp\perp}
S_{2L}
\frac{
k_T^{\rho}{}_{\alpha}S_{1T\rho}\epsilon_T^{i\alpha}
}{M^2}
\nonumber\\
&\quad
+
H_{1TT}^{\sphericalangle\sphericalangle\sphericalangle}
\frac{
R_T^{\rho\sigma}{}_{\alpha}
S_{1T\rho}S_{2T\sigma}\epsilon_T^{i\alpha}
}{M^3}
+
H_{1TT}^{2\perp\sphericalangle\sphericalangle}
\frac{
R_T^{\rho}{}_{\alpha}
S_{1T\rho}(k_T\cdot S_{2T})\epsilon_T^{i\alpha}
}{M^3}
\nonumber\\
&\quad
+
H_{1TT}^{1\perp\sphericalangle\sphericalangle}
\frac{
(k_T\cdot S_{1T})
R_T^{\sigma}{}_{\alpha}
S_{2T\sigma}\epsilon_T^{i\alpha}
}{M^3}
+
H_{1TT}^{\perp\perp\sphericalangle}
\frac{
k_T^{\rho\sigma}
S_{1T\rho}S_{2T\sigma}
\epsilon_T^{i\alpha}R_{T\alpha}
}{M^3}
\nonumber\\
&\quad
+
H_{1TT}^{\sphericalangle\sphericalangle\perp}
\frac{
R_T^{\rho\sigma}
S_{1T\rho}S_{2T\sigma}
\epsilon_T^{i\alpha}k_{T\alpha}
}{M^3}
+
H_{1TT}^{1\sphericalangle\perp\perp}
\frac{
(R_T\cdot S_{1T})
k_T^{\sigma}{}_{\alpha}
S_{2T\sigma}\epsilon_T^{i\alpha}
}{M^3}
\nonumber\\*
&\quad
+
H_{1TT}^{2\sphericalangle\perp\perp}
\frac{
(R_T\cdot S_{2T})
k_T^{\rho}{}_{\alpha}
S_{1T\rho}\epsilon_T^{i\alpha}
}{M^3}
+
H_{1TT}^{\perp\perp\perp}
\frac{
k_T^{\rho\sigma}{}_{\alpha}
S_{1T\rho}S_{2T\sigma}\epsilon_T^{i\alpha}
}{M^3}.
\end{align}

\section{ALTERNATIVE TENSOR PARAMETRIZATIONS}
\label{sec:alternative-single-polarized-parametrizations}

We first write the $H$-type Dirac projection of the
single-polarized correlator in its full form before
eliminating linearly dependent terms,
\begin{align}
4\pi\mathrm{Tr}\!\left[
\Delta_{S_1}(z,\xi,k_T,R_T,S_1)\,
\mathrm{i}\sigma^{i-}\gamma_5
\right]
={}&
H_{1L}^{\sphericalangle}S_{1L}\frac{R_T^i}{M}
+
H_{1L}^{\perp}S_{1L}\frac{k_T^i}{M}
+
\mathcal{H}_{1T}S_{1T}^{i}
\nonumber\\
&+
\mathcal{H}_{1T}^{\sphericalangle\sphericalangle}
\frac{R_T^{i\alpha}S_{1T\alpha}}{M^2}
+
\mathcal{H}_{1T}^{\sphericalangle\perp}
\frac{(R_T\cdot S_{1T})k_T^i}{M^2}
\nonumber\\
&+
\mathcal{H}_{1T}^{\perp\sphericalangle}
\frac{(k_T\cdot S_{1T})R_T^i}{M^2}
+
\mathcal{H}_{1T}^{\perp\perp}
\frac{k_T^{i\alpha}S_{1T\alpha}}{M^2}.
\label{e.single-polarized-overcomplete-projection}
\end{align}
The five coefficients denoted by $\mathcal{H}_{1T}$,
with or without superscripts, are not uniquely determined
since only four of the corresponding tensor structures
are linearly independent.
Eliminating the term proportional to $S_{1T}^{i}$ gives
the four $H_{1T}$-type TMD DiFFs in
Eq.~\eqref{e.DiFFspol1}.

For noncollinear $k_T$ and $R_T$, any transverse vector
can be expressed as a linear combination of these two
momenta. The five structures linear in $S_{1T}$ in
Eq.~\eqref{e.single-polarized-overcomplete-projection}
satisfy the following identity,
\begin{align}
0={}&
-(k_T\cdot R_T)^2 S_{1T}^{i}
-k_T^2 R_T^{i\alpha}S_{1T\alpha}
\nonumber\\
&+
(k_T\cdot R_T)
\left[
(R_T\cdot S_{1T})k_T^{i}
+(k_T\cdot S_{1T})R_T^{i}
\right]
-R_T^2 k_T^{i\alpha}S_{1T\alpha}.
\label{e.single-polarized-tensor-identity}
\end{align}
This relation allows different choices of four independent
structures.

The choice in Eq.~\eqref{e.DiFFspol1} eliminates the
structure $S_{1T}^{i}$ by using
\begin{align}
S_{1T}^{i}
={}&
-\frac{k_T^2}{(k_T\cdot R_T)^2}
R_T^{i\alpha}S_{1T\alpha}
+
\frac{
(R_T\cdot S_{1T})k_T^{i}
+(k_T\cdot S_{1T})R_T^{i}
}{k_T\cdot R_T}
-
\frac{R_T^2}{(k_T\cdot R_T)^2}
k_T^{i\alpha}S_{1T\alpha}.
\label{e.single-polarized-eliminate-spin}
\end{align}
The inverse powers of $k_T\cdot R_T$ require the additional
condition $k_T\cdot R_T\ne0$ for this choice.

An alternative is to keep $S_{1T}^{i}$ and eliminate the
structure multiplying $\mathcal{H}_{1T}^{\perp\perp}$.
Solving Eq.~\eqref{e.single-polarized-tensor-identity}
for that structure gives
\begin{align}
\frac{k_T^{i\alpha}S_{1T\alpha}}{M^2}
={}&
-\frac{(k_T\cdot R_T)^2}{M^2 R_T^2}S_{1T}^{i}
-\frac{k_T^2}{R_T^2}
\frac{R_T^{i\alpha}S_{1T\alpha}}{M^2}
\nonumber\\
&+
\frac{k_T\cdot R_T}{R_T^2}
\left[
\frac{(R_T\cdot S_{1T})k_T^{i}}{M^2}
+
\frac{(k_T\cdot S_{1T})R_T^{i}}{M^2}
\right].
\label{e.single-polarized-eliminate-kk}
\end{align}
One may instead eliminate the structure multiplying
$\mathcal{H}_{1T}^{\sphericalangle\sphericalangle}$ by using
\begin{align}
\frac{R_T^{i\alpha}S_{1T\alpha}}{M^2}
={}&
-\frac{(k_T\cdot R_T)^2}{M^2 k_T^2}S_{1T}^{i}
-\frac{R_T^2}{k_T^2}
\frac{k_T^{i\alpha}S_{1T\alpha}}{M^2}
\nonumber\\*
&+
\frac{k_T\cdot R_T}{k_T^2}
\left[
\frac{(R_T\cdot S_{1T})k_T^{i}}{M^2}
+
\frac{(k_T\cdot S_{1T})R_T^{i}}{M^2}
\right].
\label{e.single-polarized-eliminate-RR}
\end{align}
For noncollinear transverse momenta, $R_T^2$ and $k_T^2$
are nonzero.

Further parametrizations can be obtained by eliminating either of the two
mixed structures. Solving Eq.~\eqref{e.single-polarized-tensor-identity}
for the structure multiplying $\mathcal{H}_{1T}^{\sphericalangle\perp}$ gives
\begin{align}
\frac{(R_T\cdot S_{1T})k_T^{i}}{M^2}
={}&
\frac{k_T\cdot R_T}{M^2}S_{1T}^{i}
+\frac{k_T^2}{k_T\cdot R_T}
\frac{R_T^{i\alpha}S_{1T\alpha}}{M^2}
\nonumber\\
&-
\frac{(k_T\cdot S_{1T})R_T^{i}}{M^2}
+\frac{R_T^2}{k_T\cdot R_T}
\frac{k_T^{i\alpha}S_{1T\alpha}}{M^2}.
\label{e.single-polarized-eliminate-Rk}
\end{align}
One may instead eliminate the structure multiplying
$\mathcal{H}_{1T}^{\perp\sphericalangle}$ by using
\begin{align}
\frac{(k_T\cdot S_{1T})R_T^{i}}{M^2}
={}&
\frac{k_T\cdot R_T}{M^2}S_{1T}^{i}
+\frac{k_T^2}{k_T\cdot R_T}
\frac{R_T^{i\alpha}S_{1T\alpha}}{M^2}
\nonumber\\
&-
\frac{(R_T\cdot S_{1T})k_T^{i}}{M^2}
+\frac{R_T^2}{k_T\cdot R_T}
\frac{k_T^{i\alpha}S_{1T\alpha}}{M^2}.
\label{e.single-polarized-eliminate-kR}
\end{align}
Both mixed-structure eliminations require $k_T\cdot R_T\ne0$.
The corresponding scalar coefficient functions are obtained
by substituting the relevant identity and collecting the
terms multiplying the remaining structures.

The same tensor identities apply to a polarized $h_2$ upon replacing
$S_{1T}$ with $S_{2T}$, with $R_T$ and $\xi$ unchanged.
For the double-polarized sectors, we use the tensor bases in
Eq.~\eqref{e.DiFFspol2} on the nonsingular kinematic domains
specified there. The counting and linear-independence checks
for these bases are described in Sec.~\ref{s.counting-completeness}.

\section{TMD DIFFS IN TERMS OF SCALAR COEFFICIENTS}
\label{sec:diffs-coefficient-backup}
We give the explicit expressions for TMD DiFFs in terms of the scalar functions
in this section.
These expressions apply in the nondegenerate domains specified for
Eqs.~\eqref{e.DiFFspol1} and \eqref{e.DiFFspol2}.
When the tensor basis becomes degenerate, the corresponding
terms are combined before taking the limit of the full Dirac
projection, provided that this limit exists. For the extended
DiFFs, the terms contributing to the same tensor structure
are combined before the $k_T$ integration.
For convenience, we introduce the following kinematic factors,
\begin{align}
\mathcal{K}_1
&=
\frac1{M}\left[\frac{1+\xi}{2M_1}
\left(k\cdot P_h-\frac{M_h^2}{2z}\right)
-\frac{M_1^2+R_T^2}{zM_1(1+\xi)}+\frac{k_T\cdot R_T}{M_1}\right],\\[8pt]
\mathcal{K}_2
&=
\frac1{M}\left[\frac{1-\xi}{2M_2}
\left(k\cdot P_h-\frac{M_h^2}{2z}\right)
-\frac{M_2^2+R_T^2}{zM_2(1-\xi)}-\frac{k_T\cdot R_T}{M_2}\right],\\[8pt]
\mathcal{K}_3
&=
\frac{(1+\xi)M_h^2}{4M_1M}
-\frac{M_1^2+R_T^2}{M_1M(1+\xi)},\\[8pt]
\mathcal{K}_4
&=
\frac{(1-\xi)M_h^2}{4M_2M}
-\frac{M_2^2+R_T^2}{M_2M(1-\xi)},\\[8pt]
\mathcal{K}_5
&=
\frac1{M_1M_2}\left[R_T^2
+\frac{(1+\xi)(M_2^2+R_T^2)}{2(1-\xi)}
+\frac{(1-\xi)(M_1^2+R_T^2)}{2(1+\xi)}\right].
\end{align}

\subsection{Single-polarized dihadron FFs}
The 12 single-polarized TMD DiFFs in
Eq.~\eqref{e.DiFFspol1} are expressed in terms of the scalar
amplitudes $D_i$,
\begin{align}
D_{1T}^{\sphericalangle}(z,\xi,k_T,R_T)
&= \frac{\pi}{4z}\int[\cdots]
\left[ D_4 - \frac{1}{z} D_6 \right.
\left. + \frac{1}{M^2}\left( D_7 + \frac{D_8}{z } \right) \right.
\left. \left( k\cdot P_h - \frac{M_h^2}{z} + \frac{2 k_T \cdot R_T}{1+\xi}
\right) \right],\\[8pt]
D_{1T}^{\perp}(z,\xi,k_T,R_T)
&= \frac{\pi}{4z}\int[\cdots]
\left[ D_5 + \frac{\xi}{2} D_6 \right.
\left. - \frac{1}{M^2}\left( D_7 + \frac{D_8}{z} \right) \right.
\left. \left( \frac{M_1^2 - M_2^2 - \xi M_h^2}{2} +\frac{2 R_T^2}{1+\xi} \right)
\right],\\[8pt]
D_{1L}^{\perp\sphericalangle}(z,\xi,k_T,R_T)
&= \frac{\pi}{4z}\int[\cdots]\Bigg[
\frac{M}{M_1}D_5-\frac{M}{2M_1}D_6
-\left(\frac{D_7}{M}+\frac{D_8}{zM}\right)
\Biggl(\frac{M_1^2-M_2^2+M_h^2}{2M_1}
\nonumber\\[-2pt]
&\qquad
+\frac{M_1^2+R_T^2}{M_1(1+\xi)}\Biggr)
+\frac{M_h^2(1+\xi)}{4M_1M}\left(D_7+\frac{D_8}{z}\right)\Bigg],\\[8pt]
G_{1L}(z,\xi,k_T,R_T)
&= \frac{\pi}{4z}\int[\cdots]\Bigg[
-\frac{(1+\xi)M}{2M_1}D_9
-\mathcal K_3\left(D_{10}+\frac\xi2D_{11}+\frac{D_{12}}z\right)\nonumber\\*
&-\mathcal K_1\left(D_{13}+\frac\xi2D_{14}+\frac{D_{15}}z\right)
\Bigg],\\[8pt]
G_{1T}^{\sphericalangle}(z,\xi,k_T,R_T)
&= \frac{\pi}{4z}\int[\cdots]
\Bigg[ \frac{2}{1+\xi} \left( D_{10} + \frac{\xi}{2} D_{11} + \frac{1}{z} D_{12}
\right)
\nonumber\\[-2pt]
&\quad
+ \frac{2}{z(1+\xi)} \left( D_{13} + \frac{\xi}{2} D_{14} + \frac{1}{z} D_{15}
\right) \Bigg],\\[8pt]
G_{1T}^{\perp}(z,\xi,k_T,R_T)
&= \frac{\pi}{4z}\int[\cdots]
\left[ - \left( D_{13} + \frac{\xi}{2} D_{14} + \frac{1}{z} D_{15} \right)
\right],\\[8pt]
H_{1L}^{\sphericalangle}(z,\xi,k_T,R_T)
&= \frac{\pi}{4z}\int[\cdots]\Bigg[
M\left(\frac{D_{16}}{M_1}-\frac{D_{17}}{2M_1}
+\frac{D_{18}}{zM_1}\right)
\nonumber\\[-2pt]
&\quad
+\mathcal K_3\left(D_{19}-\frac{D_{21}}z\right)
+\mathcal K_1\left(D_{22}-\frac{D_{24}}z\right)\Bigg],\\[8pt]
H_{1L}^{\perp}(z,\xi,k_T,R_T)
&= \frac{\pi}{4z}\int[\cdots]\Bigg[
-\frac{(1+\xi)M}{2M_1}D_{18}
+\mathcal K_3\left(D_{20}+\frac\xi2D_{21}\right)
+\mathcal K_1\left(D_{23}+\frac\xi2D_{24}\right)
\Bigg].
\end{align}

The four $H$-type TMD DiFFs for a transversely polarized $h_1$ are
\begin{align}
H_{1T}^{\sphericalangle\sphericalangle}(z,\xi,k_T,R_T)
&=\frac{\pi}{4z}\int[\cdots]\Biggl\{
\left[ - \frac{2}{1+\xi} \left( D_{19} - \frac{1}{z} D_{21} + \frac{1}{z}D_{22}
- \frac{1}{z^2}D_{24} \right) \right]
\nonumber\\[-2pt]
&\quad{}
-\frac{M^2k_T^2}{(R_T\!\cdot k_T)^2}
\Bigg[
\left(
D_{16}
+
\frac{\xi}{2}D_{17}
+
\frac{1}{z}D_{18}
\right)
\nonumber\\
&\qquad
-\frac{R_T^2}{M^2(1+\xi)}
\left(
D_{19}
-
\frac{1}{z}D_{21}
+
\frac{1}{z}D_{22}
-
\frac{1}{z^2}D_{24}
\right)
+
\frac{k_T^2}{2M^2}
\left(
D_{23}
+
\frac{\xi}{2}D_{24}
\right)
\Bigg]
\Biggr\},\\
H_{1T}^{\sphericalangle\perp}(z,\xi,k_T,R_T)
&=\frac{\pi}{4z}\int[\cdots]\Biggl\{
\left[ - \frac{2}{1+\xi} \left( D_{20} + \frac{\xi}{2} D_{21} +
\frac{1}{z}D_{23} + \frac{\xi}{2z}D_{24} \right) \right]
\nonumber\\[-2pt]
&\quad{}
+\frac{M^2}{R_T\!\cdot k_T}
\Bigg[
\left(
D_{16}
+
\frac{\xi}{2}D_{17}
+
\frac{1}{z}D_{18}
\right)
\nonumber\\
&\qquad
-\frac{R_T^2}{M^2(1+\xi)}
\left(
D_{19}
-
\frac{1}{z}D_{21}
+
\frac{1}{z}D_{22}
-
\frac{1}{z^2}D_{24}
\right)
+
\frac{k_T^2}{2M^2}
\left(
D_{23}
+
\frac{\xi}{2}D_{24}
\right)
\Bigg]
\Biggr\},\\
H_{1T}^{\perp\sphericalangle}(z,\xi,k_T,R_T)
&=\frac{\pi}{4z}\int[\cdots]\Biggl\{
\left[ D_{22} - \frac{1}{z} D_{24} \right]
\nonumber\\*[-2pt]
&\quad{}
+\frac{M^2}{R_T\!\cdot k_T}
\Bigg[
\left(
D_{16}
+
\frac{\xi}{2}D_{17}
+
\frac{1}{z}D_{18}
\right)
\nonumber\\
&\qquad
-\frac{R_T^2}{M^2(1+\xi)}
\left(
D_{19}
-
\frac{1}{z}D_{21}
+
\frac{1}{z}D_{22}
-
\frac{1}{z^2}D_{24}
\right)
+
\frac{k_T^2}{2M^2}
\left(
D_{23}
+
\frac{\xi}{2}D_{24}
\right)
\Bigg]
\Biggr\},\\
H_{1T}^{\perp\perp}(z,\xi,k_T,R_T)
&=\frac{\pi}{4z}\int[\cdots]\Biggl\{
\left[ D_{23} + \frac{\xi}{2} D_{24} \right]
\nonumber\\[-2pt]
&\quad{}
-\frac{M^2R_T^2}{(R_T\!\cdot k_T)^2}
\Bigg[
\left(
D_{16}
+
\frac{\xi}{2}D_{17}
+
\frac{1}{z}D_{18}
\right)
\nonumber\\
&\qquad
-\frac{R_T^2}{M^2(1+\xi)}
\left(
D_{19}
-
\frac{1}{z}D_{21}
+
\frac{1}{z}D_{22}
-
\frac{1}{z^2}D_{24}
\right)
+
\frac{k_T^2}{2M^2}
\left(
D_{23}
+
\frac{\xi}{2}D_{24}
\right)
\Bigg]
\Biggr\}.
\end{align}

\subsection{Double-polarized dihadron FFs}
The 36 independent double-polarized TMD DiFFs in Eq.~\eqref{e.DiFFspol2}
are expressed in terms of the scalar functions \(E_i\) below.  They consist of
nine \(D\)-type, nine \(G\)-type, and eighteen \(H\)-type functions.

The five \(D\)-type functions in the \(LL\), \(LT\), and \(TL\)
sectors are
\begin{align}
D_{1LL}
&=
\frac{\pi}{4z}\int[\cdots]\Big[
-\mathcal K_5\left(E_{10}+\frac{\xi}{2}E_{15}+\frac{E_{20}}z\right)
\nonumber\\[-2pt]
&\quad+\mathcal K_4\Bigg[
\mathcal K_3\left(E_{11}+\frac{\xi}{2}E_{16}+\frac{E_{21}}z\right)
+\mathcal K_1\left(E_{13}+\frac{\xi}{2}E_{18}+\frac{E_{23}}z\right)
+\frac{M(1+\xi)}{2M_1}E_{25}\Bigg]
\nonumber\\[-2pt]
&\quad+\mathcal K_2\Bigg[
\mathcal K_3\left(E_{12}+\frac{\xi}{2}E_{17}+\frac{E_{22}}z\right)
+\mathcal K_1\left(E_{14}+\frac{\xi}{2}E_{19}+\frac{E_{24}}z\right)
+\frac{M(1+\xi)}{2M_1}E_{26}\Bigg]
\nonumber\\[-2pt]
&\quad+\frac{M(1-\xi)}{2M_2}
\left(\mathcal K_3E_{27}+\mathcal K_1E_{28}\right)\Big],\\[8pt]
D_{1LT}^{\sphericalangle}
&=
\frac{\pi}{4z}\int[\cdots]\Bigg[
\frac{2M}{M_1(1-\xi)}
\left(E_{10}+\frac{\xi}{2}E_{15}+\frac{E_{20}}z\right)
\nonumber\\[-2pt]
&\quad+\frac{2\mathcal K_3}{1-\xi}\Bigg[
E_{11}+\frac{\xi}{2}E_{16}+\frac{E_{21}}z
+\frac1z\left(E_{12}+\frac{\xi}{2}E_{17}+\frac{E_{22}}z\right)\Bigg]
\nonumber\\[-2pt]
&\quad+\frac{2\mathcal K_1}{1-\xi}\Bigg[
E_{13}+\frac{\xi}{2}E_{18}+\frac{E_{23}}z
+\frac1z\left(E_{14}+\frac{\xi}{2}E_{19}+\frac{E_{24}}z\right)\Bigg]
\nonumber\\*[-2pt]
&\quad+\frac{M(1+\xi)}{M_1(1-\xi)}
\left(E_{25}+\frac{E_{26}}z\right)\Bigg],\\[8pt]
D_{1LT}^{\perp}
&=
\frac{\pi}{4z}\int[\cdots]
\Bigg[\mathcal K_3\left(E_{12}+\frac{\xi}{2}E_{17}+\frac{E_{22}}z\right)
+\mathcal K_1\left(E_{14}+\frac{\xi}{2}E_{19}+\frac{E_{24}}z\right)
+\frac{M(1+\xi)}{2M_1}E_{26}\Bigg],\\[8pt]
D_{1TL}^{\sphericalangle}
&=
\frac{\pi}{4z}\int[\cdots]\Bigg[
-\frac{2M}{M_2(1+\xi)}
\left(E_{10}+\frac{\xi}{2}E_{15}+\frac{E_{20}}z\right)
\nonumber\\[-2pt]
&\quad-\frac{2\mathcal K_4}{1+\xi}\Bigg[
E_{11}+\frac{\xi}{2}E_{16}+\frac{E_{21}}z
+\frac1z\left(E_{13}+\frac{\xi}{2}E_{18}+\frac{E_{23}}z\right)\Bigg]
\nonumber\\[-2pt]
&\quad-\frac{2\mathcal K_2}{1+\xi}\Bigg[
E_{12}+\frac{\xi}{2}E_{17}+\frac{E_{22}}z
+\frac1z\left(E_{14}+\frac{\xi}{2}E_{19}+\frac{E_{24}}z\right)\Bigg]
\nonumber\\[-2pt]
&\quad-\frac{M(1-\xi)}{M_2(1+\xi)}
\left(E_{27}+\frac{E_{28}}z\right)\Bigg],\\[8pt]
D_{1TL}^{\perp}
&=
\frac{\pi}{4z}\int[\cdots]
\Bigg[\mathcal K_4\left(E_{13}+\frac{\xi}{2}E_{18}+\frac{E_{23}}z\right)
+\mathcal K_2\left(E_{14}+\frac{\xi}{2}E_{19}+\frac{E_{24}}z\right)
+\frac{M(1-\xi)}{2M_2}E_{28}\Bigg].
\end{align}

The four transverse--transverse \(D\)-type functions are
\begin{align}
D_{1TT}^{\sphericalangle\sphericalangle}
&=\frac{\pi}{4z}\int[\cdots]\Biggl\{
\Bigg[
-\frac{4}{1-\xi^2}
\Bigg(
E_{11}+\frac{\xi}{2}E_{16}+\frac{1}{z}E_{21}
+\frac{1}{z}E_{12}+\frac{\xi}{2z}E_{17}
+\frac{1}{z^2}E_{22}
\nonumber\\
&\qquad
+\frac{1}{z}E_{13}+\frac{\xi}{2z}E_{18}
+\frac{1}{z^2}E_{23}
+\frac{1}{z^2}E_{14}+\frac{\xi}{2z^2}E_{19}
+\frac{1}{z^3}E_{24}
\Bigg)
\Bigg]
\nonumber\\[-2pt]
&\quad{}
-\frac{M^2k_T^2}{(R_T\!\cdot k_T)^2}
\Bigg[
E_{10}+\frac{\xi}{2}E_{15}+\frac{1}{z}E_{20}
-\frac{2R_T^2}{M^2(1-\xi^2)}
\Bigg(
E_{11}+\frac{\xi}{2}E_{16}+\frac{1}{z}E_{21}
+\frac{1}{z}E_{12}+\frac{\xi}{2z}E_{17}
\nonumber\\
&\qquad
+\frac{1}{z^2}E_{22}
+\frac{1}{z}E_{13}
+\frac{\xi}{2z}E_{18}
+\frac{1}{z^2}E_{23}
+\frac{1}{z^2}E_{14}+\frac{\xi}{2z^2}E_{19}
+\frac{1}{z^3}E_{24}
\Bigg)
\nonumber\\
&\quad
+\frac{k_T^2}{2M^2}
\left(
E_{14}+\frac{\xi}{2}E_{19}+\frac{1}{z}E_{24}
\right)
\Bigg]
\Biggr\},\\
D_{1TT}^{\perp\sphericalangle}
&=\frac{\pi}{4z}\int[\cdots]\Biggl\{
\Bigg[
\frac{2}{1-\xi}
\left(
E_{13}+\frac{\xi}{2}E_{18}+\frac{1}{z}E_{23}
+\frac{1}{z}E_{14}+\frac{\xi}{2z}E_{19}
+\frac{1}{z^2}E_{24}
\right)
\Bigg]
\nonumber\\[-2pt]
&\quad{}
+\frac{M^2}{R_T\!\cdot k_T}
\Bigg[
E_{10}+\frac{\xi}{2}E_{15}+\frac{1}{z}E_{20}
-\frac{2R_T^2}{M^2(1-\xi^2)}
\Bigg(
E_{11}+\frac{\xi}{2}E_{16}+\frac{1}{z}E_{21}
+\frac{1}{z}E_{12}+\frac{\xi}{2z}E_{17}
\nonumber\\
&\qquad
+\frac{1}{z^2}E_{22}
+\frac{1}{z}E_{13}
+\frac{\xi}{2z}E_{18}
+\frac{1}{z^2}E_{23}
+\frac{1}{z^2}E_{14}+\frac{\xi}{2z^2}E_{19}
+\frac{1}{z^3}E_{24}
\Bigg)
\nonumber\\*
&\quad
+\frac{k_T^2}{2M^2}
\left(
E_{14}+\frac{\xi}{2}E_{19}+\frac{1}{z}E_{24}
\right)
\Bigg]
\Biggr\},\\
D_{1TT}^{\sphericalangle\perp}
&=\frac{\pi}{4z}\int[\cdots]\Biggl\{
\Bigg[
-\frac{2}{1+\xi}
\left(
E_{12}+\frac{\xi}{2}E_{17}+\frac{1}{z}E_{22}
+\frac{1}{z}E_{14}+\frac{\xi}{2z}E_{19}
+\frac{1}{z^2}E_{24}
\right)
\Bigg]
\nonumber\\[-2pt]
&\quad{}
+\frac{M^2}{R_T\!\cdot k_T}
\Bigg[
E_{10}+\frac{\xi}{2}E_{15}+\frac{1}{z}E_{20}
-\frac{2R_T^2}{M^2(1-\xi^2)}
\Bigg(
E_{11}+\frac{\xi}{2}E_{16}+\frac{1}{z}E_{21}
+\frac{1}{z}E_{12}+\frac{\xi}{2z}E_{17}
\nonumber\\
&\qquad
+\frac{1}{z^2}E_{22}
+\frac{1}{z}E_{13}
+\frac{\xi}{2z}E_{18}
+\frac{1}{z^2}E_{23}
+\frac{1}{z^2}E_{14}+\frac{\xi}{2z^2}E_{19}
+\frac{1}{z^3}E_{24}
\Bigg)
\nonumber\\
&\quad
+\frac{k_T^2}{2M^2}
\left(
E_{14}+\frac{\xi}{2}E_{19}+\frac{1}{z}E_{24}
\right)
\Bigg]
\Biggr\},\\
D_{1TT}^{\perp\perp}
&=\frac{\pi}{4z}\int[\cdots]\Biggl\{
\left[
E_{14}+\frac{\xi}{2}E_{19}+\frac{1}{z}E_{24}
\right]
\nonumber\\[-2pt]
&\quad{}
-\frac{M^2R_T^2}{(R_T\!\cdot k_T)^2}
\Bigg[
E_{10}+\frac{\xi}{2}E_{15}+\frac{1}{z}E_{20}
-\frac{2R_T^2}{M^2(1-\xi^2)}
\Bigg(
E_{11}+\frac{\xi}{2}E_{16}+\frac{1}{z}E_{21}
+\frac{1}{z}E_{12}+\frac{\xi}{2z}E_{17}
\nonumber\\
&\qquad
+\frac{1}{z^2}E_{22}
+\frac{1}{z}E_{13}
+\frac{\xi}{2z}E_{18}
+\frac{1}{z^2}E_{23}
+\frac{1}{z^2}E_{14}+\frac{\xi}{2z^2}E_{19}
+\frac{1}{z^3}E_{24}
\Bigg)
\nonumber\\
&\quad
+\frac{k_T^2}{2M^2}
\left(
E_{14}+\frac{\xi}{2}E_{19}+\frac{1}{z}E_{24}
\right)
\Bigg]
\Biggr\}.
\end{align}

The five \(G\)-type functions in the \(LL\), \(LT\), and \(TL\)
sectors are
\begin{align}
G_{1LL}^{\sphericalangle\perp}
&= \frac{\pi}{4z}\int[\cdots]\Bigg[
E_{29}\mathcal K_5-E_{30}\mathcal K_1\mathcal K_2
+\frac{M^2}{M_1M_2}E_{33}
\nonumber\\[-2pt]
&\quad
+\frac{M}{M_1}\left\{
\mathcal K_4\left(E_{36}-\frac12E_{38}\right)
+\mathcal K_2\left(E_{37}-\frac12E_{39}\right)
\right\}\nonumber\\[-2pt]
&\quad-\frac{M}{M_2}\left\{
\mathcal K_3\left(E_{42}+\frac12E_{44}\right)
+\mathcal K_1\left(E_{43}+\frac12E_{45}\right)
\right\}
\Bigg],\\[8pt]
G_{1LT}^{\sphericalangle}
&= \frac{\pi}{4z}\int[\cdots]\Bigg[
\frac{2k_T\!\cdot R_T}{MM_1(1-\xi)}
\left(-E_{29}+E_{36}-\frac12E_{38}\right)\nonumber\\[-2pt]
&\quad+\frac{1}{MM_1}
\left(\frac{2k_T\!\cdot R_T}{z(1-\xi)}+k_T^2\right)
\left(E_{37}-\frac12E_{39}-\frac{M_1}{M}\mathcal K_1E_{30}\right)
\nonumber\\[-2pt]
&\quad+\frac{M}{M_1}\left(-E_{31}+\frac12E_{32}-\frac{E_{33}}z\right)
\nonumber\\[-2pt]
&\quad
-\mathcal K_3\left(E_{40}-\frac{E_{44}}z\right)
-\mathcal K_1\left(E_{41}-\frac{E_{45}}z\right)
\Bigg],\\[8pt]
G_{1LT}^{\perp}
&= \frac{\pi}{4z}\int[\cdots]\Bigg[
\frac{2R_T^2}{MM_1(1-\xi)}
\left(E_{29}-E_{36}+\frac12E_{38}\right)\nonumber\\*[-2pt]
&\quad+\frac{1}{MM_1}
\left(\frac{2R_T^2}{z(1-\xi)}+k_T\!\cdot R_T\right)
\left(\frac{M_1}{M}\mathcal K_1E_{30}-E_{37}+\frac12E_{39}\right)
\nonumber\\[-2pt]
&\quad+\frac{M(1+\xi)}{2M_1}E_{33}
\nonumber\\[-2pt]
&\quad
-\mathcal K_3\left(E_{42}+\frac\xi2E_{44}\right)
-\mathcal K_1\left(E_{43}+\frac\xi2E_{45}\right)
\Bigg],\\[8pt]
G_{1TL}^{\sphericalangle}
&= \frac{\pi}{4z}\int[\cdots]\Bigg[
\frac{2k_T\!\cdot R_T}{MM_2(1+\xi)}
\left(E_{29}+E_{42}+\frac12E_{44}\right)\nonumber\\[-2pt]
&\quad+\frac{1}{MM_2}
\left(\frac{2k_T\!\cdot R_T}{z(1+\xi)}-k_T^2\right)
\left(\frac{M_2}{M}\mathcal K_2E_{30}+E_{43}+\frac12E_{45}\right)
\nonumber\\[-2pt]
&\quad-\frac{M}{M_2}\left(E_{31}+\frac12E_{32}+\frac{E_{33}}z\right)
\nonumber\\[-2pt]
&\quad
+\mathcal K_4\left(-E_{34}+\frac{E_{38}}z\right)
+\mathcal K_2\left(-E_{35}+\frac{E_{39}}z\right)
\Bigg],\\[8pt]
G_{1TL}^{\perp}
&= \frac{\pi}{4z}\int[\cdots]\Bigg[
-\frac{2R_T^2}{MM_2(1+\xi)}
\left(E_{29}+E_{42}+\frac12E_{44}\right)\nonumber\\[-2pt]
&\quad-\frac{1}{MM_2}
\left(\frac{2R_T^2}{z(1+\xi)}-k_T\!\cdot R_T\right)
\left(\frac{M_2}{M}\mathcal K_2E_{30}+E_{43}+\frac12E_{45}\right)
\nonumber\\[-2pt]
&\quad-\frac{M(1-\xi)}{2M_2}E_{33}
-\mathcal K_4\left(E_{36}+\frac\xi2E_{38}\right)
-\mathcal K_2\left(E_{37}+\frac\xi2E_{39}\right)
\Bigg].
\end{align}

The four transverse--transverse \(G\)-type functions are
\begin{align}
G_{1TT}^{\sphericalangle\sphericalangle}
&=\frac{\pi}{4z}\int[\cdots]\Biggl\{
\Bigg[
\frac{2}{M^2z(1+\xi)}
\left(
\frac{2k_T\!\cdot R_T}{z(1-\xi)}
+k_T^2
\right)E_{30}
\nonumber\\[-2pt]
&\quad
-\frac{2}{1-\xi}
\left[
E_{34}+\frac{E_{35}}z
-\frac1z\left(E_{38}+\frac{E_{39}}z\right)
\right]
\nonumber\\[-2pt]
&\quad
+\frac{2}{1+\xi}
\left[
E_{40}+\frac{E_{41}}z
-\frac1z\left(E_{44}+\frac{E_{45}}z\right)
\right]
\Bigg]
\nonumber\\[-2pt]
&\quad{}
-\frac{M^2k_T^2}{(R_T\!\cdot k_T)^2}
\Bigg[
-E_{31}-\frac{\xi}{2}E_{32}-\frac{E_{33}}z
\nonumber\\[-2pt]
&\quad
+\left(
\frac{2R_T^2(k_T\!\cdot R_T)}
{M^4z^2(1-\xi^2)}
+\frac{2R_T^2k_T^2}
{M^4z(1-\xi^2)}
+\frac{k_T^2(k_T\!\cdot R_T)}
{2M^4}
\right)E_{30}
\nonumber\\[-2pt]
&\quad
+\frac{R_T^2}{M^2(1-\xi)}
\left[
E_{34}+\frac{E_{35}}z
-\frac1z\left(E_{38}+\frac{E_{39}}z\right)
\right]
\nonumber\\[-2pt]
&\quad
+\frac{k_T\!\cdot R_T}{M^2}
\left(E_{35}-\frac{E_{39}}z\right)
+\frac{k_T\!\cdot R_T}{M^2(1-\xi)}
\left[
2\left(E_{36}+\frac{E_{37}}z\right)
+\xi\left(E_{38}+\frac{E_{39}}z\right)
\right]
\nonumber\\[-2pt]
&\quad
+\frac{k_T^2}{2M^2}
\left[
E_{37}-E_{43}
+\frac{\xi}{2}\left(E_{39}-E_{45}\right)
\right]
+\frac{R_T^2}{M^2(1+\xi)}
\left[
E_{40}+\frac{E_{41}}z
-\frac1z\left(E_{44}+\frac{E_{45}}z\right)
\right]
\Bigg]
\Biggr\},\\
G_{1TT}^{\sphericalangle\perp}
&=\frac{\pi}{4z}\int[\cdots]\Biggl\{
\Bigg[
E_{29}
-\frac{2}{M^2z(1+\xi)}
\left(\frac{2R_T^2}{z(1-\xi)}+k_T\cdot R_T\right)E_{30}
\notag\\
&\quad-\frac{1}{1-\xi}
\left[2\left(E_{36}+\frac{E_{37}}{z}\right)
+\xi\left(E_{38}+\frac{E_{39}}{z}\right)\right]
\nonumber\\[-2pt]
&\quad
+\frac{1}{1+\xi}
\left[2\left(E_{42}+\frac{E_{43}}{z}\right)
+\xi\left(E_{44}+\frac{E_{45}}{z}\right)\right]
\Bigg]
\nonumber\\[-2pt]
&\quad{}
+\frac{M^2}{R_T\!\cdot k_T}
\Bigg[
-E_{31}-\frac{\xi}{2}E_{32}-\frac{E_{33}}z
\nonumber\\[-2pt]
&\quad
+\left(
\frac{2R_T^2(k_T\!\cdot R_T)}
{M^4z^2(1-\xi^2)}
+\frac{2R_T^2k_T^2}
{M^4z(1-\xi^2)}
+\frac{k_T^2(k_T\!\cdot R_T)}
{2M^4}
\right)E_{30}
\nonumber\\[-2pt]
&\quad
+\frac{R_T^2}{M^2(1-\xi)}
\left[
E_{34}+\frac{E_{35}}z
-\frac1z\left(E_{38}+\frac{E_{39}}z\right)
\right]
\nonumber\\[-2pt]
&\quad
+\frac{k_T\!\cdot R_T}{M^2}
\left(E_{35}-\frac{E_{39}}z\right)
+\frac{k_T\!\cdot R_T}{M^2(1-\xi)}
\left[
2\left(E_{36}+\frac{E_{37}}z\right)
+\xi\left(E_{38}+\frac{E_{39}}z\right)
\right]
\nonumber\\[-2pt]
&\quad
+\frac{k_T^2}{2M^2}
\left[
E_{37}-E_{43}
+\frac{\xi}{2}\left(E_{39}-E_{45}\right)
\right]
+\frac{R_T^2}{M^2(1+\xi)}
\left[
E_{40}+\frac{E_{41}}z
-\frac1z\left(E_{44}+\frac{E_{45}}z\right)
\right]
\Bigg]
\Biggr\},\\
G_{1TT}^{\perp\sphericalangle}
&=\frac{\pi}{4z}\int[\cdots]\Biggl\{
\Bigg[
-E_{29}
-\left[\frac{2(k_T\cdot R_T)}{M^2z(1-\xi)}+\frac{k_T^2}{M^2}\right]E_{30}
\nonumber\\[-2pt]
&\quad
-E_{35}-E_{41}+\frac{E_{39}}{z}+\frac{E_{45}}{z}
\Bigg]
\nonumber\\[-2pt]
&\quad{}
+\frac{M^2}{R_T\!\cdot k_T}
\Bigg[
-E_{31}-\frac{\xi}{2}E_{32}-\frac{E_{33}}z
\nonumber\\[-2pt]
&\quad
+\left(
\frac{2R_T^2(k_T\!\cdot R_T)}
{M^4z^2(1-\xi^2)}
+\frac{2R_T^2k_T^2}
{M^4z(1-\xi^2)}
+\frac{k_T^2(k_T\!\cdot R_T)}
{2M^4}
\right)E_{30}
\nonumber\\[-2pt]
&\quad
+\frac{R_T^2}{M^2(1-\xi)}
\left[
E_{34}+\frac{E_{35}}z
-\frac1z\left(E_{38}+\frac{E_{39}}z\right)
\right]
\nonumber\\[-2pt]
&\quad
+\frac{k_T\!\cdot R_T}{M^2}
\left(E_{35}-\frac{E_{39}}z\right)
+\frac{k_T\!\cdot R_T}{M^2(1-\xi)}
\left[
2\left(E_{36}+\frac{E_{37}}z\right)
+\xi\left(E_{38}+\frac{E_{39}}z\right)
\right]
\nonumber\\[-2pt]
&\quad
+\frac{k_T^2}{2M^2}
\left[
E_{37}-E_{43}
+\frac{\xi}{2}\left(E_{39}-E_{45}\right)
\right]
+\frac{R_T^2}{M^2(1+\xi)}
\left[
E_{40}+\frac{E_{41}}z
-\frac1z\left(E_{44}+\frac{E_{45}}z\right)
\right]
\Bigg]
\Biggr\},\\
G_{1TT}^{\perp\perp}
&=\frac{\pi}{4z}\int[\cdots]\Biggl\{
\Bigg[
\left(
\frac{k_T\!\cdot R_T}{M^2}
+\frac{2R_T^2}{M^2z(1-\xi)}
\right)E_{30}
\nonumber\\[-2pt]
&\quad
-E_{37}-E_{43}
-\frac{\xi}{2}\left(E_{39}+E_{45}\right)
\Bigg]
\nonumber\\[-2pt]
&\quad{}
-\frac{M^2R_T^2}{(R_T\!\cdot k_T)^2}
\Bigg[
-E_{31}-\frac{\xi}{2}E_{32}-\frac{E_{33}}z
\nonumber\\[-2pt]
&\quad
+\left(
\frac{2R_T^2(k_T\!\cdot R_T)}
{M^4z^2(1-\xi^2)}
+\frac{2R_T^2k_T^2}
{M^4z(1-\xi^2)}
+\frac{k_T^2(k_T\!\cdot R_T)}
{2M^4}
\right)E_{30}
\nonumber\\[-2pt]
&\quad
+\frac{R_T^2}{M^2(1-\xi)}
\left[
E_{34}+\frac{E_{35}}z
-\frac1z\left(E_{38}+\frac{E_{39}}z\right)
\right]
\nonumber\\[-2pt]
&\quad
+\frac{k_T\!\cdot R_T}{M^2}
\left(E_{35}-\frac{E_{39}}z\right)
+\frac{k_T\!\cdot R_T}{M^2(1-\xi)}
\left[
2\left(E_{36}+\frac{E_{37}}z\right)
+\xi\left(E_{38}+\frac{E_{39}}z\right)
\right]
\nonumber\\[-2pt]
&\quad
+\frac{k_T^2}{2M^2}
\left[
E_{37}-E_{43}
+\frac{\xi}{2}\left(E_{39}-E_{45}\right)
\right]
+\frac{R_T^2}{M^2(1+\xi)}
\left[
E_{40}+\frac{E_{41}}z
-\frac1z\left(E_{44}+\frac{E_{45}}z\right)
\right]
\Bigg]
\Biggr\}.
\end{align}

The two longitudinal--longitudinal \(H\)-type functions are
\begin{align}
H_{1LL}^{\sphericalangle}
&= -\frac{\pi}{4z}\int[\cdots]\Bigg[
-\mathcal K_5\left(E_{46}-\frac{E_{56}}z\right)
+\mathcal K_3\mathcal K_4\left(E_{47}-\frac{E_{57}}z\right)
\nonumber\\[-2pt]&\qquad
+\mathcal K_3\mathcal K_2\left(E_{48}-\frac{E_{58}}z\right)
+\mathcal K_1\mathcal K_4\left(E_{49}-\frac{E_{59}}z\right)
+\mathcal K_1\mathcal K_2\left(E_{50}-\frac{E_{60}}z\right)
\nonumber\\[-2pt]&\qquad
+\frac{M}{M_1}\left[
\mathcal K_4\left(E_{61}-\frac{E_{63}}2+\frac{E_{65}}z\right)
+\mathcal K_2\left(E_{62}-\frac{E_{64}}2+\frac{E_{66}}z\right)\right]
\nonumber\\[-2pt]&\qquad
-\frac{M}{M_2}\left[
\mathcal K_3\left(E_{67}+\frac{E_{69}}2+\frac{E_{71}}z\right)
+\mathcal
K_1\left(E_{68}+\frac{E_{70}}2+\frac{E_{72}}z\right)\right]\Bigg],\\[8pt]
H_{1LL}^{\perp}
&= -\frac{\pi}{4z}\int[\cdots]\Bigg[
-\mathcal K_5\left(E_{51}+\frac{\xi}{2}E_{56}\right)
+\mathcal K_3\mathcal K_4\left(E_{52}+\frac{\xi}{2}E_{57}\right)
+\mathcal K_3\mathcal K_2\left(E_{53}+\frac{\xi}{2}E_{58}\right)
\nonumber\\[-2pt]&\qquad
+\mathcal K_1\mathcal K_4\left(E_{54}+\frac{\xi}{2}E_{59}\right)
+\mathcal K_1\mathcal K_2\left(E_{55}+\frac{\xi}{2}E_{60}\right)
\nonumber\\[-2pt]&\qquad
-\frac{M(1+\xi)}{2M_1}(\mathcal K_4E_{65}+\mathcal K_2E_{66})
-\frac{M(1-\xi)}{2M_2}(\mathcal K_3E_{71}+\mathcal K_1E_{72})\Bigg].
\end{align}

The eight longitudinal--transverse and transverse--longitudinal \(H\)-type
functions are
\begin{align}
H_{1LT}^{\sphericalangle\sphericalangle}
&=-\frac{\pi}{4z}\int[\cdots]\Biggl\{
\frac{1}{1-\xi}
\Bigg[\frac{2M}{M_1}\left(
E_{46}-\frac{E_{56}}z
+E_{61}-\frac{E_{63}}2+\frac{E_{65}}z
+\frac1z\left(E_{62}-\frac{E_{64}}2+\frac{E_{66}}z\right)\right)
\nonumber\\[-2pt]&\qquad
+2\mathcal K_3\left(E_{47}-\frac{E_{57}}z
+\frac1z\left(E_{48}-\frac{E_{58}}z\right)\right)
\nonumber\\[-2pt]&\qquad
+2\mathcal K_1\left(E_{49}-\frac{E_{59}}z
+\frac1z\left(E_{50}-\frac{E_{60}}z\right)\right)\Bigg]
\nonumber\\[-2pt]
&\quad{}
-\frac{M^2k_T^2}{(R_T\!\cdot k_T)^2}
\Bigg[
\mathcal K_3\left(E_{67}+\frac{\xi}{2}E_{69}+\frac{E_{71}}z\right)
+\mathcal K_1\left(E_{68}+\frac{\xi}{2}E_{70}+\frac{E_{72}}z\right)
\nonumber\\[-2pt]&\quad
+\frac{R_T^2}{1-\xi}\Biggl(
\frac{E_{46}-E_{56}/z}{MM_1}
+\frac{\mathcal K_3}{M^2}\left(E_{47}-\frac{E_{57}}z\right)
+\frac{\mathcal K_3}{zM^2}\left(E_{48}-\frac{E_{58}}z\right)
\nonumber\\[-2pt]&\qquad\qquad
+\frac{\mathcal K_1}{M^2}\left(E_{49}-\frac{E_{59}}z\right)
+\frac{\mathcal K_1}{zM^2}\left(E_{50}-\frac{E_{60}}z\right)
\nonumber\\[-2pt]&\qquad\qquad
+\frac{1}{MM_1}\left(E_{61}-\frac{E_{63}}2+\frac{E_{65}}z\right)
+\frac{1}{zMM_1}\left(E_{62}-\frac{E_{64}}2+\frac{E_{66}}z\right)\Biggr)
\nonumber\\[-2pt]&\quad
+\frac{k_T^2}{2}\left[
\frac{\mathcal K_3}{M^2}\left(E_{53}+\frac{\xi}{2}E_{58}\right)
+\frac{\mathcal K_1}{M^2}\left(E_{55}+\frac{\xi}{2}E_{60}\right)
-\frac{(1+\xi)E_{66}}{2MM_1}\right]\Bigg]
\Biggr\},\\
H_{1LT}^{\perp\sphericalangle}
&=-\frac{\pi}{4z}\int[\cdots]\Biggl\{
\left[\mathcal K_3\left(E_{48}-\frac{E_{58}}z\right)
+\mathcal K_1\left(E_{50}-\frac{E_{60}}z\right)
+\frac{M}{M_1}\left(E_{62}-\frac{E_{64}}2+\frac{E_{66}}z\right)\right]
\nonumber\\[-2pt]
&\quad{}
+\frac{M^2}{R_T\!\cdot k_T}
\Bigg[
\mathcal K_3\left(E_{67}+\frac{\xi}{2}E_{69}+\frac{E_{71}}z\right)
+\mathcal K_1\left(E_{68}+\frac{\xi}{2}E_{70}+\frac{E_{72}}z\right)
\nonumber\\[-2pt]&\quad
+\frac{R_T^2}{1-\xi}\Biggl(
\frac{E_{46}-E_{56}/z}{MM_1}
+\frac{\mathcal K_3}{M^2}\left(E_{47}-\frac{E_{57}}z\right)
+\frac{\mathcal K_3}{zM^2}\left(E_{48}-\frac{E_{58}}z\right)
\nonumber\\[-2pt]&\qquad\qquad
+\frac{\mathcal K_1}{M^2}\left(E_{49}-\frac{E_{59}}z\right)
+\frac{\mathcal K_1}{zM^2}\left(E_{50}-\frac{E_{60}}z\right)
\nonumber\\[-2pt]&\qquad\qquad
+\frac{1}{MM_1}\left(E_{61}-\frac{E_{63}}2+\frac{E_{65}}z\right)
+\frac{1}{zMM_1}\left(E_{62}-\frac{E_{64}}2+\frac{E_{66}}z\right)\Biggr)
\nonumber\\[-2pt]&\quad
+\frac{k_T^2}{2}\left[
\frac{\mathcal K_3}{M^2}\left(E_{53}+\frac{\xi}{2}E_{58}\right)
+\frac{\mathcal K_1}{M^2}\left(E_{55}+\frac{\xi}{2}E_{60}\right)
-\frac{(1+\xi)E_{66}}{2MM_1}\right]\Bigg]
\Biggr\},\\
H_{1LT}^{\sphericalangle\perp}
&=-\frac{\pi}{4z}\int[\cdots]\Biggl\{
\frac{1}{1-\xi}
\Bigg[\frac{2M}{M_1}\left(E_{51}+\frac{\xi}{2}E_{56}\right)
+2\mathcal K_3\left(E_{52}+\frac{\xi}{2}E_{57}
+\frac1z\left(E_{53}+\frac{\xi}{2}E_{58}\right)\right)
\nonumber\\[-2pt]&\qquad
+2\mathcal K_1\left(E_{54}+\frac{\xi}{2}E_{59}
+\frac1z\left(E_{55}+\frac{\xi}{2}E_{60}\right)\right)
\nonumber\\[-2pt]&\qquad
-\frac{M(1+\xi)}{M_1}\left(E_{65}+\frac{E_{66}}z\right)\Bigg]
\nonumber\\[-2pt]
&\quad{}
+\frac{M^2}{R_T\!\cdot k_T}
\Bigg[
\mathcal K_3\left(E_{67}+\frac{\xi}{2}E_{69}+\frac{E_{71}}z\right)
+\mathcal K_1\left(E_{68}+\frac{\xi}{2}E_{70}+\frac{E_{72}}z\right)
\nonumber\\[-2pt]&\quad
+\frac{R_T^2}{1-\xi}\Biggl(
\frac{E_{46}-E_{56}/z}{MM_1}
+\frac{\mathcal K_3}{M^2}\left(E_{47}-\frac{E_{57}}z\right)
+\frac{\mathcal K_3}{zM^2}\left(E_{48}-\frac{E_{58}}z\right)
\nonumber\\[-2pt]&\qquad\qquad
+\frac{\mathcal K_1}{M^2}\left(E_{49}-\frac{E_{59}}z\right)
+\frac{\mathcal K_1}{zM^2}\left(E_{50}-\frac{E_{60}}z\right)
\nonumber\\[-2pt]&\qquad\qquad
+\frac{1}{MM_1}\left(E_{61}-\frac{E_{63}}2+\frac{E_{65}}z\right)
+\frac{1}{zMM_1}\left(E_{62}-\frac{E_{64}}2+\frac{E_{66}}z\right)\Biggr)
\nonumber\\[-2pt]&\quad
+\frac{k_T^2}{2}\left[
\frac{\mathcal K_3}{M^2}\left(E_{53}+\frac{\xi}{2}E_{58}\right)
+\frac{\mathcal K_1}{M^2}\left(E_{55}+\frac{\xi}{2}E_{60}\right)
-\frac{(1+\xi)E_{66}}{2MM_1}\right]\Bigg]
\Biggr\},\\
H_{1LT}^{\perp\perp}
&=-\frac{\pi}{4z}\int[\cdots]\Biggl\{
\left[\mathcal K_3\left(E_{53}+\frac{\xi}{2}E_{58}\right)
+\mathcal K_1\left(E_{55}+\frac{\xi}{2}E_{60}\right)
-\frac{M(1+\xi)}{2M_1}E_{66}\right]
\nonumber\\[-2pt]
&\quad{}
-\frac{M^2R_T^2}{(R_T\!\cdot k_T)^2}
\Bigg[
\mathcal K_3\left(E_{67}+\frac{\xi}{2}E_{69}+\frac{E_{71}}z\right)
+\mathcal K_1\left(E_{68}+\frac{\xi}{2}E_{70}+\frac{E_{72}}z\right)
\nonumber\\[-2pt]&\quad
+\frac{R_T^2}{1-\xi}\Biggl(
\frac{E_{46}-E_{56}/z}{MM_1}
+\frac{\mathcal K_3}{M^2}\left(E_{47}-\frac{E_{57}}z\right)
+\frac{\mathcal K_3}{zM^2}\left(E_{48}-\frac{E_{58}}z\right)
\nonumber\\[-2pt]&\qquad\qquad
+\frac{\mathcal K_1}{M^2}\left(E_{49}-\frac{E_{59}}z\right)
+\frac{\mathcal K_1}{zM^2}\left(E_{50}-\frac{E_{60}}z\right)
\nonumber\\[-2pt]&\qquad\qquad
+\frac{1}{MM_1}\left(E_{61}-\frac{E_{63}}2+\frac{E_{65}}z\right)
+\frac{1}{zMM_1}\left(E_{62}-\frac{E_{64}}2+\frac{E_{66}}z\right)\Biggr)
\nonumber\\[-2pt]&\quad
+\frac{k_T^2}{2}\left[
\frac{\mathcal K_3}{M^2}\left(E_{53}+\frac{\xi}{2}E_{58}\right)
+\frac{\mathcal K_1}{M^2}\left(E_{55}+\frac{\xi}{2}E_{60}\right)
-\frac{(1+\xi)E_{66}}{2MM_1}\right]\Bigg]
\Biggr\},\\
H_{1TL}^{\sphericalangle\sphericalangle}
&=-\frac{\pi}{4z}\int[\cdots]\Biggl\{
\frac{1}{1+\xi}
\Bigg[-\frac{2M}{M_2}\left(E_{46}-\frac{E_{56}}z\right)
-2\mathcal K_4\left(E_{47}-\frac{E_{57}}z
+\frac1z\left(E_{49}-\frac{E_{59}}z\right)\right)
\nonumber\\[-2pt]&\qquad
-2\mathcal K_2\left(E_{48}-\frac{E_{58}}z
+\frac1z\left(E_{50}-\frac{E_{60}}z\right)\right)
\nonumber\\[-2pt]&\qquad
+\frac{2M}{M_2}\left(E_{67}+\frac{E_{69}}2+\frac{E_{71}}z
+\frac1z\left(E_{68}+\frac{E_{70}}2+\frac{E_{72}}z\right)\right)\Bigg]
\nonumber\\[-2pt]
&\quad{}
-\frac{M^2k_T^2}{(R_T\!\cdot k_T)^2}
\Bigg[
\mathcal K_4\left(E_{61}+\frac{\xi}{2}E_{63}+\frac{E_{65}}z\right)
+\mathcal K_2\left(E_{62}+\frac{\xi}{2}E_{64}+\frac{E_{66}}z\right)
\nonumber\\[-2pt]&\quad
+\frac{R_T^2}{1+\xi}\Biggl(
-\frac{E_{46}-E_{56}/z}{MM_2}
-\frac{\mathcal K_4}{M^2}\left(E_{47}-\frac{E_{57}}z\right)
-\frac{\mathcal K_4}{zM^2}\left(E_{49}-\frac{E_{59}}z\right)
\nonumber\\[-2pt]&\qquad\qquad
-\frac{\mathcal K_2}{M^2}\left(E_{48}-\frac{E_{58}}z\right)
-\frac{\mathcal K_2}{zM^2}\left(E_{50}-\frac{E_{60}}z\right)
\nonumber\\[-2pt]&\qquad\qquad
+\frac{1}{MM_2}\left(E_{67}+\frac{E_{69}}2+\frac{E_{71}}z\right)
+\frac{1}{zMM_2}\left(E_{68}+\frac{E_{70}}2+\frac{E_{72}}z\right)\Biggr)
\nonumber\\[-2pt]&\quad
+\frac{k_T^2}{2}\left[
\frac{\mathcal K_4}{M^2}\left(E_{54}+\frac{\xi}{2}E_{59}\right)
+\frac{\mathcal K_2}{M^2}\left(E_{55}+\frac{\xi}{2}E_{60}\right)
-\frac{(1-\xi)E_{72}}{2MM_2}\right]\Bigg]
\Biggr\},\\
H_{1TL}^{\perp\sphericalangle}
&=-\frac{\pi}{4z}\int[\cdots]\Biggl\{
\left[\mathcal K_4\left(E_{49}-\frac{E_{59}}z\right)
+\mathcal K_2\left(E_{50}-\frac{E_{60}}z\right)
-\frac{M}{M_2}\left(E_{68}+\frac{E_{70}}2+\frac{E_{72}}z\right)\right]
\nonumber\\[-2pt]
&\quad{}
+\frac{M^2}{R_T\!\cdot k_T}
\Bigg[
\mathcal K_4\left(E_{61}+\frac{\xi}{2}E_{63}+\frac{E_{65}}z\right)
+\mathcal K_2\left(E_{62}+\frac{\xi}{2}E_{64}+\frac{E_{66}}z\right)
\nonumber\\[-2pt]&\quad
+\frac{R_T^2}{1+\xi}\Biggl(
-\frac{E_{46}-E_{56}/z}{MM_2}
-\frac{\mathcal K_4}{M^2}\left(E_{47}-\frac{E_{57}}z\right)
-\frac{\mathcal K_4}{zM^2}\left(E_{49}-\frac{E_{59}}z\right)
\nonumber\\[-2pt]&\qquad\qquad
-\frac{\mathcal K_2}{M^2}\left(E_{48}-\frac{E_{58}}z\right)
-\frac{\mathcal K_2}{zM^2}\left(E_{50}-\frac{E_{60}}z\right)
\nonumber\\[-2pt]&\qquad\qquad
+\frac{1}{MM_2}\left(E_{67}+\frac{E_{69}}2+\frac{E_{71}}z\right)
+\frac{1}{zMM_2}\left(E_{68}+\frac{E_{70}}2+\frac{E_{72}}z\right)\Biggr)
\nonumber\\[-2pt]&\quad
+\frac{k_T^2}{2}\left[
\frac{\mathcal K_4}{M^2}\left(E_{54}+\frac{\xi}{2}E_{59}\right)
+\frac{\mathcal K_2}{M^2}\left(E_{55}+\frac{\xi}{2}E_{60}\right)
-\frac{(1-\xi)E_{72}}{2MM_2}\right]\Bigg]
\Biggr\},\\
H_{1TL}^{\sphericalangle\perp}
&=-\frac{\pi}{4z}\int[\cdots]\Biggl\{
\frac{1}{1+\xi}
\Bigg[-\frac{2M}{M_2}\left(E_{51}+\frac{\xi}{2}E_{56}\right)
-2\mathcal K_4\left(E_{52}+\frac{\xi}{2}E_{57}
+\frac1z\left(E_{54}+\frac{\xi}{2}E_{59}\right)\right)
\nonumber\\[-2pt]&\qquad
-2\mathcal K_2\left(E_{53}+\frac{\xi}{2}E_{58}
+\frac1z\left(E_{55}+\frac{\xi}{2}E_{60}\right)\right)
\nonumber\\[-2pt]&\qquad
+\frac{M(1-\xi)}{M_2}\left(E_{71}+\frac{E_{72}}z\right)\Bigg]
\nonumber\\[-2pt]
&\quad{}
+\frac{M^2}{R_T\!\cdot k_T}
\Bigg[
\mathcal K_4\left(E_{61}+\frac{\xi}{2}E_{63}+\frac{E_{65}}z\right)
+\mathcal K_2\left(E_{62}+\frac{\xi}{2}E_{64}+\frac{E_{66}}z\right)
\nonumber\\[-2pt]&\quad
+\frac{R_T^2}{1+\xi}\Biggl(
-\frac{E_{46}-E_{56}/z}{MM_2}
-\frac{\mathcal K_4}{M^2}\left(E_{47}-\frac{E_{57}}z\right)
-\frac{\mathcal K_4}{zM^2}\left(E_{49}-\frac{E_{59}}z\right)
\nonumber\\[-2pt]&\qquad\qquad
-\frac{\mathcal K_2}{M^2}\left(E_{48}-\frac{E_{58}}z\right)
-\frac{\mathcal K_2}{zM^2}\left(E_{50}-\frac{E_{60}}z\right)
\nonumber\\[-2pt]&\qquad\qquad
+\frac{1}{MM_2}\left(E_{67}+\frac{E_{69}}2+\frac{E_{71}}z\right)
+\frac{1}{zMM_2}\left(E_{68}+\frac{E_{70}}2+\frac{E_{72}}z\right)\Biggr)
\nonumber\\[-2pt]&\quad
+\frac{k_T^2}{2}\left[
\frac{\mathcal K_4}{M^2}\left(E_{54}+\frac{\xi}{2}E_{59}\right)
+\frac{\mathcal K_2}{M^2}\left(E_{55}+\frac{\xi}{2}E_{60}\right)
-\frac{(1-\xi)E_{72}}{2MM_2}\right]\Bigg]
\Biggr\},\\
H_{1TL}^{\perp\perp}
&=-\frac{\pi}{4z}\int[\cdots]\Biggl\{
\left[\mathcal K_4\left(E_{54}+\frac{\xi}{2}E_{59}\right)
+\mathcal K_2\left(E_{55}+\frac{\xi}{2}E_{60}\right)
-\frac{M(1-\xi)}{2M_2}E_{72}\right]
\nonumber\\[-2pt]
&\quad{}
-\frac{M^2R_T^2}{(R_T\!\cdot k_T)^2}
\Bigg[
\mathcal K_4\left(E_{61}+\frac{\xi}{2}E_{63}+\frac{E_{65}}z\right)
+\mathcal K_2\left(E_{62}+\frac{\xi}{2}E_{64}+\frac{E_{66}}z\right)
\nonumber\\[-2pt]&\quad
+\frac{R_T^2}{1+\xi}\Biggl(
-\frac{E_{46}-E_{56}/z}{MM_2}
-\frac{\mathcal K_4}{M^2}\left(E_{47}-\frac{E_{57}}z\right)
-\frac{\mathcal K_4}{zM^2}\left(E_{49}-\frac{E_{59}}z\right)
\nonumber\\[-2pt]&\qquad\qquad
-\frac{\mathcal K_2}{M^2}\left(E_{48}-\frac{E_{58}}z\right)
-\frac{\mathcal K_2}{zM^2}\left(E_{50}-\frac{E_{60}}z\right)
\nonumber\\[-2pt]&\qquad\qquad
+\frac{1}{MM_2}\left(E_{67}+\frac{E_{69}}2+\frac{E_{71}}z\right)
+\frac{1}{zMM_2}\left(E_{68}+\frac{E_{70}}2+\frac{E_{72}}z\right)\Biggr)
\nonumber\\[-2pt]&\quad
+\frac{k_T^2}{2}\left[
\frac{\mathcal K_4}{M^2}\left(E_{54}+\frac{\xi}{2}E_{59}\right)
+\frac{\mathcal K_2}{M^2}\left(E_{55}+\frac{\xi}{2}E_{60}\right)
-\frac{(1-\xi)E_{72}}{2MM_2}\right]\Bigg]
\Biggr\}.
\end{align}

The eight transverse--transverse \(H\)-type functions are
\begingroup
\setlength{\jot}{2.5pt}
\renewcommand{\quad}{\;}
\renewcommand{\qquad}{\;\;}
\begin{align}
H_{1TT}^{\sphericalangle\sphericalangle\sphericalangle}
&=-\frac{\pi}{4z}\int[\cdots]\Biggl\{
\Biggl[
-\frac{4}{1-\xi^2}
\Biggl(
E_{47}-\frac{E_{57}}{z}
+\frac{1}{z}\left(E_{48}-\frac{E_{58}}{z}\right)
\nonumber\\
&\qquad
+\frac{1}{z}\left(E_{49}-\frac{E_{59}}{z}\right)
+\frac{1}{z^2}\left(E_{50}-\frac{E_{60}}{z}\right)
\Biggr)
\Biggr]
\nonumber\\[-2pt]
&\quad{}
-\frac{4M^2k_T^2}{\left(4(R_T\!\cdot k_T)^2-R_T^2k_T^2\right)^2}
\left(R_T^2k_T^2+4(R_T\!\cdot k_T)^2\right)
\nonumber\\*[-2pt]
&\quad{}\times\Biggl[
E_{46}-\frac{E_{56}}{z}
-\frac{R_T^2}{M^2(1-\xi^2)}
\Biggl(
E_{47}-\frac{E_{57}}{z}
+\frac{1}{z}\left(E_{48}-\frac{E_{58}}{z}\right)
\nonumber\\
&\qquad
+\frac{1}{z}\left(E_{49}-\frac{E_{59}}{z}\right)
+\frac{1}{z^2}\left(E_{50}-\frac{E_{60}}{z}\right)
\Biggr)
+\frac{k_T^2}{2M^2}
\left(
E_{50}-\frac{E_{60}}{z}
\right)
\Biggr]
\nonumber\\[-2pt]
&\quad{}
-\frac{4M^2k_T^2}{\left(4(R_T\!\cdot k_T)^2-R_T^2k_T^2\right)^2}
\left(R_T^2k_T^2+4(R_T\!\cdot k_T)^2\right)
\nonumber\\*[-2pt]
&\quad{}\times\Biggl[
\frac{2}{1-\xi}
\left(
E_{61}+\frac{\xi}{2}E_{63}+\frac{E_{65}}{z}
+\frac{1}{z}\left[E_{62}+\frac{\xi}{2}E_{64}+\frac{E_{66}}{z}\right]
\right)
\nonumber\\
&\quad
-\frac{R_T^2}{M^2(1-\xi^2)}
\Biggl(
E_{47}-\frac{E_{57}}{z}
+\frac{1}{z}\left(E_{48}-\frac{E_{58}}{z}\right)
\nonumber\\
&\qquad
+\frac{1}{z}\left(E_{49}-\frac{E_{59}}{z}\right)
+\frac{1}{z^2}\left(E_{50}-\frac{E_{60}}{z}\right)
\Biggr)
+\frac{k_T^2}{M^2(1-\xi)}
\Biggl(
E_{54}+\frac{\xi}{2}E_{59}
+\frac{1}{z}\left(E_{55}+\frac{\xi}{2}E_{60}\right)
\Biggr)
\Biggr]
\nonumber\\[-2pt]
&\quad{}
-\frac{4M^2k_T^2}{\left(4(R_T\!\cdot k_T)^2-R_T^2k_T^2\right)^2}
\left(R_T^2k_T^2+4(R_T\!\cdot k_T)^2\right)
\nonumber\\*[-2pt]
&\quad{}\times\Biggl[
-\frac{2}{1+\xi}
\left(
E_{67}+\frac{\xi}{2}E_{69}+\frac{E_{71}}{z}
+\frac{1}{z}\left[E_{68}+\frac{\xi}{2}E_{70}+\frac{E_{72}}{z}\right]
\right)
\nonumber\\
&\quad
-\frac{R_T^2}{M^2(1-\xi^2)}
\Biggl(
E_{47}-\frac{E_{57}}{z}
+\frac{1}{z}\left(E_{48}-\frac{E_{58}}{z}\right)
\nonumber\\
&\qquad
+\frac{1}{z}\left(E_{49}-\frac{E_{59}}{z}\right)
+\frac{1}{z^2}\left(E_{50}-\frac{E_{60}}{z}\right)
\Biggr)
-\frac{k_T^2}{M^2(1+\xi)}
\Biggl(
E_{53}+\frac{\xi}{2}E_{58}
+\frac{1}{z}\left(E_{55}+\frac{\xi}{2}E_{60}\right)
\Biggr)
\Biggr]
\nonumber\\[-2pt]
&\quad{}
-\frac{16M^2(k_T^2)^2(R_T\!\cdot k_T)}{\left(4(R_T\!\cdot
k_T)^2-R_T^2k_T^2\right)^2}
\Biggl[
E_{51}+\frac{\xi}{2}E_{56}
-\frac{2R_T^2}{M^2(1-\xi^2)}
\Biggl(
E_{52}+\frac{\xi}{2}E_{57}
+\frac{1}{z}\left(E_{53}+\frac{\xi}{2}E_{58}\right)
\nonumber\\
&\qquad
+\frac{1}{z}\left(E_{54}+\frac{\xi}{2}E_{59}\right)
+\frac{1}{z^2}\left(E_{55}+\frac{\xi}{2}E_{60}\right)
\Biggr)
+\frac{k_T^2}{4M^2}
\left(
E_{55}+\frac{\xi}{2}E_{60}
\right)
\Biggr]
\nonumber\\[-2pt]
&\quad{}
-\frac{16M^2(k_T^2)^2(R_T\!\cdot k_T)}{\left(4(R_T\!\cdot
k_T)^2-R_T^2k_T^2\right)^2}
\Biggl[
E_{62}+\frac{\xi}{2}E_{64}+\frac{E_{66}}{z}
-\frac{R_T^2}{M^2(1+\xi)}
\Biggl(
E_{48}-\frac{E_{58}}{z}
+\frac{1}{z}\left(E_{50}-\frac{E_{60}}{z}\right)
\Biggr)
\nonumber\\
&\quad
+\frac{k_T^2}{4M^2}
\left(
E_{55}+\frac{\xi}{2}E_{60}
\right)
\Biggr]
\nonumber\\[-2pt]
&\quad{}
-\frac{16M^2(k_T^2)^2(R_T\!\cdot k_T)}{\left(4(R_T\!\cdot
k_T)^2-R_T^2k_T^2\right)^2}
\Biggl[
E_{68}+\frac{\xi}{2}E_{70}+\frac{E_{72}}{z}
+\frac{R_T^2}{M^2(1-\xi)}
\Biggl(
E_{49}-\frac{E_{59}}{z}
+\frac{1}{z}\left(E_{50}-\frac{E_{60}}{z}\right)
\Biggr)
\nonumber\\
&\quad
+\frac{k_T^2}{4M^2}
\left(
E_{55}+\frac{\xi}{2}E_{60}
\right)
\Biggr]
\Biggr\},\\
H_{1TT}^{2\perp\sphericalangle\sphericalangle}
&=-\frac{\pi}{4z}\int[\cdots]\Biggl\{
\Biggl[
-\frac{2}{1+\xi}
\Biggl(
E_{48}-\frac{E_{58}}{z}
+\frac{1}{z}\left(E_{50}-\frac{E_{60}}{z}\right)
\Biggr)
\Biggr]
\nonumber\\[-2pt]
&\quad{}
+\frac{4M^2(R_T\!\cdot k_T)}{4(R_T\!\cdot k_T)^2-R_T^2k_T^2}
\Biggl[
E_{46}-\frac{E_{56}}{z}
-\frac{R_T^2}{M^2(1-\xi^2)}
\Biggl(
E_{47}-\frac{E_{57}}{z}
+\frac{1}{z}\left(E_{48}-\frac{E_{58}}{z}\right)
\nonumber\\
&\qquad
+\frac{1}{z}\left(E_{49}-\frac{E_{59}}{z}\right)
+\frac{1}{z^2}\left(E_{50}-\frac{E_{60}}{z}\right)
\Biggr)
+\frac{k_T^2}{2M^2}
\left(
E_{50}-\frac{E_{60}}{z}
\right)
\Biggr]
\nonumber\\[-2pt]
&\quad{}
+\frac{4M^2(R_T\!\cdot k_T)}{4(R_T\!\cdot k_T)^2-R_T^2k_T^2}
\Biggl[
-\frac{2}{1+\xi}
\left(
E_{67}+\frac{\xi}{2}E_{69}+\frac{E_{71}}{z}
+\frac{1}{z}\left[E_{68}+\frac{\xi}{2}E_{70}+\frac{E_{72}}{z}\right]
\right)
\nonumber\\
&\quad
-\frac{R_T^2}{M^2(1-\xi^2)}
\Biggl(
E_{47}-\frac{E_{57}}{z}
+\frac{1}{z}\left(E_{48}-\frac{E_{58}}{z}\right)
\nonumber\\
&\qquad
+\frac{1}{z}\left(E_{49}-\frac{E_{59}}{z}\right)
+\frac{1}{z^2}\left(E_{50}-\frac{E_{60}}{z}\right)
\Biggr)
-\frac{k_T^2}{M^2(1+\xi)}
\Biggl(
E_{53}+\frac{\xi}{2}E_{58}
+\frac{1}{z}\left(E_{55}+\frac{\xi}{2}E_{60}\right)
\Biggr)
\Biggr]
\nonumber\\[-2pt]
&\quad{}
+\frac{2M^2k_T^2}{4(R_T\!\cdot k_T)^2-R_T^2k_T^2}
\Biggl[
E_{51}+\frac{\xi}{2}E_{56}
-\frac{2R_T^2}{M^2(1-\xi^2)}
\Biggl(
E_{52}+\frac{\xi}{2}E_{57}
+\frac{1}{z}\left(E_{53}+\frac{\xi}{2}E_{58}\right)
\nonumber\\
&\qquad
+\frac{1}{z}\left(E_{54}+\frac{\xi}{2}E_{59}\right)
+\frac{1}{z^2}\left(E_{55}+\frac{\xi}{2}E_{60}\right)
\Biggr)
+\frac{k_T^2}{4M^2}
\left(
E_{55}+\frac{\xi}{2}E_{60}
\right)
\Biggr]
\nonumber\\[-2pt]
&\quad{}
+\frac{2M^2k_T^2}{4(R_T\!\cdot k_T)^2-R_T^2k_T^2}
\Biggl[
E_{68}+\frac{\xi}{2}E_{70}+\frac{E_{72}}{z}
+\frac{R_T^2}{M^2(1-\xi)}
\Biggl(
E_{49}-\frac{E_{59}}{z}
+\frac{1}{z}\left(E_{50}-\frac{E_{60}}{z}\right)
\Biggr)
\nonumber\\
&\quad
+\frac{k_T^2}{4M^2}
\left(
E_{55}+\frac{\xi}{2}E_{60}
\right)
\Biggr]
\Biggr\},\\
H_{1TT}^{1\perp\sphericalangle\sphericalangle}
&=-\frac{\pi}{4z}\int[\cdots]\Biggl\{
\Biggl[
\frac{2}{1-\xi}
\Biggl(
E_{49}-\frac{E_{59}}{z}
+\frac{1}{z}\left(E_{50}-\frac{E_{60}}{z}\right)
\Biggr)
\Biggr]
\nonumber\\[-2pt]
&\quad{}
+\frac{4M^2(R_T\!\cdot k_T)}{4(R_T\!\cdot k_T)^2-R_T^2k_T^2}
\Biggl[
E_{46}-\frac{E_{56}}{z}
-\frac{R_T^2}{M^2(1-\xi^2)}
\Biggl(
E_{47}-\frac{E_{57}}{z}
+\frac{1}{z}\left(E_{48}-\frac{E_{58}}{z}\right)
\nonumber\\
&\qquad
+\frac{1}{z}\left(E_{49}-\frac{E_{59}}{z}\right)
+\frac{1}{z^2}\left(E_{50}-\frac{E_{60}}{z}\right)
\Biggr)
+\frac{k_T^2}{2M^2}
\left(
E_{50}-\frac{E_{60}}{z}
\right)
\Biggr]
\nonumber\\[-2pt]
&\quad{}
+\frac{4M^2(R_T\!\cdot k_T)}{4(R_T\!\cdot k_T)^2-R_T^2k_T^2}
\Biggl[
\frac{2}{1-\xi}
\left(
E_{61}+\frac{\xi}{2}E_{63}+\frac{E_{65}}{z}
+\frac{1}{z}\left[E_{62}+\frac{\xi}{2}E_{64}+\frac{E_{66}}{z}\right]
\right)
\nonumber\\
&\quad
-\frac{R_T^2}{M^2(1-\xi^2)}
\Biggl(
E_{47}-\frac{E_{57}}{z}
+\frac{1}{z}\left(E_{48}-\frac{E_{58}}{z}\right)
\nonumber\\
&\qquad
+\frac{1}{z}\left(E_{49}-\frac{E_{59}}{z}\right)
+\frac{1}{z^2}\left(E_{50}-\frac{E_{60}}{z}\right)
\Biggr)
+\frac{k_T^2}{M^2(1-\xi)}
\Biggl(
E_{54}+\frac{\xi}{2}E_{59}
+\frac{1}{z}\left(E_{55}+\frac{\xi}{2}E_{60}\right)
\Biggr)
\Biggr]
\nonumber\\[-2pt]
&\quad{}
+\frac{2M^2k_T^2}{4(R_T\!\cdot k_T)^2-R_T^2k_T^2}
\Biggl[
E_{51}+\frac{\xi}{2}E_{56}
-\frac{2R_T^2}{M^2(1-\xi^2)}
\Biggl(
E_{52}+\frac{\xi}{2}E_{57}
+\frac{1}{z}\left(E_{53}+\frac{\xi}{2}E_{58}\right)
\nonumber\\
&\qquad
+\frac{1}{z}\left(E_{54}+\frac{\xi}{2}E_{59}\right)
+\frac{1}{z^2}\left(E_{55}+\frac{\xi}{2}E_{60}\right)
\Biggr)
+\frac{k_T^2}{4M^2}
\left(
E_{55}+\frac{\xi}{2}E_{60}
\right)
\Biggr]
\nonumber\\[-2pt]
&\quad{}
+\frac{2M^2k_T^2}{4(R_T\!\cdot k_T)^2-R_T^2k_T^2}
\Biggl[
E_{62}+\frac{\xi}{2}E_{64}+\frac{E_{66}}{z}
-\frac{R_T^2}{M^2(1+\xi)}
\Biggl(
E_{48}-\frac{E_{58}}{z}
+\frac{1}{z}\left(E_{50}-\frac{E_{60}}{z}\right)
\Biggr)
\nonumber\\
&\quad
+\frac{k_T^2}{4M^2}
\left(
E_{55}+\frac{\xi}{2}E_{60}
\right)
\Biggr]
\Biggr\},\\
H_{1TT}^{\perp\perp\sphericalangle}
&=-\frac{\pi}{4z}\int[\cdots]\Biggl\{
\Biggl(
E_{50}-\frac{E_{60}}{z}
\Biggr)
\nonumber\\[-2pt]
&\quad{}
+\frac{2M^2R_T^2}{4(R_T\!\cdot k_T)^2-R_T^2k_T^2}
\Biggl[
\frac{2}{1-\xi}
\left(
E_{61}+\frac{\xi}{2}E_{63}+\frac{E_{65}}{z}
+\frac{1}{z}\left[E_{62}+\frac{\xi}{2}E_{64}+\frac{E_{66}}{z}\right]
\right)
\nonumber\\
&\quad
-\frac{R_T^2}{M^2(1-\xi^2)}
\Biggl(
E_{47}-\frac{E_{57}}{z}
+\frac{1}{z}\left(E_{48}-\frac{E_{58}}{z}\right)
\nonumber\\
&\qquad
+\frac{1}{z}\left(E_{49}-\frac{E_{59}}{z}\right)
+\frac{1}{z^2}\left(E_{50}-\frac{E_{60}}{z}\right)
\Biggr)
+\frac{k_T^2}{M^2(1-\xi)}
\Biggl(
E_{54}+\frac{\xi}{2}E_{59}
+\frac{1}{z}\left(E_{55}+\frac{\xi}{2}E_{60}\right)
\Biggr)
\Biggr]
\nonumber\\[-2pt]
&\quad{}
+\frac{2M^2R_T^2}{4(R_T\!\cdot k_T)^2-R_T^2k_T^2}
\Biggl[
-\frac{2}{1+\xi}
\left(
E_{67}+\frac{\xi}{2}E_{69}+\frac{E_{71}}{z}
+\frac{1}{z}\left[E_{68}+\frac{\xi}{2}E_{70}+\frac{E_{72}}{z}\right]
\right)
\nonumber\\
&\quad
-\frac{R_T^2}{M^2(1-\xi^2)}
\Biggl(
E_{47}-\frac{E_{57}}{z}
+\frac{1}{z}\left(E_{48}-\frac{E_{58}}{z}\right)
\nonumber\\
&\qquad
+\frac{1}{z}\left(E_{49}-\frac{E_{59}}{z}\right)
+\frac{1}{z^2}\left(E_{50}-\frac{E_{60}}{z}\right)
\Biggr)
-\frac{k_T^2}{M^2(1+\xi)}
\Biggl(
E_{53}+\frac{\xi}{2}E_{58}
+\frac{1}{z}\left(E_{55}+\frac{\xi}{2}E_{60}\right)
\Biggr)
\Biggr]
\nonumber\\[-2pt]
&\quad{}
+\frac{4M^2(R_T\!\cdot k_T)}{4(R_T\!\cdot k_T)^2-R_T^2k_T^2}
\Biggl[
E_{62}+\frac{\xi}{2}E_{64}+\frac{E_{66}}{z}
-\frac{R_T^2}{M^2(1+\xi)}
\Biggl(
E_{48}-\frac{E_{58}}{z}
+\frac{1}{z}\left(E_{50}-\frac{E_{60}}{z}\right)
\Biggr)
\nonumber\\
&\quad
+\frac{k_T^2}{4M^2}
\left(
E_{55}+\frac{\xi}{2}E_{60}
\right)
\Biggr]
\nonumber\\[-2pt]
&\quad{}
+\frac{4M^2(R_T\!\cdot k_T)}{4(R_T\!\cdot k_T)^2-R_T^2k_T^2}
\Biggl[
E_{68}+\frac{\xi}{2}E_{70}+\frac{E_{72}}{z}
+\frac{R_T^2}{M^2(1-\xi)}
\Biggl(
E_{49}-\frac{E_{59}}{z}
+\frac{1}{z}\left(E_{50}-\frac{E_{60}}{z}\right)
\Biggr)
\nonumber\\
&\quad
+\frac{k_T^2}{4M^2}
\left(
E_{55}+\frac{\xi}{2}E_{60}
\right)
\Biggr]
\Biggr\},\\
H_{1TT}^{\sphericalangle\sphericalangle\perp}
&=-\frac{\pi}{4z}\int[\cdots]\Biggl\{
\Biggl[
-\frac{4}{1-\xi^2}
\Biggl(
E_{52}+\frac{\xi}{2}E_{57}
+\frac{1}{z}\left(E_{53}+\frac{\xi}{2}E_{58}\right)
\nonumber\\*
&\qquad
+\frac{1}{z}\left(E_{54}+\frac{\xi}{2}E_{59}\right)
+\frac{1}{z^2}\left(E_{55}+\frac{\xi}{2}E_{60}\right)
\Biggr)
\Biggr]
\nonumber\\[-2pt]
&\quad{}
+\frac{4M^2(R_T\!\cdot k_T)}{4(R_T\!\cdot k_T)^2-R_T^2k_T^2}
\Biggl[
\frac{2}{1-\xi}
\left(
E_{61}+\frac{\xi}{2}E_{63}+\frac{E_{65}}{z}
+\frac{1}{z}\left[E_{62}+\frac{\xi}{2}E_{64}+\frac{E_{66}}{z}\right]
\right)
\nonumber\\
&\quad
-\frac{R_T^2}{M^2(1-\xi^2)}
\Biggl(
E_{47}-\frac{E_{57}}{z}
+\frac{1}{z}\left(E_{48}-\frac{E_{58}}{z}\right)
\nonumber\\
&\qquad
+\frac{1}{z}\left(E_{49}-\frac{E_{59}}{z}\right)
+\frac{1}{z^2}\left(E_{50}-\frac{E_{60}}{z}\right)
\Biggr)
+\frac{k_T^2}{M^2(1-\xi)}
\Biggl(
E_{54}+\frac{\xi}{2}E_{59}
+\frac{1}{z}\left(E_{55}+\frac{\xi}{2}E_{60}\right)
\Biggr)
\Biggr]
\nonumber\\[-2pt]
&\quad{}
+\frac{4M^2(R_T\!\cdot k_T)}{4(R_T\!\cdot k_T)^2-R_T^2k_T^2}
\Biggl[
-\frac{2}{1+\xi}
\left(
E_{67}+\frac{\xi}{2}E_{69}+\frac{E_{71}}{z}
+\frac{1}{z}\left[E_{68}+\frac{\xi}{2}E_{70}+\frac{E_{72}}{z}\right]
\right)
\nonumber\\
&\quad
-\frac{R_T^2}{M^2(1-\xi^2)}
\Biggl(
E_{47}-\frac{E_{57}}{z}
+\frac{1}{z}\left(E_{48}-\frac{E_{58}}{z}\right)
\nonumber\\
&\qquad
+\frac{1}{z}\left(E_{49}-\frac{E_{59}}{z}\right)
+\frac{1}{z^2}\left(E_{50}-\frac{E_{60}}{z}\right)
\Biggr)
-\frac{k_T^2}{M^2(1+\xi)}
\Biggl(
E_{53}+\frac{\xi}{2}E_{58}
+\frac{1}{z}\left(E_{55}+\frac{\xi}{2}E_{60}\right)
\Biggr)
\Biggr]
\nonumber\\[-2pt]
&\quad{}
+\frac{2M^2k_T^2}{4(R_T\!\cdot k_T)^2-R_T^2k_T^2}
\Biggl[
E_{62}+\frac{\xi}{2}E_{64}+\frac{E_{66}}{z}
-\frac{R_T^2}{M^2(1+\xi)}
\Biggl(
E_{48}-\frac{E_{58}}{z}
+\frac{1}{z}\left(E_{50}-\frac{E_{60}}{z}\right)
\Biggr)
\nonumber\\
&\quad
+\frac{k_T^2}{4M^2}
\left(
E_{55}+\frac{\xi}{2}E_{60}
\right)
\Biggr]
\nonumber\\[-2pt]
&\quad{}
+\frac{2M^2k_T^2}{4(R_T\!\cdot k_T)^2-R_T^2k_T^2}
\Biggl[
E_{68}+\frac{\xi}{2}E_{70}+\frac{E_{72}}{z}
+\frac{R_T^2}{M^2(1-\xi)}
\Biggl(
E_{49}-\frac{E_{59}}{z}
+\frac{1}{z}\left(E_{50}-\frac{E_{60}}{z}\right)
\Biggr)
\nonumber\\
&\quad
+\frac{k_T^2}{4M^2}
\left(
E_{55}+\frac{\xi}{2}E_{60}
\right)
\Biggr]
\Biggr\},\\
H_{1TT}^{1\sphericalangle\perp\perp}
&=-\frac{\pi}{4z}\int[\cdots]\Biggl\{
\Biggl[
-\frac{2}{1+\xi}
\Biggl(
E_{53}+\frac{\xi}{2}E_{58}
+\frac{1}{z}\left(E_{55}+\frac{\xi}{2}E_{60}\right)
\Biggr)
\Biggr]
\nonumber\\[-2pt]
&\quad{}
+\frac{2M^2R_T^2}{4(R_T\!\cdot k_T)^2-R_T^2k_T^2}
\Biggl[
E_{46}-\frac{E_{56}}{z}
-\frac{R_T^2}{M^2(1-\xi^2)}
\Biggl(
E_{47}-\frac{E_{57}}{z}
+\frac{1}{z}\left(E_{48}-\frac{E_{58}}{z}\right)
\nonumber\\
&\qquad
+\frac{1}{z}\left(E_{49}-\frac{E_{59}}{z}\right)
+\frac{1}{z^2}\left(E_{50}-\frac{E_{60}}{z}\right)
\Biggr)
+\frac{k_T^2}{2M^2}
\left(
E_{50}-\frac{E_{60}}{z}
\right)
\Biggr]
\nonumber\\[-2pt]
&\quad{}
+\frac{2M^2R_T^2}{4(R_T\!\cdot k_T)^2-R_T^2k_T^2}
\Biggl[
\frac{2}{1-\xi}
\left(
E_{61}+\frac{\xi}{2}E_{63}+\frac{E_{65}}{z}
+\frac{1}{z}\left[E_{62}+\frac{\xi}{2}E_{64}+\frac{E_{66}}{z}\right]
\right)
\nonumber\\*
&\quad
-\frac{R_T^2}{M^2(1-\xi^2)}
\Biggl(
E_{47}-\frac{E_{57}}{z}
+\frac{1}{z}\left(E_{48}-\frac{E_{58}}{z}\right)
\nonumber\\
&\qquad
+\frac{1}{z}\left(E_{49}-\frac{E_{59}}{z}\right)
+\frac{1}{z^2}\left(E_{50}-\frac{E_{60}}{z}\right)
\Biggr)
+\frac{k_T^2}{M^2(1-\xi)}
\Biggl(
E_{54}+\frac{\xi}{2}E_{59}
+\frac{1}{z}\left(E_{55}+\frac{\xi}{2}E_{60}\right)
\Biggr)
\Biggr]
\nonumber\\[-2pt]
&\quad{}
+\frac{4M^2(R_T\!\cdot k_T)}{4(R_T\!\cdot k_T)^2-R_T^2k_T^2}
\Biggl[
E_{51}+\frac{\xi}{2}E_{56}
-\frac{2R_T^2}{M^2(1-\xi^2)}
\Biggl(
E_{52}+\frac{\xi}{2}E_{57}
+\frac{1}{z}\left(E_{53}+\frac{\xi}{2}E_{58}\right)
\nonumber\\
&\qquad
+\frac{1}{z}\left(E_{54}+\frac{\xi}{2}E_{59}\right)
+\frac{1}{z^2}\left(E_{55}+\frac{\xi}{2}E_{60}\right)
\Biggr)
+\frac{k_T^2}{4M^2}
\left(
E_{55}+\frac{\xi}{2}E_{60}
\right)
\Biggr]
\nonumber\\[-2pt]
&\quad{}
+\frac{4M^2(R_T\!\cdot k_T)}{4(R_T\!\cdot k_T)^2-R_T^2k_T^2}
\Biggl[
E_{62}+\frac{\xi}{2}E_{64}+\frac{E_{66}}{z}
-\frac{R_T^2}{M^2(1+\xi)}
\Biggl(
E_{48}-\frac{E_{58}}{z}
+\frac{1}{z}\left(E_{50}-\frac{E_{60}}{z}\right)
\Biggr)
\nonumber\\
&\quad
+\frac{k_T^2}{4M^2}
\left(
E_{55}+\frac{\xi}{2}E_{60}
\right)
\Biggr]
\Biggr\},\\
H_{1TT}^{2\sphericalangle\perp\perp}
&=-\frac{\pi}{4z}\int[\cdots]\Biggl\{
\Biggl[
\frac{2}{1-\xi}
\Biggl(
E_{54}+\frac{\xi}{2}E_{59}
+\frac{1}{z}\left(E_{55}+\frac{\xi}{2}E_{60}\right)
\Biggr)
\Biggr]
\nonumber\\[-2pt]
&\quad{}
+\frac{2M^2R_T^2}{4(R_T\!\cdot k_T)^2-R_T^2k_T^2}
\Biggl[
E_{46}-\frac{E_{56}}{z}
-\frac{R_T^2}{M^2(1-\xi^2)}
\Biggl(
E_{47}-\frac{E_{57}}{z}
+\frac{1}{z}\left(E_{48}-\frac{E_{58}}{z}\right)
\nonumber\\
&\qquad
+\frac{1}{z}\left(E_{49}-\frac{E_{59}}{z}\right)
+\frac{1}{z^2}\left(E_{50}-\frac{E_{60}}{z}\right)
\Biggr)
+\frac{k_T^2}{2M^2}
\left(
E_{50}-\frac{E_{60}}{z}
\right)
\Biggr]
\nonumber\\[-2pt]
&\quad{}
+\frac{2M^2R_T^2}{4(R_T\!\cdot k_T)^2-R_T^2k_T^2}
\Biggl[
-\frac{2}{1+\xi}
\left(
E_{67}+\frac{\xi}{2}E_{69}+\frac{E_{71}}{z}
+\frac{1}{z}\left[E_{68}+\frac{\xi}{2}E_{70}+\frac{E_{72}}{z}\right]
\right)
\nonumber\\
&\quad
-\frac{R_T^2}{M^2(1-\xi^2)}
\Biggl(
E_{47}-\frac{E_{57}}{z}
+\frac{1}{z}\left(E_{48}-\frac{E_{58}}{z}\right)
\nonumber\\
&\qquad
+\frac{1}{z}\left(E_{49}-\frac{E_{59}}{z}\right)
+\frac{1}{z^2}\left(E_{50}-\frac{E_{60}}{z}\right)
\Biggr)
-\frac{k_T^2}{M^2(1+\xi)}
\Biggl(
E_{53}+\frac{\xi}{2}E_{58}
+\frac{1}{z}\left(E_{55}+\frac{\xi}{2}E_{60}\right)
\Biggr)
\Biggr]
\nonumber\\[-2pt]
&\quad{}
+\frac{4M^2(R_T\!\cdot k_T)}{4(R_T\!\cdot k_T)^2-R_T^2k_T^2}
\Biggl[
E_{51}+\frac{\xi}{2}E_{56}
-\frac{2R_T^2}{M^2(1-\xi^2)}
\Biggl(
E_{52}+\frac{\xi}{2}E_{57}
+\frac{1}{z}\left(E_{53}+\frac{\xi}{2}E_{58}\right)
\nonumber\\
&\qquad
+\frac{1}{z}\left(E_{54}+\frac{\xi}{2}E_{59}\right)
+\frac{1}{z^2}\left(E_{55}+\frac{\xi}{2}E_{60}\right)
\Biggr)
+\frac{k_T^2}{4M^2}
\left(
E_{55}+\frac{\xi}{2}E_{60}
\right)
\Biggr]
\nonumber\\[-2pt]
&\quad{}
+\frac{4M^2(R_T\!\cdot k_T)}{4(R_T\!\cdot k_T)^2-R_T^2k_T^2}
\Biggl[
E_{68}+\frac{\xi}{2}E_{70}+\frac{E_{72}}{z}
+\frac{R_T^2}{M^2(1-\xi)}
\Biggl(
E_{49}-\frac{E_{59}}{z}
+\frac{1}{z}\left(E_{50}-\frac{E_{60}}{z}\right)
\Biggr)
\nonumber\\
&\quad
+\frac{k_T^2}{4M^2}
\left(
E_{55}+\frac{\xi}{2}E_{60}
\right)
\Biggr]
\Biggr\},\\
\setlength{\jot}{2pt}
H_{1TT}^{\perp\perp\perp}
&=-\frac{\pi}{4z}\int[\cdots]\Biggl\{
\Biggl(
E_{55}+\frac{\xi}{2}E_{60}
\Biggr)
\nonumber\\*[-2pt]
&\quad{}
-\frac{16M^2(R_T^2)^2(R_T\!\cdot k_T)}{\left(4(R_T\!\cdot
k_T)^2-R_T^2k_T^2\right)^2}
\Biggl[
E_{46}-\frac{E_{56}}{z}
-\frac{R_T^2}{M^2(1-\xi^2)}
\Biggl(
E_{47}-\frac{E_{57}}{z}
+\frac{1}{z}\left(E_{48}-\frac{E_{58}}{z}\right)
\nonumber\\
&\qquad
+\frac{1}{z}\left(E_{49}-\frac{E_{59}}{z}\right)
+\frac{1}{z^2}\left(E_{50}-\frac{E_{60}}{z}\right)
\Biggr)
+\frac{k_T^2}{2M^2}
\left(
E_{50}-\frac{E_{60}}{z}
\right)
\Biggr]
\nonumber\\[-2pt]
&\quad{}
-\frac{16M^2(R_T^2)^2(R_T\!\cdot k_T)}{\left(4(R_T\!\cdot
k_T)^2-R_T^2k_T^2\right)^2}
\Biggl[
\frac{2}{1-\xi}
\left(
E_{61}+\frac{\xi}{2}E_{63}+\frac{E_{65}}{z}
+\frac{1}{z}\left[E_{62}+\frac{\xi}{2}E_{64}+\frac{E_{66}}{z}\right]
\right)
\nonumber\\
&\quad
-\frac{R_T^2}{M^2(1-\xi^2)}
\Biggl(
E_{47}-\frac{E_{57}}{z}
+\frac{1}{z}\left(E_{48}-\frac{E_{58}}{z}\right)
\nonumber\\
&\qquad
+\frac{1}{z}\left(E_{49}-\frac{E_{59}}{z}\right)
+\frac{1}{z^2}\left(E_{50}-\frac{E_{60}}{z}\right)
\Biggr)
+\frac{k_T^2}{M^2(1-\xi)}
\Biggl(
E_{54}+\frac{\xi}{2}E_{59}
+\frac{1}{z}\left(E_{55}+\frac{\xi}{2}E_{60}\right)
\Biggr)
\Biggr]
\nonumber\\[-2pt]
&\quad{}
-\frac{16M^2(R_T^2)^2(R_T\!\cdot k_T)}{\left(4(R_T\!\cdot
k_T)^2-R_T^2k_T^2\right)^2}
\Biggl[
-\frac{2}{1+\xi}
\left(
E_{67}+\frac{\xi}{2}E_{69}+\frac{E_{71}}{z}
+\frac{1}{z}\left[E_{68}+\frac{\xi}{2}E_{70}+\frac{E_{72}}{z}\right]
\right)
\nonumber\\
&\quad
-\frac{R_T^2}{M^2(1-\xi^2)}
\Biggl(
E_{47}-\frac{E_{57}}{z}
+\frac{1}{z}\left(E_{48}-\frac{E_{58}}{z}\right)
\nonumber\\
&\qquad
+\frac{1}{z}\left(E_{49}-\frac{E_{59}}{z}\right)
+\frac{1}{z^2}\left(E_{50}-\frac{E_{60}}{z}\right)
\Biggr)
-\frac{k_T^2}{M^2(1+\xi)}
\Biggl(
E_{53}+\frac{\xi}{2}E_{58}
+\frac{1}{z}\left(E_{55}+\frac{\xi}{2}E_{60}\right)
\Biggr)
\Biggr]
\nonumber\\[-2pt]
&\quad{}
-\frac{4M^2R_T^2}{\left(4(R_T\!\cdot k_T)^2-R_T^2k_T^2\right)^2}
\left(R_T^2k_T^2+4(R_T\!\cdot k_T)^2\right)
\nonumber\\*[-2pt]
&\quad{}\times\Biggl[
E_{51}+\frac{\xi}{2}E_{56}
-\frac{2R_T^2}{M^2(1-\xi^2)}
\Biggl(
E_{52}+\frac{\xi}{2}E_{57}
+\frac{1}{z}\left(E_{53}+\frac{\xi}{2}E_{58}\right)
\nonumber\\
&\qquad
+\frac{1}{z}\left(E_{54}+\frac{\xi}{2}E_{59}\right)
+\frac{1}{z^2}\left(E_{55}+\frac{\xi}{2}E_{60}\right)
\Biggr)
+\frac{k_T^2}{4M^2}
\left(
E_{55}+\frac{\xi}{2}E_{60}
\right)
\Biggr]
\nonumber\\[-2pt]
&\quad{}
-\frac{4M^2R_T^2}{\left(4(R_T\!\cdot k_T)^2-R_T^2k_T^2\right)^2}
\left(R_T^2k_T^2+4(R_T\!\cdot k_T)^2\right)
\nonumber\\*[-2pt]
&\quad{}\times\Biggl[
E_{62}+\frac{\xi}{2}E_{64}+\frac{E_{66}}{z}
-\frac{R_T^2}{M^2(1+\xi)}
\Biggl(
E_{48}-\frac{E_{58}}{z}
+\frac{1}{z}\left(E_{50}-\frac{E_{60}}{z}\right)
\Biggr)
\nonumber\\
&\quad
+\frac{k_T^2}{4M^2}
\left(
E_{55}+\frac{\xi}{2}E_{60}
\right)
\Biggr]
\nonumber\\[-2pt]
&\quad{}
-\frac{4M^2R_T^2}{\left(4(R_T\!\cdot k_T)^2-R_T^2k_T^2\right)^2}
\left(R_T^2k_T^2+4(R_T\!\cdot k_T)^2\right)
\nonumber\\*[-2pt]
&\quad{}\times\Biggl[
E_{68}+\frac{\xi}{2}E_{70}+\frac{E_{72}}{z}
+\frac{R_T^2}{M^2(1-\xi)}
\Biggl(
E_{49}-\frac{E_{59}}{z}
+\frac{1}{z}\left(E_{50}-\frac{E_{60}}{z}\right)
\Biggr)
\nonumber\\*
&\quad
+\frac{k_T^2}{4M^2}
\left(
E_{55}+\frac{\xi}{2}E_{60}
\right)
\Biggr]
\Biggr\}.
\end{align}

\endgroup

\end{document}